\documentclass[reprint,superscriptaddress,twocolumn]{revtex4-2}

\usepackage[english]{babel}
\usepackage{amsmath}
\usepackage{amssymb}
\usepackage{graphicx}
\usepackage[colorlinks=true, allcolors=blue]{hyperref}
\usepackage{cleveref}
\usepackage{mathtools}
\usepackage{enumitem}
\usepackage{mathrsfs} 
\usepackage{empheq}

\usepackage{soul,xcolor}
\setstcolor{red}

\newcommand{\lp}{\left(}
\newcommand{\rp}{\right)}
\newcommand{\lbk}{\left[}
\newcommand{\rbk}{\right]}

\begin{document}

\title{Efficiency-accuracy trade-off in template copying}

\author{Arthur Genthon}
\affiliation{Max Planck Institute for the Physics of Complex Systems, 01187 Dresden, Germany}
\affiliation{AMOLF, Science Park 104, 1098 XG, Amsterdam, The Netherlands}
\author{Carl D. Modes}
\affiliation{Max Planck Institute for Molecular Cell Biology and Genetics, 01307 Dresden, Germany}
\affiliation{Center for Systems Biology Dresden, 01307 Dresden, Germany}
\affiliation{Cluster of Excellence, Physics of Life, TU Dresden, 01307 Dresden, Germany}
\author{Stephan W. Grill}
\affiliation{Max Planck Institute for Molecular Cell Biology and Genetics, 01307 Dresden, Germany}
\affiliation{Center for Systems Biology Dresden, 01307 Dresden, Germany}
\affiliation{Cluster of Excellence, Physics of Life, TU Dresden, 01307 Dresden, Germany}
\author{Frank Jülicher}
\affiliation{Max Planck Institute for the Physics of Complex Systems, 01187 Dresden, Germany}
\affiliation{Center for Systems Biology Dresden, 01307 Dresden, Germany}
\affiliation{Cluster of Excellence, Physics of Life, TU Dresden, 01307 Dresden, Germany}

\begin{abstract}
    Accurate copying of molecular sequences is fundamental to living systems and is powered by chemical free energy. Biological copying occurs within reaction networks where competing pathways can assemble and disassemble information-bearing molecules.
    This raises the question of how network organization governs copying accuracy and constrains the efficiency with which chemical free energy is converted into sequence information.
    Here, we investigate a minimal copying network in which a fuel-driven templated pathway competes with a spontaneous, sequence-independent pathway. We consider a thermodynamically consistent ensemble to investigate universal population features of template copying.
    In particular,  we derive a steady-state lower bound on the free-energy dissipated per assembly–disassembly cycle. It extends existing information-theoretic bounds by accounting for the energetic cost of maintaining the number of information-bearing molecules above its equilibrium value.
    This additional cost limits the copying efficiency, while competition between pathways generates an efficiency–accuracy trade-off for finite templates. 
    Strikingly, the trade-off can disappear in the limit of infinitely long templates: by tuning the relative timescales of competing pathways, unit efficiency and the highest accuracy attainable by an intrinsically error-prone copying mechanism can be achieved simultaneously.
    However, the kinetics imposed by fuel and waste reservoirs can constrain the maximum efficiency below unity. 
    Our results show that the thermodynamic limits of template copying depend not only on the intrinsic properties of the copying machinery but also on how the templated pathway is embedded in the reaction network.
\end{abstract}

\maketitle

\textbf{Introduction}

Template copying is a hallmark of living cells, occurring during DNA replication, RNA transcription and RNA translation. 
In these processes, accurate information transfer from template to copies is fundamental since high error rates can compromise genome integrity \cite{goldsby_high_2002}, cellular fitness \cite{vermulst_transcription_2015}, and proteostasis \cite{shcherbakov_ribosomal_2019}, for example. 
Biological copying is powered by chemical free-energy fluxes that maintain these processes away from equilibrium.
How efficiently can such chemical work be converted into sequence information, and what accuracy is achievable at a given energetic cost? These questions also guide the design of autonomous synthetic copying systems \cite{oliviSyntheticCellCycle2021}.

Information thermodynamics provides a natural framework for addressing these questions \cite{parrondoThermodynamicsInformation2015}. Landauer’s principle is the canonical example, establishing a minimum thermodynamic cost for logically irreversible information erasure \cite{landauer_irreversibility_1961}, while subsequent developments have related work and dissipation to changes between nonequilibrium states \cite{bennett_thermodynamics_1982,espositoSecondLawLandauer2011} and information flows \cite{hartich_stochastic_2014,horowitzThermodynamicsContinuousInformation2014}. 
In the context of biological molecular copying, this perspective has revealed speed–cost–accuracy trade-offs for error-correction mechanisms such as kinetic proofreading \cite{hopfield_kinetic_1974,bennett_dissipation-error_1979,murugan_speed_2012,sartori_thermodynamics_2015,rao_thermodynamics_2015}. Fewer studies have investigated the thermodynamic constraints on intrinsic template copying 
in the absence of proofreading \cite{andrieux_nonequilibrium_2008,ouldridge_fundamental_2017,poulton_nonequilibrium_2019}, 
in spite of its importance in early life scenarios \cite{duzdevich_competition_2021,goppel_thermodynamic_2022} and synthetic life \cite{oliviSyntheticCellCycle2021}, for example.

While biochemical networks commonly involve multiple reaction pathways, like push-pull sensing networks which copy receptor states into downstream molecular readouts through competing reactions \cite{govern_optimal_2014,ouldridge_thermodynamics_2017} or metabolic networks with multiple energy-transduction pathways \cite{bilancioni_gears_2025}, earlier thermodynamic studies of template copying, by contrast, have largely focused on an isolated templated process \cite{andrieux_nonequilibrium_2008,gaspard_kinetics_2014,poulton_nonequilibrium_2019,juritz_minimal_2022}. A recent study has generalized this picture to complex templating networks with multiple assembly and disassembly pathways, showing that copying accuracy is constrained by differences in their free-energy changes \cite{qureshi_thermodynamic_2026}.
This leaves open the question of how competing pathways, which can generate, dilute or erase information independently of the templated process, determine the efficiency with which 
chemical free energy is converted into sequence information. 

Moreover, template copying differs from most previously studied biochemical copying systems in a second respect: copying changes the number of information-bearing molecules. In push–pull networks, for example, a fixed population of readout molecules switches between internal states, so that fuel consumption changes the stored information without changing the number of readouts \cite{govern_optimal_2014,ouldridge_thermodynamics_2017}. Template copying instead assembles new polymers, and the chemical drive can therefore alter both their sequence distribution and their total abundance. 
By construction, studies modeling isolated templated copy events can not describe the contribution of total polymer abundance \cite{andrieux_nonequilibrium_2008,gaspard_kinetics_2014,poulton_nonequilibrium_2019,juritz_minimal_2022}.
Together, these considerations suggest that copying efficiency is a network-level quantity that cannot generally be captured by isolated copying processes. 

Here, we investigate the trade-off between fuel usage and accuracy in a thermodynamically consistent ensemble of template copying: the \textit{template-copying ensemble} introduced in \cite{genthon_nonequilibrium_2025}. This ensemble captures these two features in minimal form by providing a population-level description of the competition between a fuel-driven templated assembly–disassembly pathway and passive spontaneous assembly-disassembly pathway. We derive a steady-state lower bound on the free energy dissipated per cycle that extends information-theoretic bounds \cite{landauer_irreversibility_1961,bennett_thermodynamics_1982,ouldridge_fundamental_2017} by an explicit population-maintenance term. For finite templates, this additional cost bounds the copying efficiency away from unity. Our analysis then reveals an accuracy–efficiency trade-off at finite template length. Strikingly, this trade-off can disappear in the long-template limit: unit efficiency and the best accuracy allowed by non-ideal monomer discrimination can be reached simultaneously, without requiring error-free copying, provided that the relative timescale of the templated and spontaneous pathways is tuned. We further show that the kinetics imposed by the fuel and waste reservoirs can set an efficiency upper bound below unity. 
Together, these results identify copying efficiency and accuracy as network-level properties controlled by population dynamics and pathway kinetics. \\

\textbf{Results}

\begin{figure}
    \centering
    \includegraphics[width=\linewidth]{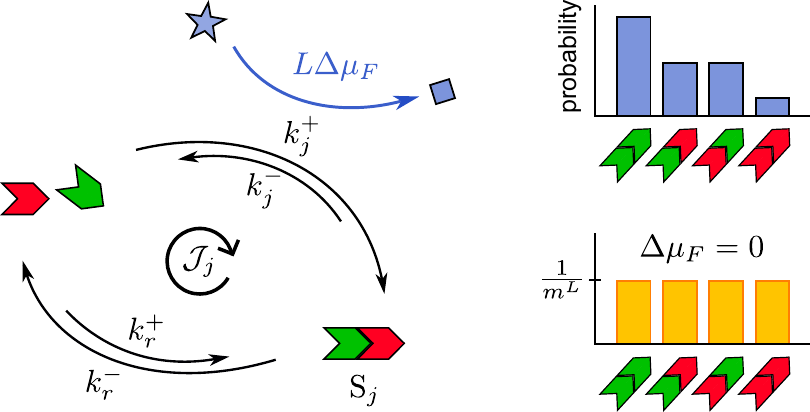}
    \caption{Monomeric sequences can be assembled and disassembled via two pathways: templated with sequence-dependent rates $k_j^{\pm}$, and spontaneous with sequence-independent rates $k_r^{\pm}$. The templated pathway is driven by the free energy $L\Delta \mu_F$ released by fuel (star) degradation into waste (square), and allows for a non-equilibrium sequence distribution (blue). When the system is undriven ($\Delta \mu_F=0$), the sequence distribution is uniform with $p_\mathrm{eq}=1/m^L$. In the schematics, the template (not shown) is of length $L=2$ and monomers are of two types, green and red ($m=2$).}
    \label{fig:cycle}
\end{figure}

\textbf{Model.} In the \textit{template copying ensemble} introduced in \cite{genthon_nonequilibrium_2025}, a system containing one template sequence of length $L$ made of monomeric building blocks of $m$ types is in contact with three particle reservoirs setting the chemical potentials $\mu_M$, $\mu_F$ and $\mu_W$ for monomers, fuel molecules and waste molecules respectively; and with a heat bath at temperature $k_B T=1$. 
Sequences S$_j$ with $j=1...m^L$ can be generated by copying the template, in a process we refer to as templated assembly. This process is driven by the per-monomer free energy $\Delta \mu_F = \mu_F - \mu_W \ge 0$ released by the conversion of fuel molecules into waste molecules. Microscopic reversibility implies that the time-reversed process also exists, which we call templated disassembly. 
In order to focus on universal features of copying, we coarse-grain molecular details of the sequential steps of replication such as replication initiation \cite{poulton_edge-effects_2021}, copy elongation \cite{andrieux_nonequilibrium_2008} and strand separation \cite{juritz_minimal_2022} into a one-step templated process, with assembly and disassembly rates $k_j^+$ and $k_j^-$ (\cref{fig:cycle}). 
The templated process can generate accurate copies of the template via the sequence-dependence of kinetic rates $k_j^\pm$.
These rates obey local detailed balance 
\begin{equation}
\label{eq_ldb}
\frac{k_j^+}{k_j^-} = e^{(\Delta \mu_F - \Delta \mu_r)L} \,,
\end{equation}
where $\Delta \mu_r = E_S/L - \mu_M$ is the per-monomer energy associated with the assembly of a single polymer. 
Copies can also be disassembled via other reaction pathways, which are not driven by fuel consumption. This process is typically catalyzed by fuel-independent nucleases, such as DNase I and RNase A \cite{yang_nucleases_2011}. We call this process spontaneous disassembly, and microscopic reversibility implies the existence of spontaneous assembly (\cref{fig:cycle}). This spontaneous pathway is sequence-independent, thus generating random copies, and occurs with rates $k_r^+$ and $k_r^-$ which obey local detailed balance $k_r^+/k_r^- = e^{-\Delta \mu_r L}$. 
Finally, we consider processes where sequence selectivity is kinetically-implemented \cite{leuthausser_statistical_1987,ouldridge_fundamental_2017,genthon_nonequilibrium_2025}, so we choose $\mu_M$ to be independent of the monomer type, and $\Delta \mu_r$ to be independent of sequence $\mathrm{S}_j$ for simplicity.

In the following, we focus on the average population generated by the two stochastic processes, and we call $N_j$ the expected number of copies of sequence S$_j$ in the system (see \cite{genthon_nonequilibrium_2025} for the full distribution). 
Steady-state is reached when the total assembly and disassembly currents, generated by the combined processes, balance for each sequence, $k_j^+ + k_r^+ = N_j(k_j^- + k_r^-)$, which sets the number of copies:
\begin{equation}
    \label{eq_Nj}
    N_j = \frac{k_j^+ + k_r^+}{k_j^- + k_r^-} \,.
\end{equation}
Note that the templated and spontaneous pathways are not individually balanced in steady state, generating cycles occurring at a rate $\mathcal{J}_j = k_j^+ - N_j k_j^- = N_j k_r^- - k_r^+$, which is also the rate of fuel consumption, for sequence $j$ (\cref{fig:cycle}).
We also define the sequence distribution within the population as
\begin{equation}
    \label{eq_pj}
    p_j=\frac{N_j}{N_\mathrm{tot}} \,,
\end{equation}
where $N_\mathrm{tot}=\sum_j N_j$ is the total population size. 

When the system is undriven ($\Delta \mu_F=0$), the templated and spontaneous pathways are individually balanced, currents $\mathcal{J}_j$ vanish and equilibrium is reached. In this case, the copy numbers become sequence-independent and reduce to 
$N_j^\mathrm{eq}=e^{-\Delta \mu_r L}$, so that $N_\mathrm{tot}^\mathrm{eq}=m^L e^{-\Delta \mu_r L}$ and sequence distribution $p_\mathrm{eq}=1/m^L$ is uniform (\cref{fig:cycle}).
\\

\textbf{Information-theoretic copying efficiency.}
The connection between thermodynamics and information has been thoroughly investigated in the past decades \cite{parrondoThermodynamicsInformation2015}. The energetic cost of logically-irreversible information erasure protocols where the system is driven to a lower entropy state has been identified by Landauer \cite{landauer_irreversibility_1961}, and this principle has later been generalized to transformations between non-equilibrium states \cite{bennett_thermodynamics_1982,espositoSecondLawLandauer2011} including in the context of biological template copying \cite{ouldridge_fundamental_2017}. In steady-state thermodynamics, this connection provided new information bounds on dissipation \cite{hartich_stochastic_2014,horowitzThermodynamicsContinuousInformation2014}, including in the context of biochemical copying networks \cite{ouldridge_thermodynamics_2017}. 
Most such bounds concern a fixed set of information-bearing degrees of freedom. In our system, by contrast, the fuel drive also changes the total copy population. We therefore derive an information bound on dissipation containing an additional population-size contribution.

For any sequence $j$, the affinity of an assembly-disassembly cycle, i.e. the dissipated free energy per cycle, is given by the sum of the free energy changes along the templated and spontaneous pathways: $L\Delta \mu_F = \ln(k_j^+/(N_j k_j^-)) + \ln (N_j k_r^-/k_r^+)$. 
In steady state, the net current through the two pathways is $\mathcal{J}_j$, so the total entropy-production rate is $\Pi=L\Delta\mu_F\mathcal{J}/T$, where $\mathcal{J}=\sum_j\mathcal{J}_j$.

In ideal copying, correlations between template and copies are created quasistatically, and dissipation arises when those correlations are lost without being used to extract work \cite{fahn_maxwells_1996,ouldridge_thermodynamics_2017}. In our autonomous cycle on the other hand, dissipation also occurs along the templated pathway. Indeed, copy numbers (\cref{eq_Nj}) are given by the weighted sum $N_j = r_j k_j^+/k_j^- + (1-r_j) k_r^+/k_r^-$, where $r_j=k_j^-/(k_j^- + k_r^-)$, and therefore obey $\min(k_j^+/k_j^-,k_r^+/k_r^-) \leq N_j \leq \max(k_j^+/k_j^-,k_r^+/k_r^-)$. Local detail balance, with $\Delta \mu_F \geq 0$, implies:
\begin{equation}
    \frac{k_r^+}{k_r^-} \leq N_j \le \frac{k_j^+}{k_j^-} \,,
    \label{eq_ineq_Nj}
\end{equation}
so that free energy is dissipated along both pathways: $\ln(k_j^+/(N_j k_j^-))\ge 0$ and $\ln (N_j k_r^-/k_r^+) \ge 0$. 

Averaging the spontaneous contribution to the dissipation over the sequence distribution gives $\sum_j p_j \ln (N_j k_r^-/k_r^+) = L \Delta H + \ln(N_\mathrm{tot}/N_\mathrm{tot}^\mathrm{eq})$, where $\Delta H=H[p_\mathrm{eq}]-H[p]$ is the difference in per-monomer Shannon entropy between the non-equilibrium steady-state sequence distribution, $H[p]=- (1/L) \sum_{j=1}^{m^L} p_j \ln p_j$, and the equilibrium sequence distribution, $H[p_\mathrm{eq}] = \ln m$.  
Bounding the templated contribution to the dissipation with the right hand side of \cref{eq_ineq_Nj} then leads to a population-size-corrected information bound on the per-cycle per-monomer dissipated free energy:
\begin{equation}
\label{eq_Landauer}
    \Delta \mu_F \geq \Delta H + \frac{1}{L}\ln \frac{N_\mathrm{tot}}{N_\mathrm{tot}^\mathrm{eq}} \,.
\end{equation}
The system is maintained away from equilibrium at a cost larger than a sum of two contributions: 
an information-theoretic distance $\Delta H$ between sequence distributions, which we call \textit{information content} in the following, and an overhead cost to maintain the population above its equilibrium size, which we call the \textit{grand-canonical population cost} in the following.
Both contributions are positive, since the equilibrium distribution maximizes the Shannon entropy, and the total population size reaches its minimum at equilibrium (left hand side of \cref{eq_ineq_Nj}).
The difference between $\Delta \mu_F$ and its lower bound comes from the dissipation along the templated pathway. 

While population-size corrections to the minimum irreversible work done along transformations of open systems induced by external protocols have been derived in chemical thermodynamics \cite{rao_nonequilibrium_2016}, to the best of our knowledge, no previous steady-state information bound contains grand-canonical population corrections like \cref{eq_Landauer}. 

Finally, we define the efficiency of the transduction of external free energy into information \cite{poulton_nonequilibrium_2019}:
\begin{equation}
    \label{eq_eff}
    \eta=\frac{\Delta H}{\Delta \mu_F} \,.
\end{equation}
At finite template length $L$, this efficiency is bounded away from $1$ by the grand-canonical population cost in \cref{eq_Landauer}:
\begin{equation}
    \label{eq_eff_bound}
    \eta \leq 1 - \frac{1}{\Delta \mu_F L}\ln\frac{N_\mathrm{tot}}{N_\mathrm{tot}^\mathrm{eq}} \leq 1 \,.
\end{equation}

The connection between dissipation, information and population size extends beyond \cref{eq_Landauer}, while the information-theoretic and dissipation measures entering the bound depend on the copying process (SI I.).
When different sequences have different assembly energies $\Delta\mu_r(j)$, the equilibrium distribution $p_\mathrm{eq}(j)=e^{-\Delta \mu_r(j) L}/\sum_i e^{-\Delta \mu_r(i) L}$ is no longer uniform. The information content entering the bound is then measured by the Kullback-Leibler divergence $D_{KL}(p|p_\mathrm{eq})=(1/L)\sum_j p_j\ln(p_j/p_\mathrm{eq}(j))\geq0$, which reduces to $\Delta H$ when all sequences have the same assembly energy.
When different sequences are driven by different fuel drives $\Delta\mu_F(j)$, the information content remains $D_{KL}(p|p_\mathrm{eq})$, but the bound applies to the population-averaged drive $\langle\Delta\mu_F\rangle_p=\sum_j p_j\Delta\mu_F(j)$. This quantity generally differs from the current-weighted drive entering the per-cycle entropy production, $\Pi/\mathcal J=(L/T)\sum_j(\mathcal J_j/\mathcal J)\Delta\mu_F(j)$, so the bound no longer directly constrains the latter.
Moreover, if the system contains a pool of templates which generate multiple templated pathways with common fuel drive but potentially different kinetics, then the bound remains unchanged since the contributions of all templated pathways can be combined into effective assembly and disassembly rates that obey the same local detailed balance relation.
These generalized bounds motivate corresponding definitions of copying efficiency.
In the following, we restrict our analysis to the case of uniform-equilibrium, single-template, and sequence-independent drive described by \cref{eq_Landauer,eq_eff}. \\

\textbf{Kinetic sequence selection.}
To further quantify copying efficiency, we now need to detail how sequence selection is kinetically implemented in the templated process. 
Local detailed balance fixes the ratio of the templated assembly and disassembly rates (\cref{eq_ldb}), but leaves their common kinetic factor unconstrained. This factor can therefore encode sequence selectivity. We first consider a parametrization in which the fuel drive acts entirely on templated assembly, leaving the templated disassembly independent of $\Delta \mu_F$:
\begin{equation}
\label{eq_kj}
    k_j^- = k_0 e^{-a(x_j-x_0)L\theta(x_j-x_0)}\,.
\end{equation}
The corresponding assembly rate $k_j^+$ is then determined by \cref{eq_ldb}. In a later section, we consider more general fuel and waste reservoir kinetics by allowing both templated assembly and disassembly rates to depend explicitly on $\Delta\mu_F$.
In \cref{eq_kj}, the rates depend on sequences only via their error fractions $x_j$ (number of incorrect monomers/length), so that inaccurate copies are assembled and disassembled exponentially slower than accurate copies. We call \textit{specificity} the rate $a \ge 0$ of this exponential decay, which measures the ability of the copying mechanism (as provided e.g. by a polymerase or a ribosome) to discriminate between correct and incorrect monomers. We introduced a scaling factor $e^{a x_0 L}$ for the templated rates which allows us to shift the overall timescale of the templated process relative to that of the spontaneous process, thus modulating the prevalence of one pathway in our copying network, by varying the real number $x_0$.
Finally, to prevent $k_j^-$ from diverging in the large $L$ limit for low-error sequences, we introduced a cut-off at error fraction $x_0$ through Heaviside function $\theta$, below which the rate reduces to the $L$-independent prefactor $k_0$ for all sequences. 
In the following, we therefore refer to $x_0$ as the \textit{error threshold}.
This rate parametrization allows for low-error sequences of varying degrees of accuracy ($x_j\le x_0$) to be assembled without any kinetic penalty. 

Moreover, we consider that the difference in energy between the monomers and the polymer, $\Delta \mu_r$, does not play any role in the competition between the templated and spontaneous processes. Therefore, the exact dependence of the individual rates on $\Delta \mu_r$ will be irrelevant in the following as long as it is the same for the two processes. We thus set $k_r^+=k_r e^{-\Delta \mu_r L}$ and $k_r^-=k_r$, where $k_r$ is a $L$-independent prefactor. Without loss of generality, in the following we consider the case $k_r \le k_0$, where the opposite choice leads to equivalent results with vanishing finite-$L$ corrections (SI II.).

For each sequence $j$, the number of copies $N_j$ is determined by the competition between the two pathways (\cref{eq_Nj}). Selectivity with specificity $a$ arises for sequences for which assembly is predominantly templated, $k_r^+ \ll k_j^+$, and for which disassembly is predominantly spontaneous, $k_j^- \ll k_r^-$, so that $N_j \sim k_j^+/k_r^-$ decays with error fraction $x_j$. In the large $L$ limit, disassembly becomes predominantly spontaneous for sequences with error fractions $x_j>x_m$ where $x_m=x_0 + \epsilon_L$ (\cref{eq_kj}) with $\epsilon_L=\ln(k_0/k_r)/(aL)$. \\

\textbf{Phase diagrams for accuracy and efficiency.}
\begin{figure*}
    \centering
    \includegraphics[width=\linewidth]{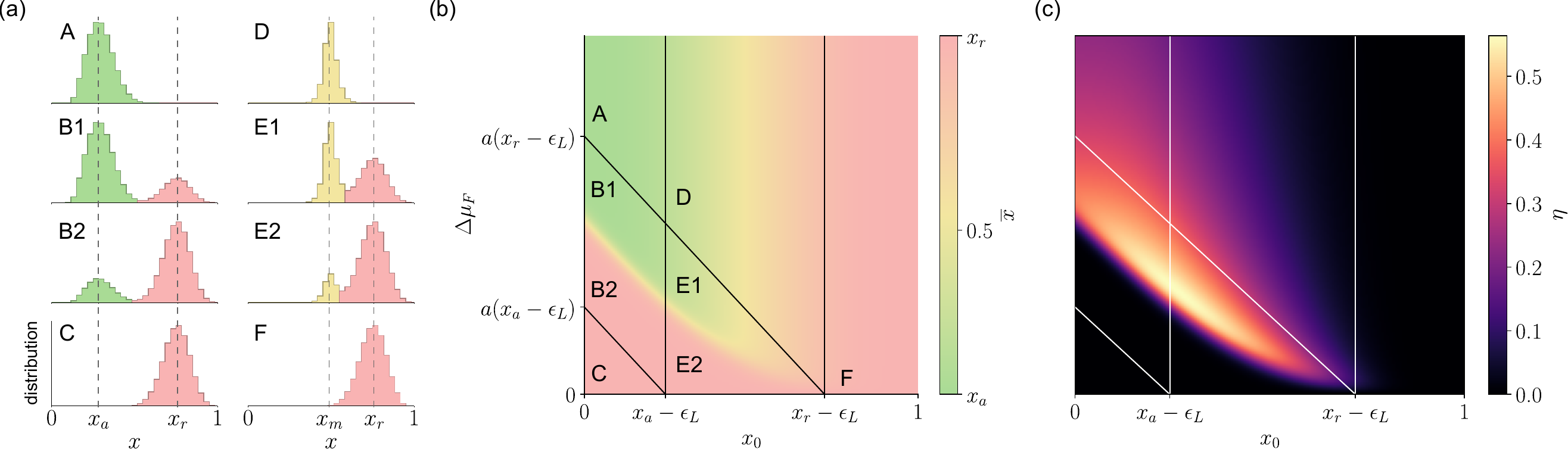}
    \caption{Phase diagrams for accuracy and efficiency of copying. 
    (a) Phases A-F are characterized by the presence of subpopulations of random (red), intermediate (yellow) and accurate (green) copies. Examples of distributions of error fractions are shown here for given points $(x_0,\Delta \mu_F)$ in these phases. Varying $x_0$ makes the peak at $x_m$ move between $x_a$ and $x_r$ in phases D, E1 and E2. The scale of the $y$-axis is normalized to the highest peak for each phase.
    (b) Phase diagram for accuracy (mean error fraction) $\bar{x}$. 
    (c) Phase diagram for efficiency $\eta$. The $y$-axis is identical to that of (b).
    (b,c) Fuel drive $\Delta \mu_F \in [0,2]$ and error threshold $x_0 \in [0,1]$ are meshed in $150 \times 150$ point grid. 
    (a-c) $m=4$, $L=30$, $a=2$, $\Delta \mu_r=0$, $k_0=1$, $k_r=0.1$, so that $x_a \approx 0.282$ and $x_r \approx 0.758$.
    }
    \label{fig:phase_diag}
\end{figure*}
We now compute the accuracy (\cref{fig:phase_diag}b), defined by the mean error fraction $\bar{x}=\sum_j p_j x_j$, and efficiency $\eta$ (\cref{fig:phase_diag}c) of the copying mechanism when varying the free energy drive $\Delta \mu_F$ and the error threshold $x_0$, for fixed template length $L$, specificity $a$, free energy $\Delta \mu_r$, number of monomer types $m$ and kinetic prefactors $k_0$ and $k_r$.

Accuracy varies between error fractions $x_r$ and $x_a$, given at first order in $1/L$ by $x_i = x_i^{(0)} + (2 x_i^{(0)}-1)/(2L) + o \lp L^{-1} \rp$ for $i \in \{r,a\}$, with $x_r^{(0)}=(m-1)/m$ and $x_a^{(0)}=1/(1+e^{a}/(m-1))$. These values respectively correspond to the equilibrium accuracy obtained by picking monomers at random and to the best attainable accuracy for a copying mechanism with specificity $a$, which is such that $x_a^{(0)} \to x_r^{(0)}$ when $a \to 0$ (non-specific copying) and $x_a^{(0)} \to 0$ when $a \to \infty$ (error-free copying). 
Note that we call error-free copying the limit where the best attainable \textit{population-averaged} error fraction, $\bar{x}$, is zero, thus perfectly selecting the template sequence, while the template process itself is not error-free when $x_0>0$.  
We identify different regions in the phase diagrams, characterized by the presence of subpopulations of accurate, random and intermediate copies, associated with distributions of error fractions peaked around $x_a$, $x_r$ and $x_m$, respectively (\cref{fig:phase_diag}a, SI II.). 

The transition from randomness (C) to accuracy (A) when increasing fuel drive $\Delta \mu_F$, which goes through a region of phase coexistence of random and accurate copies (B2-B1), has been discussed in details in \cite{genthon_nonequilibrium_2025} (for $x_0=0$), and the other transitions are analyzed in SI II. 
The accuracy of copies is determined by the competition between the templated and spontaneous processes for both assembly and disassembly, in which varying $x_0$ has two effects. First, increasing $x_0$ speeds up templated assembly, which can improve accuracy in regions of phase co-existence by enhancing the subpopulation of non-random copies at fixed $\Delta \mu_F$ (transitions B2 $\to$ B1 and E2 $\to$ E1). The second and main effect of increasing $x_0$ is to speed up templated disassembly, 
making spontaneous disassembly negligible for an increasing number of sequences. For these sequences, the templated pathway is individually balanced, which generates an equilibrium distribution and thus reduces accuracy (transitions A $\to$ D $\to$ F). 

The efficiency is null in regions C and F of random copying since no information is transmitted, and it is non-zero in regions A and D of accurate and intermediate copying (\cref{fig:phase_diag}c). In the latter however, the efficiency is limited by the high cost necessary to select a single subpopulation. Maximum efficiency $\eta_\mathrm{max}$ is thus reached in regions of phase coexistence B1 or E1, where a subpopulation of random copies exists but is dominated. \\

\textbf{Efficiency-accuracy trade-off.} 
\begin{figure*}
    \centering
    \includegraphics[width=\linewidth]{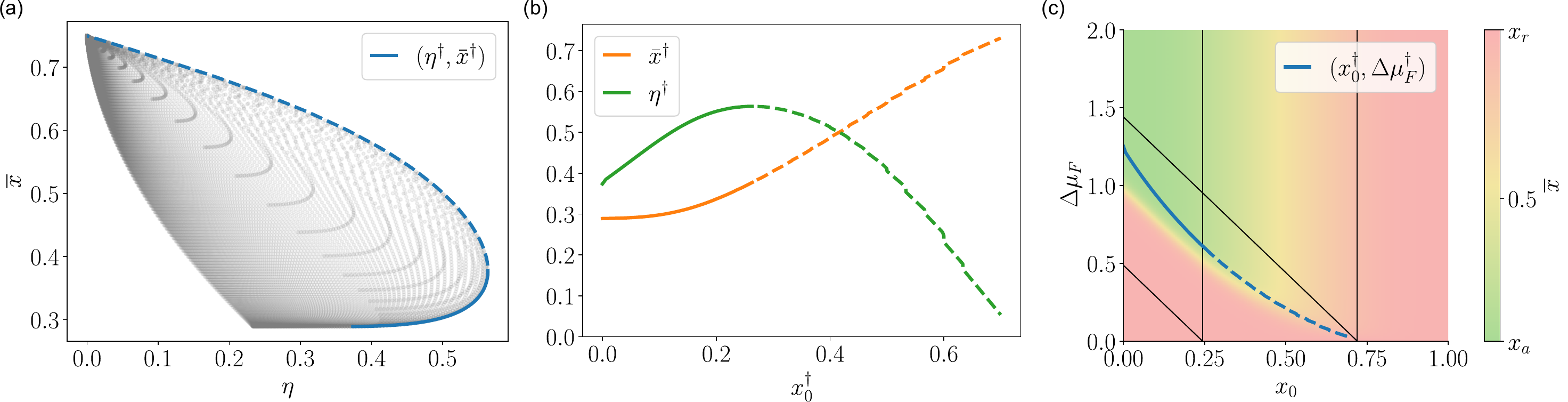}
    \caption{Accuracy-efficiency trade-off. 
    (a) The accuracy-efficiency fronts (blue) computed by numerically minimizing $J_l$ (\cref{eq_paret_obs}) and $J_u$ fit the envelope of the scatter plot (gray) where each dot is one point in the $150 \times 150$ mesh of $\Delta \mu_F \in [0,2]$ and $x_0 \in [0,1]$. 
    (b) Accuracy $\bar{x}^\dagger$ (orange) and efficiency $\eta^{\dagger}$ (green) along the fronts against error threshold $x_0^\dagger$ generating the fronts. 
    (c) Parameters $(x_0^\dagger,\Delta \mu_F^\dagger)$ generating the fronts superimposed with phase diagram \cref{fig:phase_diag}b show that they belong in the regions of phase coexistence. 
    (a-c) The trade-off and non-trade-off parts of the front are shown with solid and dashed lines respectively. $m=4$, $L=30$, $a=2$, $\Delta \mu_r=0$, $k_0=1$ and $k_r=0.1$.}
    \label{fig:trade_off}
\end{figure*}
Plotting accuracy against efficiency, computed in \cref{fig:phase_diag}b,c, reveals a trade-off between efficiency $\eta \in [0,\eta_\mathrm{max}]$ and accuracy $\bar{x} \in [x_a,\bar{x}_{\eta_\mathrm{max}}]$ (\cref{fig:trade_off}a, gray), with accuracy at maximum efficiency 
$\bar{x}_{\eta_\mathrm{max}}$. Note that the left front of the scatter plot is not meaningful but comes from the bounds on the explored parameter values $(\Delta \mu_F,x_0)$ in \cref{fig:phase_diag}b,c.

To derive the efficiency-accuracy trade-off curve (\cref{fig:trade_off}a, solid blue), or Pareto front, we numerically minimize the observable
\begin{equation}
    \label{eq_paret_obs}
    J_l(\Delta \mu_F,x_0)=\alpha \bar{x} - (1-\alpha) \eta
\end{equation}
when varying the weight $\alpha \in [0,1]$ \cite{miettinen_nonlinear_1998}. 
Note that the front stops at non-zero efficiency on the left only because of the range $x_0\in[0,1]$ over which we minimize $J_l$, and could be extended by allowing negative $x_0$.
The upper-part of the envelope is not a trade-off front, but is also informative as it shows the worst accuracy $\bar{x} \in [\bar{x}_{\eta_\mathrm{max}},x_r]$ possible for any given accessible efficiency. 
The upper branch (\cref{fig:trade_off}a, dashed blue) is similarly derived by minimizing $J_u(\Delta \mu_F,x_0)=-\alpha \bar{x} - (1-\alpha) \eta$. 

We write ($\bar{x}^\dagger$,$\eta^\dagger$) for the accuracy and efficiency along the entire front (lower and upper parts), and $(x_0^\dagger,\Delta \mu_F^\dagger)$ for the error threshold and fuel drive generating this front. 
Optimal parameters $(x_0^\dagger,\Delta \mu_F^\dagger)$ belong to the regions of phase coexistence, slightly above the narrow yellow region where the dominating error fraction peak switches between random and accurate/intermediate (\cref{fig:trade_off}c).

This analysis shows that copying is most accurate when $x_0 \to 0$ (\cref{fig:trade_off}b),
which is when all sequences are predominantly disassembled through the spontaneous pathway.
In this limit, the kinetic penalty for the templated assembly of accurate copies has to be compensated for by fuel drive $\Delta \mu_F$, which leads to small efficiencies along the Pareto front.
When reducing this kinetic penalty by increasing $x_0$, efficiency improves because less fuel is needed to balance the penalty and ensure that templated assembly dominates spontaneous assembly for those sequences. However, increasing $x_0$ also allows for accurate copies to be disassembled faster via the templated pathway than the spontaneous pathway, leading to a reduced accuracy. 
Further increasing $x_0$ continues reducing accuracy for the same reason, and at the same time reduces efficiency because the necessary fuel drive $\Delta \mu_F$ decreases slower than $\Delta H$.

Importantly, the phase diagrams, the trade-off and their analyses are qualitatively unchanged by the plateau imposed for the templated rates of sequences with error fractions $x_j<x_0$ (\cref{eq_kj}). Indeed, for those sequences, $N_j \sim k_0 e^{(\Delta \mu_F - \Delta \mu_r)L}/(k_0+k_r)$ is by definition sequence-independent. 
Had we allowed unbounded templated rates with the simpler model $k_j^-=k_0 \exp [-a(x_j-x_0)L]$, in the large $L$ limit the templated pathway would have dominated both assembly and disassembly for sequences with $x_j<x_0$, and their copy numbers would have been $N_j \sim k_j^+/k_j^- = e^{(\Delta \mu_F - \Delta \mu_r)L} $, which are again sequence-independent because the sequence-dependent symmetric factor $k_j^-$ cancels in the ratio. 
The absolute numbers of copies of those sequences would however be scaled by a non-exponential factor $(k_0+k_r)/k_0\ge 1$ which is sub-leading in the large $L$ limit. This could slightly shift $\bar{x}$ and $\Delta H$ by biasing population averages towards sequences with $x_j<x_0$, $\Delta \mu_F$ by altering the grand canonical population cost (\cref{eq_Landauer}), and thus efficiency $\eta$, in the case where this set of sequences does not have a vanishing weight in the population. 
We show that this effect is negligible for the efficiency-accuracy fronts in SI II.
The plateau will have a leading-order effect, imposing qualitatively different efficiency limits, when considering the role of fuel and waste reservoir kinetics in a later section.
\\

\textbf{Unit efficiency is reached for long templates.}
\begin{figure*}
    \centering
    \includegraphics[width=0.7\linewidth]{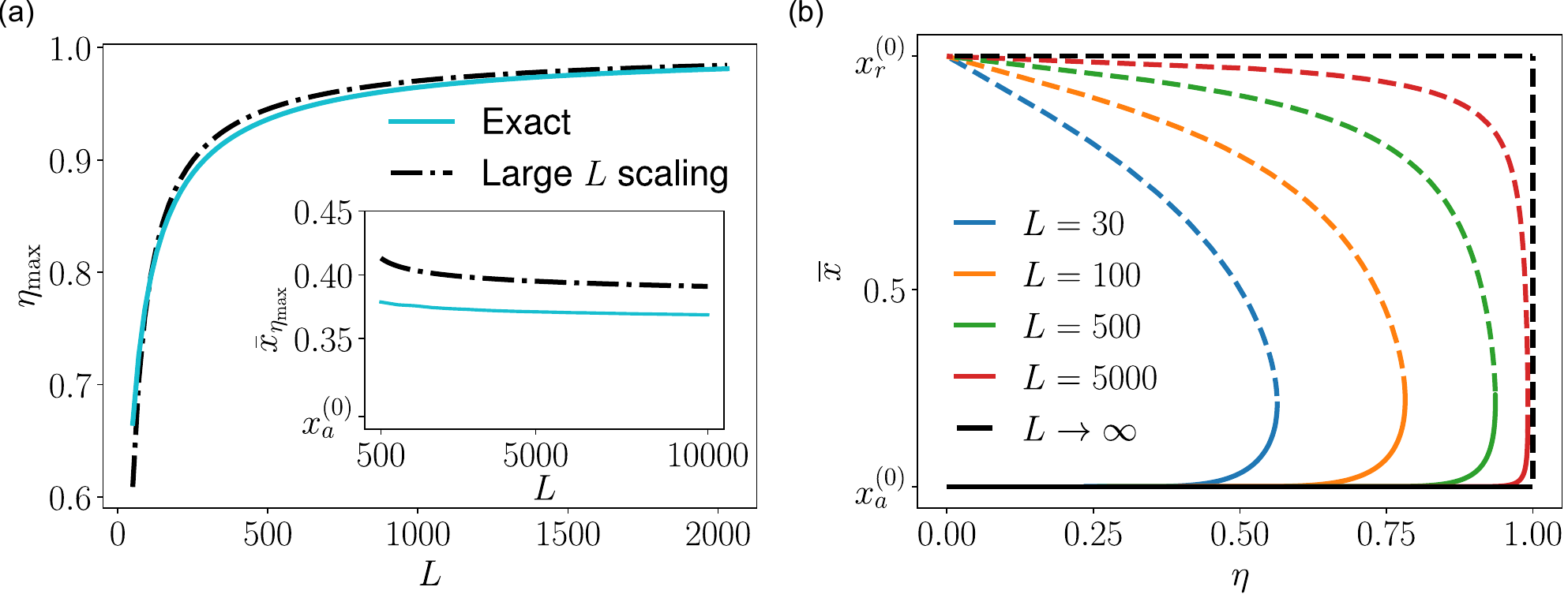}
    \caption{Maximum efficiency and trade-off vs template length $L$. 
    (a) The large-$L$ prediction for maximum efficiency (\cref{eq_eta_max}, dash-dotted black) is in good agreement with the exact numerical maximization of the efficiency (solid blue). 
    Inset: the large-$L$ prediction for the accuracy at maximum efficiency (\cref{eq_x_eta_max}, dash-dotted black) and its limit $x_a^{(0)} \approx 0.289$ are approached very slowly.
    (b) Upper (dashed) and lower (solid) accuracy-efficiency fronts shift to larger efficiencies and become flatter near $\eta=1$ as $L$ increases. 
    (a,b) $m=4$, $a=2$, $\Delta \mu_r=0$, $k_0=1$, $k_r=0.1$.}
    \label{fig:trade_off_vs_L}
\end{figure*}
Although the full lower and upper fronts (\cref{fig:trade_off}) do not admit a closed analytical form, the point of maximum efficiency can be characterized for long templates. Computing the maximum efficiency is a difficult two-variable optimization problem, $\eta_\mathrm{max} = \underset{(\Delta \mu_F,x_0)}{\mathrm{max}} \eta$, which reduces to a single-variable optimization problem for long templates (SI III.):
\begin{equation}
    \eta_\mathrm{max}= \underset{x_0}{\mathrm{max}} \lbk 1 - \frac{1+\mathcal{S}(x_0)+\ln(L \Delta \mu_F^\circ(x_0))}{L \Delta \mu_F^\circ(x_0)}\rbk + O\lp \frac{\ln^2 L}{L^2}\rp \,.
    \label{eq_eta_max_x0_main}
\end{equation}
Here, three contributions explain the deviation of the maximum efficiency from its upper bound $1$: 
(i) the factor $1$ in the fraction accounts for the entropy increase due to the remaining subpopulation of random copies in the total population; 
(ii) $\mathcal{S}(x_0)$ quantifies the increase in the entropy of the subpopulation of intermediate copies due to the smoothness of sequence selectivity, which is related to finite specificity $a$; and 
(iii) $\ln(L \Delta \mu_F^\circ(x_0))/L = \ln(N_\mathrm{tot}/N_\mathrm{tot}^\mathrm{eq})/L +O(\ln L/L^2)$ is the grand-canonical population cost of maintaining the total population size above its equilibrium value, where $\Delta \mu_F^\circ(x_0)$ is the fuel drive at which the numbers of copies in the subpopulations of random and intermediate copies are equal. 
Closed form expressions of $\mathcal{S}(x_0)$ and $\Delta \mu_F^\circ(x_0)$ are provided in the SI III. 

Working out the maximization over $x_0$, we derive a closed form expression for the maximum efficiency up to the second leading order in $L$ (SI III.):
\begin{equation}
    \eta_\mathrm{max} = 1 - \frac{\ln L + \frac{2 a}{\sqrt{C_a I_a}} \sqrt{\ln L}}{L I_a} + O \lp \frac{1}{L} \rp \,.
    \label{eq_eta_max}
\end{equation}
Here, $I_a$ is the information content in regions of accurate copying in the limit $L\to \infty$, where only accurate copies are selected and the distribution of error fractions is infinitely peaked at $x_a^{(0)}$; and $C_a=1/[x_a^{(0)}(1-x_a^{(0)})]$ is a constant. 
The leading order term $\ln(L)/L$ is the grand-canonical population cost, and the subleading term comes from the combination of two contributions: the leading order of the selectivity smoothness $\mathcal{S}$, and the equal-coexistence fuel drive $\Delta \mu_F^\circ(x_0)$. The contribution from the remaining subpopulation of random copies is absorbed in the correction $O(1/L)$, together with subleading terms from $\mathcal{S}$ which cannot be resolved without fine-grained details of the model. 

This result shows that, while the grand-canonical population correction is the main factor which lowers copying efficiency for finite $L$, it becomes negligible compared to the non-vanishing fuel drive $\Delta \mu_F$ and information content $\Delta H$ at maximum efficiency in the large $L$ limit, and hence $\eta_\mathrm{max} \to 1$. 
The agreement between \cref{eq_eta_max} and the exact numerical maximum efficiency is shown in \cref{fig:trade_off_vs_L}a.

The accuracy at maximum efficiency converges to the accurate error fraction $x_a^{(0)}$ from above as (SI III.):
\begin{equation}
    \bar{x}_{\eta_\mathrm{max}} = x_a^{(0)} + \sqrt{I_a C_a^{-1}} \ln(L I_a)^{-1/2} + O\lp \ln(L I_a)^{-3/4} \rp \,.
    \label{eq_x_eta_max}
\end{equation}
In the limit $L \to \infty$ we find that both $\bar{x}_{\eta_\mathrm{max}} \to x_a^{(0)}$ and $\eta_\mathrm{max} \to 1$ reach best attainable accuracy and optimal efficiency simultaneously. 
This means that the efficiency-accuracy trade-off derived for finite $L$ vanishes in the large $L$ limit.
Since the error threshold which maximizes \cref{eq_eta_max_x0_main} and the accuracy at maximum efficiency are asymptotically equal (SI III.), this simultaneous optimization is obtained for $x_0=x_a^{(0)}$. This optimal choice of $x_0$ can be understood intuitively as the error threshold
for which accurate copies with error fraction $x_a^{(0)}$ are not kinetically penalized in the templated process (\cref{eq_kj}) while still ensuring a regime of accurate copying with $x_0 \le x_a^{(0)}$ (\cref{fig:phase_diag}b). 

In practice, both the limit and the leading order behavior of the accuracy at maximum efficiency are approached very slowly (\cref{eq_x_eta_max}), with inverse powers of $\ln L$, and therefore cannot be observed for numerically accessible template lengths $L$ (\cref{fig:trade_off_vs_L}a inset). 
Consequently, this limit is out of reach for realistic biological templates, for which the finite-$L$ accuracy-efficiency trade-off identified above remains the natural regime. \\

\textbf{Entropy production of the optimized template copying network.} 
Unit efficiency can be reached in a non-equilibrium steady-state, because saturation of the information bound $\Delta H \le \Delta \mu_F$ does not force dissipation $\Pi=\mathcal{J} L \Delta \mu_F/T$ to vanish. 
Indeed, our information bound (\cref{eq_Landauer}) constrains the dissipation $L \Delta \mu_F$ \textit{per templated assembly - spontaneous disassembly cycle}, but does not constrain total current $\mathcal{J}$.
This differs from engines which convert input power into output power according to the second law $\Pi_\mathrm{mot}=P_\mathrm{in}+P_\mathrm{out} \ge 0$, with efficiency $\eta=-P_\mathrm{out}/P_\mathrm{in}=1-\Pi_\mathrm{mot}/|P_\mathrm{in}|$ \cite{kedem_degree_1965}. For such power conversion, approaching unit efficiency is only possible in the equilibrium limit $\Pi_\mathrm{mot} \to 0$. 
This fundamental difference between copying networks  and power conversion engines \cite{tu_nonequilibrium_2026} comes from the fact that information content $\Delta H$ is not a thermodynamic force opposing fuel drive in the entropy production rate. 

More precisely, in the limit $\eta_\mathrm{max} \to 1$ and $\bar{x}_{\eta_\mathrm{max}} \to x_a^{(0)}$, the fuel drive is equal to the information content of the population of accurate copies, $\Delta \mu_F \to I_a$, and the population size scales as $N_\mathrm{tot} \sim L I_a N_\mathrm{tot}^\mathrm{eq}$ (SI III.), where we recall that $N_\mathrm{tot}^\mathrm{eq}=m^L  e^{-\Delta \mu_r L}$.
The entropy production rate is given by $\Pi \sim L I_a \mathcal{J}/T $ with total current given by $\mathcal{J} \sim k_r^- N_\mathrm{tot}$ because all accurate copies are assembled via the templated pathway in the selected population. 
Hence, whether dissipation grows or vanishes with $L$ is controlled by the sign of $\ln m - \Delta \mu_r$ independently of the information content $I_a$ of the selected sequence distribution. When $\Delta \mu_r < \ln m$, population size and entropy production increase with $L$ and unit efficiency is reached far from equilibrium, while for $\Delta \mu_r > \ln m$ unit efficiency is reached in the equilibrium limit but for a vanishing number of copies. 
This distinction can motivate alternative performance measures that also account for copy availability or information throughput; a related measure which effectively excludes the vanishing-population regime was considered in \cite{hernandez_information--energy_2026}.

Surprisingly, information copying is also possible in the equilibrium limit with non zero population size, consistent with results from a recent study \cite{qureshi_thermodynamic_2026}. 
This is allowed when each sequence is predominantly assembled and disassembled along a single pathway, so that cyclic fluxes become negligible while information content does not vanish and depends only on sequence abundances imposed by pathway free energy differences. 
This regime, called \textit{pseudo-equilibrium} in \cite{qureshi_thermodynamic_2026}, is achieved with error-free template copying $a=\infty$, for which $k_j^-=k_0$ when $x_j\leq x_0$ and $k_j^-=0$ otherwise, together with the steady-state limit $k_r \to 0$. 
Sequences with $x_j \leq x_0$ equilibrate along the templated pathway with abundance $e^{(\Delta \mu_F - \Delta \mu_r)L}$ as $k_r \to 0$; while sequences with $x_j>x_0$ equilibrate along the spontaneous pathway with abundance $e^{- \Delta \mu_r L}$ for any $k_r>0$, and taking $k_r \to 0$ leaves this stationary abundance unchanged.
This design leads to vanishing entropy production $\Pi \sim k_r M_0 (e^{(\Delta \mu_F - \Delta \mu_r) L}-e^{- \Delta \mu_r L}) L\Delta\mu_F \mathrel{\to} 0$ as $k_r \to 0$, where $M_0$ is the number of sequences equilibrated along the templated pathway; while total population $N_{\mathrm{tot}} \to M_0 e^{(\Delta \mu_F - \Delta \mu_r) L} +(m^L-M_0)e^{- \Delta \mu_r L}$ and information content $\Delta H$ (computed in \cite{qureshi_thermodynamic_2026}) do not vanish.
While thermodynamically allowed, the conditions of error-free copying and infinitely slow spontaneous pathway make this regime unrealistic for biological systems.
\\

\textbf{All accuracies become possible at unit efficiency for long templates.} 
While the accuracy at maximum efficiency is uniquely defined for large but finite $L$ (\cref{eq_x_eta_max}), we observe that both the lower and upper fronts become increasingly flatter near $\eta=1$ when increasing the template length $L$ (\cref{fig:trade_off_vs_L}b), indicating that all accuracies become possible at maximum efficiency for infinite templates. 
This can be explained by the fact that, in the limit $L \to \infty$, regions of phase coexistence (B and E) where the fronts belong (\cref{fig:trade_off}c) disappear as one sub-population outcompetes the other, leading to unimodal distributions of error fractions infinitely peaked around random sequences (B2 and E2), accurate copies (B1) or intermediate copies (E1). 

More precisely, when $x_a^{(0)} \leq x_0 \leq x_r^{(0)}$, sequence distributions become uniform for sequences with the selected error fractions: $p_j=\Omega_{x_0 L}^{-1} \delta(x_j-x_0)$ in E1 and $p_j=\Omega_{x_r L}^{-1} \delta(x_j-x_r)$ in E2, where $\Omega_q=(m-1)^q \binom{L}{q}$ is the number of sequences with $q$ errors and $\delta$ is the Kronecker delta.
The information content in region E1 is therefore $I_0=\ln m - \ln(\Omega_{x_0 L})/L$, and the information content in region E2 vanishes as $\ln \Omega_{x_r L}/L \to \ln m$ when $L\to \infty$.
The phase transition between these unimodal regions E1 and E2 occurs for fuel drive $\Delta \mu_F^*(x_0)$ such that the numbers $N_{x_r}$ and $N_{x_0}$ of random and intermediate copies are equal.
These copy numbers are given by $N_{x_r}=\sum_j N_j \delta(x_j-x_r) = \Omega_{x_r L} N_{j_r}$ and $N_{x_0}=\sum_j N_j \delta(x_j-x_0) = \Omega_{x_0 L} N_{j_0}$, where $j_r$ and $j_0$ are any sequences with error fractions $x_r$ and $x_0$, respectively. 
The transition drive $\Delta \mu_F^*(x_0)$ coincides with $\Delta \mu_F^\circ(x_0)$ in the limit $L \to \infty$ because subpopulations are infinitely peaked around selected error fractions (SI V.).
In the large $L$ limit, intermediate copies are assembled via the templated process and are, by definition (\cref{eq_kj}), disassembled at a constant rate $k_0+k_r^{-}$ (SI II.): $\ln (N_{j_0})/L \sim \ln (k_{j_0}^+ /(k_0 + k_r^-))/L \sim \Delta \mu_F - \Delta \mu_r$; while for random sequences both assembly and disassembly are spontaneous, $\ln (N_{j_r})/L \sim \ln (k_r^+ /k_r^-)/L = - \Delta \mu_r$. 
Therefore, intermediate copies are selected when $\Delta \mu_F \geq \Delta \mu_F^*(x_0)$ with $\Delta \mu_F^*(x_0)=I_0$, which allows for an efficiency $\eta =1$ for all accuracies $\bar{x}=x_0 \in[x_a^{(0)},x_r^{(0)}]$. 

A similar analysis in coexistence regions B1-B2 ($x_0 \leq x_a^{(0)}$) reveals that accurate copies are selected in the limit $L\to\infty$ when the fuel drive is such that $\Delta \mu_F \geq \Delta \mu_F^*(x_0)$ (SI IV.) with 
\begin{equation}
    \label{eq_bound_simple}
    \Delta \mu_F^*(x_0) = I_a + a(x_a^{(0)} -x_0) \,.
\end{equation}
Any choice $x_0<x_a^{(0)}$ limits the efficiency to $\eta \leq 1- a(x_a^{(0)}-x_0)/\Delta \mu_F^*$ because the templated assembly of accurate copies is kinetically penalized (\cref{eq_kj}) and yet the accuracy $x_a^{(0)}$ of accurate copies is not improved because it is specificity-limited.

Finally, we showed that for templates of length $L\to\infty$ the efficiency can reach $\eta=1$ for any accuracy $\bar{x}\in [x_a^{(0)},x_r^{(0)}]$ attainable for a given specificity $a$ of the templated process, making the accuracies at maximum efficiency degenerate. This result holds for any specificity $a$, which includes realistic error-prone biological copying mechanisms with $a<\infty$.
This is in stark contrast with results from \cite{poulton_nonequilibrium_2019} where an efficiency $\eta=1$ is possible only for error-free copying, when free energy differences are infinitely biased towards incorporation of correct monomers into the growing copy. 
This difference arises from the fact that we analyze a copying network with two pathways, unlike the isolated template copying process considered in \cite{poulton_nonequilibrium_2019}. Therefore, more diverse behaviors are observed when varying the relative timescale $x_0$ between the two pathways. 
Indeed, when $x_0=0$, \cref{eq_bound_simple} reduces to the transition drive we previously derived in \cite{genthon_nonequilibrium_2025} and unit efficiency is only possible if $a x_a^{(0)} \to 0$, that is for error-free copying with $a \to \infty$, similarly to the result of \cite{poulton_nonequilibrium_2019}. \\

\textbf{Role of reservoir kinetics.} 
\begin{figure*}
    \centering
    \includegraphics[width=\linewidth]{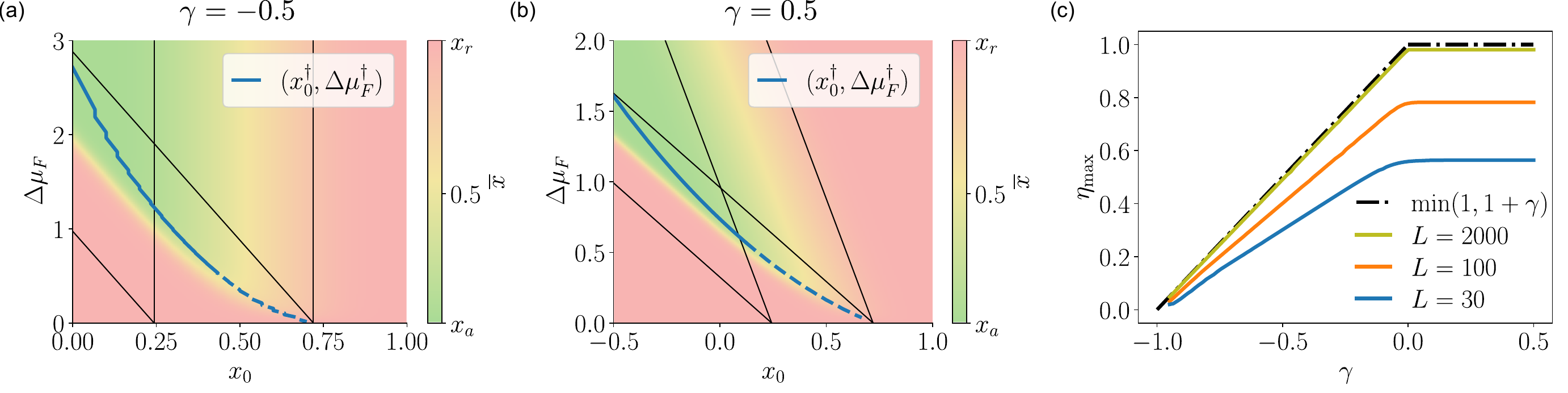}
    \caption{Impact of reservoir kinetics on copying accuracy and efficiency. 
    (a,b) Phase diagram for copying accuracy for $\gamma<0$ and $\gamma>0$. Optimizers $(x_0^\dagger,\Delta \mu_F^\dagger)$ are obtained by minimizing $J_l$ and $J_u$, and steps are explained by the plateau in templated rates $k_j^-$. $L=30$, $k_0=1$, $k_r=0.1$.
    (c) Maximum efficiency approaches theoretical upper bound $\eta \leq \min(1,1+\gamma)$ (\cref{eq_eff_gamma}, dash-dotted black) as $L$ increases for $\gamma \in ]-1,0.5]$. $k_0=k_r=1$.
    (a-c) $m=4$, $a=2$, $\Delta \mu_r=0$.}
    \label{fig:reservoirs}
\end{figure*}
So far we have used kinetic rates where the fuel free energy difference $\Delta \mu_F$ drives templated assembly but leaves templated disassembly unchanged (\cref{eq_kj}). We now consider a more general case where fuel drive also acts on templated disassembly:
\begin{equation}
\label{eq_kj_gamma}
    k_j^- = k_0 e^{-a(x_j-x_0)L\theta(x_j-x_0)} e^{\gamma \Delta \mu_F L}\,.
\end{equation}
The corresponding assembly rate $k_j^+$ is set by local detailed balance (\cref{eq_ldb}).
The coefficient $\gamma$ accounts for the kinetics imposed by the fuel and waste reservoirs. Taking $\gamma>0$ (resp. $\gamma<0$) speeds up (resp. slows down) both templated assembly and templated disassembly compared to their spontaneous counterparts. This parametrization includes common kinetics, like the mass-action law where the rates are proportional to the activities of the reactants, $k_j^+ \propto e^{\mu_F L}$ and $k_j^- \propto e^{\mu_W L}$, obtained with $\gamma=\mu_W/\Delta \mu_F$. 
When $\gamma<-1$, assembly and disassembly are dominated by the spontaneous process for all sequences in the large $L$ limit independently of $\Delta \mu_F$, which prevents the emergence of accurate and intermediate copies. We therefore focus on the case $\gamma>-1$ in the following. 

The cases $\gamma<0$ and $\gamma>0$ are fundamentally asymmetric because of the error fraction plateau in templated rates $k_j^-$ (\cref{eq_kj_gamma}). Any reservoir-induced speed-up of the templated process can be balanced by decreasing the error threshold $x_0$, while a reservoir-induced kinetic penalty of the templated process cannot be compensated by increasing $x_0$ because templated rates saturate for sequences with error fractions below error threshold $x_0$.  
Conceptually, this accounts for the asymmetry between the intrinsic kinetics of the copying machinery (polymerase, ribosome, ...) quantified by $x_0$, which cannot get faster as template length increases in our model, and reservoir-induced kinetics quantified by $\gamma$, which can speed up reactions as template length increases because free energies scale with template length. 
Consequently, the phase diagrams for $\gamma<0$ and $\gamma>0$ look qualitatively different (\cref{fig:reservoirs}a,b, SI II.). For $\gamma<0$, the phase diagram is similar to the one obtained when $\gamma=0$ (\cref{fig:phase_diag}b) but the non-vertical phase borders are tilted so that the fuel drive required to reach regions with intermediate or accurate (sub)populations is larger, which reduces the efficiency. On the other hand, for $\gamma>0$, all phase borders are tilted in a $\gamma$-dependent manner, so that the effects of $x_0$ and $\gamma$ can compensate and the energetics is unchanged.

The steps in the optimal parameter curve $(x_0^\dagger,\Delta \mu_F^\dagger)$ are features of the model, not numerical inaccuracies. Indeed, the plateau in the definition of the templated rates $k_j^-$ (\cref{eq_kj,eq_kj_gamma}) implies a non-analyticity of the derivative $\partial k_j^- /\partial x_0$ at cusp point $x_j=q_j/L$, and thus of the derivative $\partial J /\partial x_0$ at all cusp points $\{q/L\}_{q=0...L}$, where $J=J_l$ or $J_u$. Therefore, a cusp point $q/L$ is a local minimizer of $J$ when $\partial J /\partial x_0 ((q/L)^-)<0$ and $\partial J /\partial x_0 ((q/L)^+)>0$, and the corresponding minimum can be the global minimum. If these two inequalities are fulfilled for a range of weights $\alpha$ in observable $J$, then optimizer $x_0^\dagger$ can remain at the cusp point while optimizer $\Delta \mu_F^\dagger$ changes continuously when $\alpha$ is varied. 

Finally, we show how reservoirs impact the maximum efficiency in the limit $L\to\infty$. Like for the case $\gamma=0$, accuracies at maximum efficiency become degenerate leading to a flat front, which in the case $\gamma \neq 0$ is approaching a reservoir-imposed efficiency upper bound (\cref{fig:reservoirs}c, SI IV.):
\begin{equation}
\label{eq_eff_gamma}
    \eta \leq \min(1, 1+\gamma) \,.
\end{equation}
When fuel and waste reservoirs slow down templated disassembly ($-1<\gamma< 0$), the maximum efficiency is reduced in a $\gamma$-dependent manner; 
while when fuel and waste reservoirs speed up the templated process ($\gamma \geq 0$), an efficiency $\eta=1$ can be reached for any accuracy $\bar{x} \in [x_a^{(0)},x_r^{(0)}]$. 
In the latter case, maximum efficiency $\eta=1$ at maximum accuracy $\bar{x}=x_a^{(0)}$ is reached for the error threshold $x_0=x_a^{(0)} - \gamma \Delta H /a$ (SI IV.), which is shifted compared to the value $x_0=x_a^{(0)}$ obtained when $\gamma=0$. 
\\

\textbf{Discussion}

Accurate template copying underlies replication, transcription, and translation, and must be achieved while limiting the chemical resources expended in transmitting sequence information. Most theoretical studies of the relation between copying accuracy and energetic efficiency or dissipation have focused on isolated templated processes \cite{andrieux_nonequilibrium_2008,poulton_nonequilibrium_2019}. 
Biochemical template copying systems, however, are reaction networks in which products may also be assembled or disassembled through competing pathways. Moreover, unlike information-processing systems with a fixed number of readout molecules, template copying changes the number of information-bearing objects: the same chemical drive that biases the sequence distribution may also increase the total copy population. 

In this article, we studied these effects using the \textit{template copying ensemble} \cite{genthon_nonequilibrium_2025}, in which a fuel-driven templated pathway competes with a passive spontaneous pathway. 
We derived a population-corrected steady-state bound on the free energy dissipation per assembly-disassembly cycle, which reflects that both encoding information in polymer sequences and maintaining the population of copies above its equilibrium size generate dissipation. 
We then showed that the competition between pathways produces an accuracy-efficiency trade-off at finite template length. Our asymptotic analysis identifies population maintenance as the leading limitation to efficiency for long but finite templates.
The accuracy at maximum efficiency remains below the best attainable accuracy at finite $L$, but approaches it as $L$ increases. 
Strikingly, in the limit of infinitely long templates, the trade-off disappears: for the reservoir kinetics considered initially, unit efficiency can be attained at the best accuracy allowed by an error-prone copying mechanism. More generally, all accuracies attainable at fixed template kinetic specificity become compatible with unit efficiency in this limit. 
Allowing the fuel and waste reservoirs to affect the symmetric part of the templated assembly and disassembly rates further shows that reservoir kinetics can reduce the maximum efficiency.

Our results show that the accuracy and energetic efficiency of template copying cannot be inferred from the properties of the templated process in isolation, but depend on how this process is embedded in the full reaction network. 
In our model, varying the relative timescale of the templated and spontaneous pathways is what permits unit efficiency at the best accuracy allowed by an error-prone copying mechanism, even without modifying the intrinsic monomer discrimination ability of the copying mechanism. 
This result illustrates a fundamental difference between equilibrium and nonequilibrium systems: nonequilibrium systems can use changes in reaction rates to modulate their steady-state distributions \cite{tu_nonequilibrium_2026}. 
Conversely, the relative timescale of the two pathways cannot always be freely tuned: when the fuel and waste reservoirs slow down the templated process, they impose an additional constraint on the maximum efficiency.
Together, these results identify pathway competition and reservoir kinetics as determinants of copying performance. 
Beyond template copying, we expect the population-size correction derived here to be relevant whenever the same non-equilibrium drive both powers information processing and controls the abundance of the information-bearing components.

A recent study also emphasized the importance of analyzing copying networks with multiple pathways
\cite{qureshi_thermodynamic_2026}. Their analysis revealed that information copying with a non-vanishing number of information-bearing molecules is possible even with vanishing entropy production, following from the fact that template catalytic activities are unconstrained by the second law. This \textit{pseudo-equilibrium} regime however requires infinitely slow spontaneous reactions, a condition we also recover in our framework. Biological copying systems may therefore operate away from \textit{pseudo-equilibrium} not because steady-state accuracy strictly requires a large cyclic flux, but because rapid turnover and responsiveness are themselves essential. 
This discussion sheds light on an important performance dimension not captured by accuracy and energetic efficiency alone.
A natural extension of the present work would be to derive joint bounds involving accuracy, energetic efficiency, and relaxation time.


\begin{thebibliography}{36}%
	\makeatletter
	\providecommand \@ifxundefined [1]{%
		\@ifx{#1\undefined}
	}%
	\providecommand \@ifnum [1]{%
		\ifnum #1\expandafter \@firstoftwo
		\else \expandafter \@secondoftwo
		\fi
	}%
	\providecommand \@ifx [1]{%
		\ifx #1\expandafter \@firstoftwo
		\else \expandafter \@secondoftwo
		\fi
	}%
	\providecommand \natexlab [1]{#1}%
	\providecommand \enquote  [1]{``#1''}%
	\providecommand \bibnamefont  [1]{#1}%
	\providecommand \bibfnamefont [1]{#1}%
	\providecommand \citenamefont [1]{#1}%
	\providecommand \href@noop [0]{\@secondoftwo}%
	\providecommand \href [0]{\begingroup \@sanitize@url \@href}%
	\providecommand \@href[1]{\@@startlink{#1}\@@href}%
	\providecommand \@@href[1]{\endgroup#1\@@endlink}%
	\providecommand \@sanitize@url [0]{\catcode `\\12\catcode `\$12\catcode
		`\&12\catcode `\#12\catcode `\^12\catcode `\_12\catcode `\%12\relax}%
	\providecommand \@@startlink[1]{}%
	\providecommand \@@endlink[0]{}%
	\providecommand \url  [0]{\begingroup\@sanitize@url \@url }%
	\providecommand \@url [1]{\endgroup\@href {#1}{\urlprefix }}%
	\providecommand \urlprefix  [0]{URL }%
	\providecommand \Eprint [0]{\href }%
	\providecommand \doibase [0]{https://doi.org/}%
	\providecommand \selectlanguage [0]{\@gobble}%
	\providecommand \bibinfo  [0]{\@secondoftwo}%
	\providecommand \bibfield  [0]{\@secondoftwo}%
	\providecommand \translation [1]{[#1]}%
	\providecommand \BibitemOpen [0]{}%
	\providecommand \bibitemStop [0]{}%
	\providecommand \bibitemNoStop [0]{.\EOS\space}%
	\providecommand \EOS [0]{\spacefactor3000\relax}%
	\providecommand \BibitemShut  [1]{\csname bibitem#1\endcsname}%
	\let\auto@bib@innerbib\@empty
	\bibitem [{\citenamefont {Goldsby}\ \emph {et~al.}(2002)\citenamefont
		{Goldsby}, \citenamefont {Hays}, \citenamefont {Chen}, \citenamefont
		{Olmsted}, \citenamefont {Slayton}, \citenamefont {Spangrude},\ and\
		\citenamefont {Preston}}]{goldsby_high_2002}%
	\BibitemOpen
	\bibfield  {author} {\bibinfo {author} {\bibfnamefont {R.~E.}\ \bibnamefont
			{Goldsby}}, \bibinfo {author} {\bibfnamefont {L.~E.}\ \bibnamefont {Hays}},
		\bibinfo {author} {\bibfnamefont {X.}~\bibnamefont {Chen}}, \bibinfo {author}
		{\bibfnamefont {E.~A.}\ \bibnamefont {Olmsted}}, \bibinfo {author}
		{\bibfnamefont {W.~B.}\ \bibnamefont {Slayton}}, \bibinfo {author}
		{\bibfnamefont {G.~J.}\ \bibnamefont {Spangrude}},\ and\ \bibinfo {author}
		{\bibfnamefont {B.~D.}\ \bibnamefont {Preston}},\ }\bibfield  {title}
	{\bibinfo {title} {High incidence of epithelial cancers in mice deficient for
			{DNA} polymerase $\delta$ proofreading},\ }\href
	{https://doi.org/10.1073/pnas.232340999} {\bibfield  {journal} {\bibinfo
			{journal} {Proceedings of the National Academy of Sciences}\ }\textbf
		{\bibinfo {volume} {99}},\ \bibinfo {pages} {15560} (\bibinfo {year}
		{2002})}\BibitemShut {NoStop}%
	\bibitem [{\citenamefont {Vermulst}\ \emph {et~al.}(2015)\citenamefont
		{Vermulst}, \citenamefont {Denney}, \citenamefont {Lang}, \citenamefont
		{Hung}, \citenamefont {Moore}, \citenamefont {Moseley}, \citenamefont
		{Thompson}, \citenamefont {Madden}, \citenamefont {Gauer}, \citenamefont
		{Wolfe}, \citenamefont {Summers}, \citenamefont {Schleit}, \citenamefont
		{Sutphin}, \citenamefont {Haroon}, \citenamefont {Holczbauer}, \citenamefont
		{Caine}, \citenamefont {Jorgenson}, \citenamefont {Cyr}, \citenamefont
		{Kaeberlein}, \citenamefont {Strathern}, \citenamefont {Duncan},\ and\
		\citenamefont {Erie}}]{vermulst_transcription_2015}%
	\BibitemOpen
	\bibfield  {author} {\bibinfo {author} {\bibfnamefont {M.}~\bibnamefont
			{Vermulst}}, \bibinfo {author} {\bibfnamefont {A.~S.}\ \bibnamefont
			{Denney}}, \bibinfo {author} {\bibfnamefont {M.~J.}\ \bibnamefont {Lang}},
		\bibinfo {author} {\bibfnamefont {C.-W.}\ \bibnamefont {Hung}}, \bibinfo
		{author} {\bibfnamefont {S.}~\bibnamefont {Moore}}, \bibinfo {author}
		{\bibfnamefont {M.~A.}\ \bibnamefont {Moseley}}, \bibinfo {author}
		{\bibfnamefont {J.~W.}\ \bibnamefont {Thompson}}, \bibinfo {author}
		{\bibfnamefont {V.}~\bibnamefont {Madden}}, \bibinfo {author} {\bibfnamefont
			{J.}~\bibnamefont {Gauer}}, \bibinfo {author} {\bibfnamefont {K.~J.}\
			\bibnamefont {Wolfe}}, \bibinfo {author} {\bibfnamefont {D.~W.}\ \bibnamefont
			{Summers}}, \bibinfo {author} {\bibfnamefont {J.}~\bibnamefont {Schleit}},
		\bibinfo {author} {\bibfnamefont {G.~L.}\ \bibnamefont {Sutphin}}, \bibinfo
		{author} {\bibfnamefont {S.}~\bibnamefont {Haroon}}, \bibinfo {author}
		{\bibfnamefont {A.}~\bibnamefont {Holczbauer}}, \bibinfo {author}
		{\bibfnamefont {J.}~\bibnamefont {Caine}}, \bibinfo {author} {\bibfnamefont
			{J.}~\bibnamefont {Jorgenson}}, \bibinfo {author} {\bibfnamefont
			{D.}~\bibnamefont {Cyr}}, \bibinfo {author} {\bibfnamefont {M.}~\bibnamefont
			{Kaeberlein}}, \bibinfo {author} {\bibfnamefont {J.~N.}\ \bibnamefont
			{Strathern}}, \bibinfo {author} {\bibfnamefont {M.~C.}\ \bibnamefont
			{Duncan}},\ and\ \bibinfo {author} {\bibfnamefont {D.~A.}\ \bibnamefont
			{Erie}},\ }\bibfield  {title} {\bibinfo {title} {Transcription errors induce
			proteotoxic stress and shorten cellular lifespan},\ }\href
	{https://doi.org/10.1038/ncomms9065} {\bibfield  {journal} {\bibinfo
			{journal} {Nature Communications}\ }\textbf {\bibinfo {volume} {6}},\
		\bibinfo {pages} {8065} (\bibinfo {year} {2015})}\BibitemShut {NoStop}%
	\bibitem [{\citenamefont {Shcherbakov}\ \emph {et~al.}(2019)\citenamefont
		{Shcherbakov}, \citenamefont {Teo}, \citenamefont {Boukari}, \citenamefont
		{Cortes-Sanchon}, \citenamefont {Mantovani}, \citenamefont {Osinnii},
		\citenamefont {Moore}, \citenamefont {Juskeviciene}, \citenamefont
		{Brilkova}, \citenamefont {Duscha}, \citenamefont {Kumar}, \citenamefont
		{Laczko}, \citenamefont {Rehrauer}, \citenamefont {Westhof}, \citenamefont
		{Akbergenov},\ and\ \citenamefont {Böttger}}]{shcherbakov_ribosomal_2019}%
	\BibitemOpen
	\bibfield  {author} {\bibinfo {author} {\bibfnamefont {D.}~\bibnamefont
			{Shcherbakov}}, \bibinfo {author} {\bibfnamefont {Y.}~\bibnamefont {Teo}},
		\bibinfo {author} {\bibfnamefont {H.}~\bibnamefont {Boukari}}, \bibinfo
		{author} {\bibfnamefont {A.}~\bibnamefont {Cortes-Sanchon}}, \bibinfo
		{author} {\bibfnamefont {M.}~\bibnamefont {Mantovani}}, \bibinfo {author}
		{\bibfnamefont {I.}~\bibnamefont {Osinnii}}, \bibinfo {author} {\bibfnamefont
			{J.}~\bibnamefont {Moore}}, \bibinfo {author} {\bibfnamefont
			{R.}~\bibnamefont {Juskeviciene}}, \bibinfo {author} {\bibfnamefont
			{M.}~\bibnamefont {Brilkova}}, \bibinfo {author} {\bibfnamefont
			{S.}~\bibnamefont {Duscha}}, \bibinfo {author} {\bibfnamefont {H.~S.}\
			\bibnamefont {Kumar}}, \bibinfo {author} {\bibfnamefont {E.}~\bibnamefont
			{Laczko}}, \bibinfo {author} {\bibfnamefont {H.}~\bibnamefont {Rehrauer}},
		\bibinfo {author} {\bibfnamefont {E.}~\bibnamefont {Westhof}}, \bibinfo
		{author} {\bibfnamefont {R.}~\bibnamefont {Akbergenov}},\ and\ \bibinfo
		{author} {\bibfnamefont {E.~C.}\ \bibnamefont {Böttger}},\ }\bibfield
	{title} {\bibinfo {title} {Ribosomal mistranslation leads to silencing of the
			unfolded protein response and increased mitochondrial biogenesis},\ }\href
	{https://doi.org/10.1038/s42003-019-0626-9} {\bibfield  {journal} {\bibinfo
			{journal} {Communications Biology}\ }\textbf {\bibinfo {volume} {2}},\
		\bibinfo {pages} {381} (\bibinfo {year} {2019})}\BibitemShut {NoStop}%
	\bibitem [{\citenamefont {Olivi}\ \emph {et~al.}(2021)\citenamefont {Olivi},
		\citenamefont {Berger}, \citenamefont {Creyghton}, \citenamefont
		{De~Franceschi}, \citenamefont {Dekker}, \citenamefont {Mulder},
		\citenamefont {Claassens}, \citenamefont {ten Wolde},\ and\ \citenamefont
		{Van Der~Oost}}]{oliviSyntheticCellCycle2021}%
	\BibitemOpen
	\bibfield  {author} {\bibinfo {author} {\bibfnamefont {L.}~\bibnamefont
			{Olivi}}, \bibinfo {author} {\bibfnamefont {M.}~\bibnamefont {Berger}},
		\bibinfo {author} {\bibfnamefont {R.~N.~P.}\ \bibnamefont {Creyghton}},
		\bibinfo {author} {\bibfnamefont {N.}~\bibnamefont {De~Franceschi}}, \bibinfo
		{author} {\bibfnamefont {C.}~\bibnamefont {Dekker}}, \bibinfo {author}
		{\bibfnamefont {B.~M.}\ \bibnamefont {Mulder}}, \bibinfo {author}
		{\bibfnamefont {N.~J.}\ \bibnamefont {Claassens}}, \bibinfo {author}
		{\bibfnamefont {P.~R.}\ \bibnamefont {ten Wolde}},\ and\ \bibinfo {author}
		{\bibfnamefont {J.}~\bibnamefont {Van Der~Oost}},\ }\bibfield  {title}
	{\bibinfo {title} {Towards a synthetic cell cycle},\ }\href
	{https://doi.org/10.1038/s41467-021-24772-8} {\bibfield  {journal} {\bibinfo
			{journal} {Nature Communications}\ }\textbf {\bibinfo {volume} {12}},\
		\bibinfo {pages} {4531} (\bibinfo {year} {2021})}\BibitemShut {NoStop}%
	\bibitem [{\citenamefont {Parrondo}\ \emph {et~al.}(2015)\citenamefont
		{Parrondo}, \citenamefont {Horowitz},\ and\ \citenamefont
		{Sagawa}}]{parrondoThermodynamicsInformation2015}%
	\BibitemOpen
	\bibfield  {author} {\bibinfo {author} {\bibfnamefont {J.~M.~R.}\
			\bibnamefont {Parrondo}}, \bibinfo {author} {\bibfnamefont {J.~M.}\
			\bibnamefont {Horowitz}},\ and\ \bibinfo {author} {\bibfnamefont
			{T.}~\bibnamefont {Sagawa}},\ }\bibfield  {title} {\bibinfo {title}
		{Thermodynamics of information},\ }\href {https://doi.org/10.1038/nphys3230}
	{\bibfield  {journal} {\bibinfo  {journal} {Nature Physics}\ }\textbf
		{\bibinfo {volume} {11}},\ \bibinfo {pages} {131} (\bibinfo {year}
		{2015})}\BibitemShut {NoStop}%
	\bibitem [{\citenamefont {Landauer}(1961)}]{landauer_irreversibility_1961}%
	\BibitemOpen
	\bibfield  {author} {\bibinfo {author} {\bibfnamefont {R.}~\bibnamefont
			{Landauer}},\ }\bibfield  {title} {\bibinfo {title} {Irreversibility and
			{Heat} {Generation} in the {Computing} {Process}},\ }\href
	{https://doi.org/10.1147/rd.53.0183} {\bibfield  {journal} {\bibinfo
			{journal} {IBM Journal of Research and Development}\ }\textbf {\bibinfo
			{volume} {5}},\ \bibinfo {pages} {183} (\bibinfo {year} {1961})}\BibitemShut
	{NoStop}%
	\bibitem [{\citenamefont {Bennett}(1982)}]{bennett_thermodynamics_1982}%
	\BibitemOpen
	\bibfield  {author} {\bibinfo {author} {\bibfnamefont {C.~H.}\ \bibnamefont
			{Bennett}},\ }\bibfield  {title} {\bibinfo {title} {The thermodynamics of
			computation—a review},\ }\href {https://doi.org/10.1007/BF02084158}
	{\bibfield  {journal} {\bibinfo  {journal} {International Journal of
				Theoretical Physics}\ }\textbf {\bibinfo {volume} {21}},\ \bibinfo {pages}
		{905} (\bibinfo {year} {1982})}\BibitemShut {NoStop}%
	\bibitem [{\citenamefont {Esposito}\ and\ \citenamefont {Van
			Den~Broeck}(2011)}]{espositoSecondLawLandauer2011}%
	\BibitemOpen
	\bibfield  {author} {\bibinfo {author} {\bibfnamefont {M.}~\bibnamefont
			{Esposito}}\ and\ \bibinfo {author} {\bibfnamefont {C.}~\bibnamefont {Van
				Den~Broeck}},\ }\bibfield  {title} {\bibinfo {title} {Second law and
			{Landauer} principle far from equilibrium},\ }\href
	{https://doi.org/10.1209/0295-5075/95/40004} {\bibfield  {journal} {\bibinfo
			{journal} {EPL (Europhysics Letters)}\ }\textbf {\bibinfo {volume} {95}},\
		\bibinfo {pages} {40004} (\bibinfo {year} {2011})}\BibitemShut {NoStop}%
	\bibitem [{\citenamefont {Hartich}\ \emph {et~al.}(2014)\citenamefont
		{Hartich}, \citenamefont {Barato},\ and\ \citenamefont
		{Seifert}}]{hartich_stochastic_2014}%
	\BibitemOpen
	\bibfield  {author} {\bibinfo {author} {\bibfnamefont {D.}~\bibnamefont
			{Hartich}}, \bibinfo {author} {\bibfnamefont {A.~C.}\ \bibnamefont
			{Barato}},\ and\ \bibinfo {author} {\bibfnamefont {U.}~\bibnamefont
			{Seifert}},\ }\bibfield  {title} {\bibinfo {title} {Stochastic thermodynamics
			of bipartite systems: transfer entropy inequalities and a {Maxwell}’s demon
			interpretation},\ }\href {https://doi.org/10.1088/1742-5468/2014/02/P02016}
	{\bibfield  {journal} {\bibinfo  {journal} {Journal of Statistical Mechanics:
				Theory and Experiment}\ }\textbf {\bibinfo {volume} {2014}},\ \bibinfo
		{pages} {P02016} (\bibinfo {year} {2014})}\BibitemShut {NoStop}%
	\bibitem [{\citenamefont {Horowitz}\ and\ \citenamefont
		{Esposito}(2014)}]{horowitzThermodynamicsContinuousInformation2014}%
	\BibitemOpen
	\bibfield  {author} {\bibinfo {author} {\bibfnamefont {J.~M.}\ \bibnamefont
			{Horowitz}}\ and\ \bibinfo {author} {\bibfnamefont {M.}~\bibnamefont
			{Esposito}},\ }\bibfield  {title} {\bibinfo {title} {Thermodynamics with
			{Continuous} {Information} {Flow}},\ }\href
	{https://doi.org/10.1103/PhysRevX.4.031015} {\bibfield  {journal} {\bibinfo
			{journal} {Physical Review X}\ }\textbf {\bibinfo {volume} {4}},\ \bibinfo
		{pages} {031015} (\bibinfo {year} {2014})}\BibitemShut {NoStop}%
	\bibitem [{\citenamefont {Hopfield}(1974)}]{hopfield_kinetic_1974}%
	\BibitemOpen
	\bibfield  {author} {\bibinfo {author} {\bibfnamefont {J.~J.}\ \bibnamefont
			{Hopfield}},\ }\bibfield  {title} {\bibinfo {title} {Kinetic {Proofreading}:
			{A} {New} {Mechanism} for {Reducing} {Errors} in {Biosynthetic} {Processes}
			{Requiring} {High} {Specificity}},\ }\href
	{https://doi.org/10.1073/pnas.71.10.4135} {\bibfield  {journal} {\bibinfo
			{journal} {Proceedings of the National Academy of Sciences}\ }\textbf
		{\bibinfo {volume} {71}},\ \bibinfo {pages} {4135} (\bibinfo {year}
		{1974})}\BibitemShut {NoStop}%
	\bibitem [{\citenamefont {Bennett}(1979)}]{bennett_dissipation-error_1979}%
	\BibitemOpen
	\bibfield  {author} {\bibinfo {author} {\bibfnamefont {C.~H.}\ \bibnamefont
			{Bennett}},\ }\bibfield  {title} {\bibinfo {title} {Dissipation-error
			tradeoff in proofreading},\ }\href
	{https://doi.org/10.1016/0303-2647(79)90003-0} {\bibfield  {journal}
		{\bibinfo  {journal} {Biosystems}\ }\textbf {\bibinfo {volume} {11}},\
		\bibinfo {pages} {85} (\bibinfo {year} {1979})}\BibitemShut {NoStop}%
	\bibitem [{\citenamefont {Murugan}\ \emph {et~al.}(2012)\citenamefont
		{Murugan}, \citenamefont {Huse},\ and\ \citenamefont
		{Leibler}}]{murugan_speed_2012}%
	\BibitemOpen
	\bibfield  {author} {\bibinfo {author} {\bibfnamefont {A.}~\bibnamefont
			{Murugan}}, \bibinfo {author} {\bibfnamefont {D.~A.}\ \bibnamefont {Huse}},\
		and\ \bibinfo {author} {\bibfnamefont {S.}~\bibnamefont {Leibler}},\
	}\bibfield  {title} {\bibinfo {title} {Speed, dissipation, and error in
			kinetic proofreading},\ }\href {https://doi.org/10.1073/pnas.1119911109}
	{\bibfield  {journal} {\bibinfo  {journal} {Proceedings of the National
				Academy of Sciences}\ }\textbf {\bibinfo {volume} {109}},\ \bibinfo {pages}
		{12034} (\bibinfo {year} {2012})}\BibitemShut {NoStop}%
	\bibitem [{\citenamefont {Sartori}\ and\ \citenamefont
		{Pigolotti}(2015)}]{sartori_thermodynamics_2015}%
	\BibitemOpen
	\bibfield  {author} {\bibinfo {author} {\bibfnamefont {P.}~\bibnamefont
			{Sartori}}\ and\ \bibinfo {author} {\bibfnamefont {S.}~\bibnamefont
			{Pigolotti}},\ }\bibfield  {title} {\bibinfo {title} {Thermodynamics of
			{Error} {Correction}},\ }\href {https://doi.org/10.1103/PhysRevX.5.041039}
	{\bibfield  {journal} {\bibinfo  {journal} {Physical Review X}\ }\textbf
		{\bibinfo {volume} {5}},\ \bibinfo {pages} {041039} (\bibinfo {year}
		{2015})}\BibitemShut {NoStop}%
	\bibitem [{\citenamefont {Rao}\ and\ \citenamefont
		{Peliti}(2015)}]{rao_thermodynamics_2015}%
	\BibitemOpen
	\bibfield  {author} {\bibinfo {author} {\bibfnamefont {R.}~\bibnamefont
			{Rao}}\ and\ \bibinfo {author} {\bibfnamefont {L.}~\bibnamefont {Peliti}},\
	}\bibfield  {title} {\bibinfo {title} {Thermodynamics of accuracy in kinetic
			proofreading: dissipation and efficiency trade-offs},\ }\href
	{https://doi.org/10.1088/1742-5468/2015/06/P06001} {\bibfield  {journal}
		{\bibinfo  {journal} {Journal of Statistical Mechanics: Theory and
				Experiment}\ }\textbf {\bibinfo {volume} {2015}},\ \bibinfo {pages} {P06001}
		(\bibinfo {year} {2015})}\BibitemShut {NoStop}%
	\bibitem [{\citenamefont {Andrieux}\ and\ \citenamefont
		{Gaspard}(2008)}]{andrieux_nonequilibrium_2008}%
	\BibitemOpen
	\bibfield  {author} {\bibinfo {author} {\bibfnamefont {D.}~\bibnamefont
			{Andrieux}}\ and\ \bibinfo {author} {\bibfnamefont {P.}~\bibnamefont
			{Gaspard}},\ }\bibfield  {title} {\bibinfo {title} {Nonequilibrium generation
			of information in copolymerization processes},\ }\href
	{https://doi.org/10.1073/pnas.0802049105} {\bibfield  {journal} {\bibinfo
			{journal} {Proceedings of the National Academy of Sciences}\ }\textbf
		{\bibinfo {volume} {105}},\ \bibinfo {pages} {9516} (\bibinfo {year}
		{2008})}\BibitemShut {NoStop}%
	\bibitem [{\citenamefont {Ouldridge}\ and\ \citenamefont {ten
			Wolde}(2017)}]{ouldridge_fundamental_2017}%
	\BibitemOpen
	\bibfield  {author} {\bibinfo {author} {\bibfnamefont {T.~E.}\ \bibnamefont
			{Ouldridge}}\ and\ \bibinfo {author} {\bibfnamefont {P.~R.}\ \bibnamefont
			{ten Wolde}},\ }\bibfield  {title} {\bibinfo {title} {Fundamental {Costs} in
			the {Production} and {Destruction} of {Persistent} {Polymer} {Copies}},\
	}\href {https://doi.org/10.1103/PhysRevLett.118.158103} {\bibfield  {journal}
		{\bibinfo  {journal} {Physical Review Letters}\ }\textbf {\bibinfo {volume}
			{118}},\ \bibinfo {pages} {158103} (\bibinfo {year} {2017})}\BibitemShut
	{NoStop}%
	\bibitem [{\citenamefont {Poulton}\ \emph {et~al.}(2019)\citenamefont
		{Poulton}, \citenamefont {ten Wolde},\ and\ \citenamefont
		{Ouldridge}}]{poulton_nonequilibrium_2019}%
	\BibitemOpen
	\bibfield  {author} {\bibinfo {author} {\bibfnamefont {J.~M.}\ \bibnamefont
			{Poulton}}, \bibinfo {author} {\bibfnamefont {P.~R.}\ \bibnamefont {ten
				Wolde}},\ and\ \bibinfo {author} {\bibfnamefont {T.~E.}\ \bibnamefont
			{Ouldridge}},\ }\bibfield  {title} {\bibinfo {title} {Nonequilibrium
			correlations in minimal dynamical models of polymer copying},\ }\href
	{https://doi.org/10.1073/pnas.1808775116} {\bibfield  {journal} {\bibinfo
			{journal} {Proceedings of the National Academy of Sciences}\ }\textbf
		{\bibinfo {volume} {116}},\ \bibinfo {pages} {1946} (\bibinfo {year}
		{2019})}\BibitemShut {NoStop}%
	\bibitem [{\citenamefont {Duzdevich}\ \emph {et~al.}(2021)\citenamefont
		{Duzdevich}, \citenamefont {Carr}, \citenamefont {Ding}, \citenamefont
		{Zhang}, \citenamefont {Walton},\ and\ \citenamefont
		{Szostak}}]{duzdevich_competition_2021}%
	\BibitemOpen
	\bibfield  {author} {\bibinfo {author} {\bibfnamefont {D.}~\bibnamefont
			{Duzdevich}}, \bibinfo {author} {\bibfnamefont {C.~E.}\ \bibnamefont {Carr}},
		\bibinfo {author} {\bibfnamefont {D.}~\bibnamefont {Ding}}, \bibinfo {author}
		{\bibfnamefont {S.~J.}\ \bibnamefont {Zhang}}, \bibinfo {author}
		{\bibfnamefont {T.~S.}\ \bibnamefont {Walton}},\ and\ \bibinfo {author}
		{\bibfnamefont {J.~W.}\ \bibnamefont {Szostak}},\ }\bibfield  {title}
	{\bibinfo {title} {Competition between bridged dinucleotides and activated
			mononucleotides determines the error frequency of nonenzymatic {RNA} primer
			extension},\ }\href {https://doi.org/10.1093/nar/gkab173} {\bibfield
		{journal} {\bibinfo  {journal} {Nucleic Acids Research}\ }\textbf {\bibinfo
			{volume} {49}},\ \bibinfo {pages} {3681} (\bibinfo {year}
		{2021})}\BibitemShut {NoStop}%
	\bibitem [{\citenamefont {Göppel}\ \emph {et~al.}(2022)\citenamefont
		{Göppel}, \citenamefont {Rosenberger}, \citenamefont {Altaner},\ and\
		\citenamefont {Gerland}}]{goppel_thermodynamic_2022}%
	\BibitemOpen
	\bibfield  {author} {\bibinfo {author} {\bibfnamefont {T.}~\bibnamefont
			{Göppel}}, \bibinfo {author} {\bibfnamefont {J.~H.}\ \bibnamefont
			{Rosenberger}}, \bibinfo {author} {\bibfnamefont {B.}~\bibnamefont
			{Altaner}},\ and\ \bibinfo {author} {\bibfnamefont {U.}~\bibnamefont
			{Gerland}},\ }\bibfield  {title} {\bibinfo {title} {Thermodynamic and
			{Kinetic} {Sequence} {Selection} in {Enzyme}-{Free} {Polymer}
			{Self}-{Assembly} inside a {Non}-equilibrium {RNA} {Reactor}},\ }\href
	{https://doi.org/10.3390/life12040567} {\bibfield  {journal} {\bibinfo
			{journal} {Life}\ }\textbf {\bibinfo {volume} {12}},\ \bibinfo {pages} {567}
		(\bibinfo {year} {2022})}\BibitemShut {NoStop}%
	\bibitem [{\citenamefont {Govern}\ and\ \citenamefont {ten
			Wolde}(2014)}]{govern_optimal_2014}%
	\BibitemOpen
	\bibfield  {author} {\bibinfo {author} {\bibfnamefont {C.~C.}\ \bibnamefont
			{Govern}}\ and\ \bibinfo {author} {\bibfnamefont {P.~R.}\ \bibnamefont {ten
				Wolde}},\ }\bibfield  {title} {\bibinfo {title} {Optimal resource allocation
			in cellular sensing systems},\ }\href
	{https://doi.org/10.1073/pnas.1411524111} {\bibfield  {journal} {\bibinfo
			{journal} {Proceedings of the National Academy of Sciences}\ }\textbf
		{\bibinfo {volume} {111}},\ \bibinfo {pages} {17486} (\bibinfo {year}
		{2014})}\BibitemShut {NoStop}%
	\bibitem [{\citenamefont {Ouldridge}\ \emph {et~al.}(2017)\citenamefont
		{Ouldridge}, \citenamefont {Govern},\ and\ \citenamefont {ten
			Wolde}}]{ouldridge_thermodynamics_2017}%
	\BibitemOpen
	\bibfield  {author} {\bibinfo {author} {\bibfnamefont {T.~E.}\ \bibnamefont
			{Ouldridge}}, \bibinfo {author} {\bibfnamefont {C.~C.}\ \bibnamefont
			{Govern}},\ and\ \bibinfo {author} {\bibfnamefont {P.~R.}\ \bibnamefont {ten
				Wolde}},\ }\bibfield  {title} {\bibinfo {title} {Thermodynamics of
			{Computational} {Copying} in {Biochemical} {Systems}},\ }\href
	{https://doi.org/10.1103/PhysRevX.7.021004} {\bibfield  {journal} {\bibinfo
			{journal} {Physical Review X}\ }\textbf {\bibinfo {volume} {7}},\ \bibinfo
		{pages} {021004} (\bibinfo {year} {2017})}\BibitemShut {NoStop}%
	\bibitem [{\citenamefont {Bilancioni}\ and\ \citenamefont
		{Esposito}(2025)}]{bilancioni_gears_2025}%
	\BibitemOpen
	\bibfield  {author} {\bibinfo {author} {\bibfnamefont {M.}~\bibnamefont
			{Bilancioni}}\ and\ \bibinfo {author} {\bibfnamefont {M.}~\bibnamefont
			{Esposito}},\ }\bibfield  {title} {\bibinfo {title} {Gears in chemical
			reaction networks for optimizing energy transduction efficiency},\ }\href
	{https://doi.org/10.1038/s41467-025-60787-1} {\bibfield  {journal} {\bibinfo
			{journal} {Nature Communications}\ }\textbf {\bibinfo {volume} {16}},\
		\bibinfo {pages} {5765} (\bibinfo {year} {2025})}\BibitemShut {NoStop}%
	\bibitem [{\citenamefont {Gaspard}\ and\ \citenamefont
		{Andrieux}(2014)}]{gaspard_kinetics_2014}%
	\BibitemOpen
	\bibfield  {author} {\bibinfo {author} {\bibfnamefont {P.}~\bibnamefont
			{Gaspard}}\ and\ \bibinfo {author} {\bibfnamefont {D.}~\bibnamefont
			{Andrieux}},\ }\bibfield  {title} {\bibinfo {title} {Kinetics and
			thermodynamics of first-order {Markov} chain copolymerization},\ }\href
	{https://doi.org/10.1063/1.4890821} {\bibfield  {journal} {\bibinfo
			{journal} {The Journal of Chemical Physics}\ }\textbf {\bibinfo {volume}
			{141}},\ \bibinfo {pages} {044908} (\bibinfo {year} {2014})}\BibitemShut
	{NoStop}%
	\bibitem [{\citenamefont {Juritz}\ \emph {et~al.}(2022)\citenamefont {Juritz},
		\citenamefont {Poulton},\ and\ \citenamefont
		{Ouldridge}}]{juritz_minimal_2022}%
	\BibitemOpen
	\bibfield  {author} {\bibinfo {author} {\bibfnamefont {J.}~\bibnamefont
			{Juritz}}, \bibinfo {author} {\bibfnamefont {J.~M.}\ \bibnamefont
			{Poulton}},\ and\ \bibinfo {author} {\bibfnamefont {T.~E.}\ \bibnamefont
			{Ouldridge}},\ }\bibfield  {title} {\bibinfo {title} {Minimal mechanism for
			cyclic templating of length-controlled copolymers under isothermal
			conditions},\ }\href {https://doi.org/10.1063/5.0077865} {\bibfield
		{journal} {\bibinfo  {journal} {The Journal of Chemical Physics}\ }\textbf
		{\bibinfo {volume} {156}},\ \bibinfo {pages} {074103} (\bibinfo {year}
		{2022})}\BibitemShut {NoStop}%
	\bibitem [{\citenamefont {Qureshi}\ \emph {et~al.}(2026)\citenamefont
		{Qureshi}, \citenamefont {Poulton},\ and\ \citenamefont
		{Ouldridge}}]{qureshi_thermodynamic_2026}%
	\BibitemOpen
	\bibfield  {author} {\bibinfo {author} {\bibfnamefont {B.}~\bibnamefont
			{Qureshi}}, \bibinfo {author} {\bibfnamefont {J.~M.}\ \bibnamefont
			{Poulton}},\ and\ \bibinfo {author} {\bibfnamefont {T.~E.}\ \bibnamefont
			{Ouldridge}},\ }\bibfield  {title} {\bibinfo {title} {Thermodynamic limits in
			far-from-equilibrium molecular templating networks},\ }\href
	{https://doi.org/10.1016/j.newton.2025.100302} {\bibfield  {journal}
		{\bibinfo  {journal} {Newton}\ }\textbf {\bibinfo {volume} {2}},\ \bibinfo
		{pages} {100302} (\bibinfo {year} {2026})}\BibitemShut {NoStop}%
	\bibitem [{\citenamefont {Genthon}\ \emph {et~al.}(2025)\citenamefont
		{Genthon}, \citenamefont {Modes}, \citenamefont {Jülicher},\ and\
		\citenamefont {Grill}}]{genthon_nonequilibrium_2025}%
	\BibitemOpen
	\bibfield  {author} {\bibinfo {author} {\bibfnamefont {A.}~\bibnamefont
			{Genthon}}, \bibinfo {author} {\bibfnamefont {C.~D.}\ \bibnamefont {Modes}},
		\bibinfo {author} {\bibfnamefont {F.}~\bibnamefont {Jülicher}},\ and\
		\bibinfo {author} {\bibfnamefont {S.~W.}\ \bibnamefont {Grill}},\ }\bibfield
	{title} {\bibinfo {title} {Nonequilibrium {Transitions} in a {Template}
			{Copying} {Ensemble}},\ }\href
	{https://doi.org/10.1103/PhysRevLett.134.068402} {\bibfield  {journal}
		{\bibinfo  {journal} {Physical Review Letters}\ }\textbf {\bibinfo {volume}
			{134}},\ \bibinfo {pages} {068402} (\bibinfo {year} {2025})}\BibitemShut
	{NoStop}%
	\bibitem [{\citenamefont {Poulton}\ and\ \citenamefont
		{Ouldridge}(2021)}]{poulton_edge-effects_2021}%
	\BibitemOpen
	\bibfield  {author} {\bibinfo {author} {\bibfnamefont {J.~M.}\ \bibnamefont
			{Poulton}}\ and\ \bibinfo {author} {\bibfnamefont {T.~E.}\ \bibnamefont
			{Ouldridge}},\ }\bibfield  {title} {\bibinfo {title} {Edge-effects dominate
			copying thermodynamics for finite-length molecular oligomers},\ }\href
	{https://doi.org/10.1088/1367-2630/ac0389} {\bibfield  {journal} {\bibinfo
			{journal} {New Journal of Physics}\ }\textbf {\bibinfo {volume} {23}},\
		\bibinfo {pages} {063061} (\bibinfo {year} {2021})}\BibitemShut {NoStop}%
	\bibitem [{\citenamefont {Yang}(2011)}]{yang_nucleases_2011}%
	\BibitemOpen
	\bibfield  {author} {\bibinfo {author} {\bibfnamefont {W.}~\bibnamefont
			{Yang}},\ }\bibfield  {title} {\bibinfo {title} {Nucleases: diversity of
			structure, function and mechanism},\ }\href
	{https://doi.org/10.1017/S0033583510000181} {\bibfield  {journal} {\bibinfo
			{journal} {Quarterly Reviews of Biophysics}\ }\textbf {\bibinfo {volume}
			{44}},\ \bibinfo {pages} {1} (\bibinfo {year} {2011})}\BibitemShut {NoStop}%
	\bibitem [{\citenamefont {Leuthäusser}(1987)}]{leuthausser_statistical_1987}%
	\BibitemOpen
	\bibfield  {author} {\bibinfo {author} {\bibfnamefont {I.}~\bibnamefont
			{Leuthäusser}},\ }\bibfield  {title} {\bibinfo {title} {Statistical
			mechanics of {Eigen}'s evolution model},\ }\href
	{https://doi.org/10.1007/BF01010413} {\bibfield  {journal} {\bibinfo
			{journal} {Journal of Statistical Physics}\ }\textbf {\bibinfo {volume}
			{48}},\ \bibinfo {pages} {343} (\bibinfo {year} {1987})}\BibitemShut
	{NoStop}%
	\bibitem [{\citenamefont {Fahn}(1996)}]{fahn_maxwells_1996}%
	\BibitemOpen
	\bibfield  {author} {\bibinfo {author} {\bibfnamefont {P.~N.}\ \bibnamefont
			{Fahn}},\ }\bibfield  {title} {\bibinfo {title} {Maxwell's demon and the
			entropy cost of information},\ }\href {https://doi.org/10.1007/BF02058888}
	{\bibfield  {journal} {\bibinfo  {journal} {Foundations of Physics}\ }\textbf
		{\bibinfo {volume} {26}},\ \bibinfo {pages} {71} (\bibinfo {year}
		{1996})}\BibitemShut {NoStop}%
	\bibitem [{\citenamefont {Rao}\ and\ \citenamefont
		{Esposito}(2016)}]{rao_nonequilibrium_2016}%
	\BibitemOpen
	\bibfield  {author} {\bibinfo {author} {\bibfnamefont {R.}~\bibnamefont
			{Rao}}\ and\ \bibinfo {author} {\bibfnamefont {M.}~\bibnamefont {Esposito}},\
	}\bibfield  {title} {\bibinfo {title} {Nonequilibrium {Thermodynamics} of
			{Chemical} {Reaction} {Networks}: {Wisdom} from {Stochastic}
			{Thermodynamics}},\ }\href {https://doi.org/10.1103/PhysRevX.6.041064}
	{\bibfield  {journal} {\bibinfo  {journal} {Physical Review X}\ }\textbf
		{\bibinfo {volume} {6}},\ \bibinfo {pages} {041064} (\bibinfo {year}
		{2016})}\BibitemShut {NoStop}%
	\bibitem [{\citenamefont {Miettinen}(1998)}]{miettinen_nonlinear_1998}%
	\BibitemOpen
	\bibfield  {author} {\bibinfo {author} {\bibfnamefont {K.}~\bibnamefont
			{Miettinen}},\ }\href {https://doi.org/10.1007/978-1-4615-5563-6} {\emph
		{\bibinfo {title} {Nonlinear {Multiobjective} {Optimization}}}},\ edited by\
	\bibinfo {editor} {\bibfnamefont {F.~S.}\ \bibnamefont {Hillier}},\ \bibinfo
	{series} {International {Series} in {Operations} {Research} \& {Management}
		{Science}}, Vol.~\bibinfo {volume} {12}\ (\bibinfo  {publisher} {Springer
		US},\ \bibinfo {address} {Boston, MA},\ \bibinfo {year} {1998})\BibitemShut
	{NoStop}%
	\bibitem [{\citenamefont {Kedem}\ and\ \citenamefont
		{Caplan}(1965)}]{kedem_degree_1965}%
	\BibitemOpen
	\bibfield  {author} {\bibinfo {author} {\bibfnamefont {O.}~\bibnamefont
			{Kedem}}\ and\ \bibinfo {author} {\bibfnamefont {S.~R.}\ \bibnamefont
			{Caplan}},\ }\bibfield  {title} {\bibinfo {title} {Degree of coupling and its
			relation to efficiency of energy conversion},\ }\href
	{https://doi.org/10.1039/tf9656101897} {\bibfield  {journal} {\bibinfo
			{journal} {Transactions of the Faraday Society}\ }\textbf {\bibinfo {volume}
			{61}},\ \bibinfo {pages} {1897} (\bibinfo {year} {1965})}\BibitemShut
	{NoStop}%
	\bibitem [{\citenamefont {Tu}(2026)}]{tu_nonequilibrium_2026}%
	\BibitemOpen
	\bibfield  {author} {\bibinfo {author} {\bibfnamefont {Y.}~\bibnamefont
			{Tu}},\ }\bibfield  {title} {\bibinfo {title} {Nonequilibrium
			{Thermodynamics} for {Biochemical} {Networks}: {Energetic} {Principles} of
			{Cellular} {Function}},\ }\href
	{https://doi.org/10.1146/annurev-biophys-021424-112247} {\bibfield  {journal}
		{\bibinfo  {journal} {Annual Review of Biophysics}\ }\textbf {\bibinfo
			{volume} {55}},\ \bibinfo {pages} {225} (\bibinfo {year} {2026})}\BibitemShut
	{NoStop}%
	\bibitem [{\citenamefont
		{Hernández}(2026)}]{hernandez_information--energy_2026}%
	\BibitemOpen
	\bibfield  {author} {\bibinfo {author} {\bibfnamefont {D.~G.}\ \bibnamefont
			{Hernández}},\ }\href {https://doi.org/10.48550/arXiv.2604.19563} {\bibinfo
		{title} {Information-to-energy trade-offs and the optimal alphabet of polymer
			replication}} (\bibinfo {year} {2026}),\ \bibinfo {note} {arXiv:2604.19563
		[q-bio.QM]}\BibitemShut {NoStop}%
\end{thebibliography}

%

\end{document}


\title{Supporting Information for \\~\\ `Efficiency-accuracy trade-off in template copying'}

\author{Arthur Genthon}
\author{Carl D. Modes}
\author{Stephan W. Grill}
\author{Frank Jülicher}

\maketitle
\tableofcontents
\newpage

\section{Population-size-corrected information bound for per-cycle dissipation}

In this section, we derive eq.~5 from the main text and its extensions for sequence-dependent energies.
We start by bounding the number of copies of sequence $j$. Following eq.~2 from the main text, $N_j$ can be recast as:
\begin{align}
    N_j &=  \frac{k_j^-}{k_j^- + k_r^-} \frac{k_j^+}{k_j^-} + \frac{k_r^-}{k_j^- + k_r^-} \frac{k_r^+}{k_r^-} \\ 
    \label{eq_Nj_rj}
    &= r_j \frac{k_j^+}{k_j^-} + (1-r_j) \frac{k_r^+}{k_r^-} \,,
\end{align} 
where we defined the fraction of disassembly events that occur through the templated pathway
\begin{equation}
\label{eq_rj}
    r_j = \frac{k_j^-}{k_j^- + k_r^-} \,,
\end{equation}
which is such that $0 \leq r_j \leq 1$.
Therefore, $N_j$ is the weighted average of its value $k_r^+/k_r^-$ in the absence of templated process and of its value $k_j^+/k_j^-$ in the absence of spontaneous process. Using local detailed balance for both processes: $k_j^+/k_j^-=\exp\lbk (\Delta \mu_F - \Delta \mu_r)L\rbk$ (eq.~1 in the main text) and $k_r^+/k_r^-=\exp\lbk - \Delta \mu_r L\rbk$, and $\Delta \mu_F \ge 0$ we obtain 
\begin{equation}
\label{eq_SI_ineq_Nj}
    \frac{k_r^+}{k_r^-} \leq N_j \leq \frac{k_j^+}{k_j^-} \,.
\end{equation}

We now consider the general case where free energies $\Delta \mu_r$ and $\Delta \mu_F$ are sequence-dependent. In this case, $N_j^\mathrm{eq}=e^{-\Delta \mu_r(j) L}$, $N_\mathrm{tot}^\mathrm{eq}=\sum_j N_j^\mathrm{eq}$ and the Boltzmann equilibrium distribution $p_\mathrm{eq}(j)=N_j^\mathrm{eq}/N_\mathrm{tot}^\mathrm{eq}$ is not uniform. We then compute the per-monomer Kullback-Leibler divergence between the non-equilibrium and equilibrium distributions: 

\begin{align}
    D_{KL}(p|p_\mathrm{eq}) &= \frac{1}{L} \sum_j p(j) \ln \frac{p(j)}{p_\mathrm{eq}(j)} \\ 
    &= \frac{1}{L} \ln \lp \frac{N_\mathrm{tot}^\mathrm{eq}}{N_\mathrm{tot}} \rp + \frac{1}{L} \sum_j p(j) \ln \lp N_j e^{\Delta \mu_r(j) L} \rp \\
    & \leq \frac{1}{L} \ln \lp \frac{N_\mathrm{tot}^\mathrm{eq}}{N_\mathrm{tot}} \rp + \langle \Delta \mu_F \rangle_p \,,
    \label{eq_SI_bound_DKL}
\end{align}
where we used the right hand side of \cref{eq_SI_ineq_Nj} with $k_j^+/k_j^-=e^{(\Delta \mu_F(j) - \Delta \mu_r(j))L}$. Using the left hand side of \cref{eq_SI_ineq_Nj} shows that $N_\mathrm{tot} \ge N_\mathrm{tot}^\mathrm{eq}$, so that maintaining the population above its equilibrium size requires extra free energy.

When the equilibrium distribution is uniform, like for the case considered in the main text where $\Delta \mu_r$ is sequence-independent, the KL divergence reduces to the Shannon entropy difference: $D_{KL}(p|p_\mathrm{eq}) = H[p_\mathrm{eq}]-H[p]$.

\section{Phase diagram}

In this section, we derive the different phases A-F of the phase diagrams (fig.~2 in the main text), the phase borders and the distribution of error fractions within these phases. 
The expected number of copies with error fraction $x$ is given by $N_x = \sum_j N_j \delta(x_j-x) = \Omega_{xL} N_{j_x}$, where $\Omega_q=(m-1)^q {L \choose q}$ is the number of monomeric sequences of length $L$ with $q$ errors compared to the template sequence, and where $N_{j_x}$ is the number of copies of any given sequence $j_x$ with error fraction $x$. The reason why the sum in $N_x$ factorizes in a simple form is because the kinetic rates, and thus the numbers of copies, only depend on the error fraction (eq.~14 in the main text). 
In the large $L$ limit, copy numbers grow exponentially with template length so it is convenient to work with $f(x)= -(1/L) \ln N_x$. 

We recall here the expression for $N_{j_x}$ (eq.~2 in the main text) for the general kinetic rates $k_j^-$ defined in eq.~14 in the main text:
\begin{equation}
\label{eq_Njx}
    N_{j_x} = e^{ -\Delta \mu_r L} \ \frac{k_0 e^{-a(x-x_0)L\theta(x-x_0)} e^{(1+\gamma) \Delta \mu_F L} + k_r}{ k_0 e^{-a(x-x_0)L\theta(x-x_0)} e^{\gamma \Delta \mu_F L} + k_r } \,,
\end{equation}
where $\theta$ is the Heaviside function.
To study how $N_{j_x}$ behaves in the large $L$ limit, we first define the fuel-dependent thresholds
\begin{align}
\label{eq_xm}
x_m &= x_0 + \frac{\gamma \Delta \mu_F }{a} + \epsilon_L  \\
\label{eq_xM}
x_M &= x_0 + \frac{(1+\gamma) \Delta \mu_F}{a} + \epsilon_L  \,,
\end{align}
with finite-$L$ correction
\begin{equation}
\label{eq_eps}
    \epsilon_L = \frac{1}{aL} \ln \lp \frac{k_0}{k_r} \rp \,.
\end{equation}
The two thresholds are such that $x_M-x_m=\Delta \mu_F  /a  \geq 0$. 
Physically, $x_m$ (resp. $x_M$) corresponds to the error fraction for which templated disassembly (resp. assembly) occurs at a rate $k_r^-$ (resp. $k_r^+$) equal to that of spontaneous disassembly (resp. assembly) (\cref{eq_Njx}). Note however that it is not necessarily the case that $x_m,x_M \in [0,1]$ so those thresholds can not always be reached.
In the large $L$ limit, the numerator in \cref{eq_Njx} behaves as:
\begin{align}
\label{eq_ln_num}
    \frac{1}{L}\ln \lp k_0 e^{-a(x-x_0)L\theta(x-x_0)} e^{(1+\gamma) \Delta \mu_F L} + k_r \rp = o\lp \frac{1}{L} \rp + 
    \begin{cases}
        -a(x-x_M) & \text{if } x_0 \leq x \text{ and } x \leq x_M \\
        0 & \text{if } x_0 \leq x \text{ and }  x > x_M  \\
        - a (x_0 -x_M) & \text{if }  x_0 > x \text{ and }  x_0 \leq x_M  \\
        0 & \text{if }  x_0 > x \text{ and }  x_0 > x_M
    \end{cases} 
\end{align}
Similarly for the denominator:
\begin{align}
\label{eq_ln_denom}
    \frac{1}{L}\ln \lp k_0 e^{-a(x-x_0)L\theta(x-x_0)} e^{\gamma \Delta \mu_F L} + k_r  \rp = o\lp \frac{1}{L} \rp + 
    \begin{cases}
        -a(x-x_m) & \text{if } x_0 \leq x \text{ and } x \leq x_m \\
        0 & \text{if } x_0 \leq x \text{ and }  x > x_m  \\
        - a (x_0 -x_m) & \text{if }  x_0 > x \text{ and }  x_0 \leq x_m  \\
        0 & \text{if }  x_0 > x \text{ and }  x_0 > x_m
    \end{cases} 
\end{align}
Combining the above results, we obtain
\begin{subequations}
\label{eq_f_cases}
\begin{empheq}[
left={
\displaystyle
f(x) = -\frac{1}{L} \ln \Omega_{xL} + \Delta \mu_r + o\lp \frac{1}{L} \rp
+ \empheqlbrace
}
]{alignat=2}
&-a(x_M-x_m) \quad &&\text{if } x_0 \leq x \text{ and } x \leq x_m \leq x_M
\label{eq_f_cases:a}\\
&-a(x_M-x)   \quad &&\text{if } x_0 \leq x \text{ and } x_m < x \leq x_M
\label{eq_f_cases:b}\\
&0           \quad &&\text{if } x_0 \leq x \text{ and } x_m \leq x_M < x
\label{eq_f_cases:c}\\
&-a(x_M-x_m) \quad &&\text{if } x_0 > x \text{ and } x_0 \leq x_m \leq x_M
\label{eq_f_cases:d}\\
&-a(x_M-x_0) \quad &&\text{if } x_0 > x \text{ and } x_m < x_0 \leq x_M
\label{eq_f_cases:e}\\
&0           \quad &&\text{if } x_0 > x \text{ and } x_m \leq x_M < x_0
\label{eq_f_cases:f}
\end{empheq}
\end{subequations}
Function $f$ is therefore piecewise defined, with a maximum of 4 sections. Indeed, for any fixed parameter values $(m,L,\Delta \mu_r,a,k_0,k_r,\gamma)$ and for any given point $(x_0,\Delta \mu_F)$ in phase space, which set values for $(x_m,x_M)$ via \cref{eq_xm,eq_xM}, copy numbers obey the following expressions successively as their error fractions increase from $x=0$ to $x=1$: 
(i) if $x_0 \geq 0$: \cref{eq_f_cases:d}, \cref{eq_f_cases:e} or \cref{eq_f_cases:f} depending on the order between $x_0$, $x_m$ and $x_M$; 
(ii) if $x_0 \leq 1$, $x_0 \leq x_m$ and $0 \leq x_m$: \cref{eq_f_cases:a}; 
(iii) if $x_0 \leq 1$, $x_m \leq 1$ and $x_0 \leq x_M$: \cref{eq_f_cases:b}; 
(iv) if $x_0 \leq 1$ and $x_M \leq 1$: \cref{eq_f_cases:c}. 
One of the conditions defined in (i-iv) is necessarily met, at least. 

Using Stirling formula, $n! = \sqrt{2\pi n} (n/e)^n (1 + O(1/n))$ for large $n$, the combinatorial contribution gives 
\begin{equation}
    {L \choose xL} = (2\pi L x(1-x))^{-1/2} x^{-xL} (1-x)^{-(1-x)L} \lp 1+O\lp \frac{1}{L}\rp\rp \,,
\end{equation}
and thus
\begin{equation}
\label{eq_lim_Omega}
    -\frac{1}{L} \ln \Omega_{xL} = g(x) + \frac{1}{2L} \ln \lp 2 \pi L x (1-x) \rp +o\lp \frac{1}{L}\rp \,,
\end{equation}
where we defined 
\begin{equation}
\label{eq_def_g}
    g(x)=x\ln\lp \frac{x}{m-1} \rp +(1-x)\ln(1-x) \,.
\end{equation}

The local minima of piecewise function $f$ define peaks in the distribution of error fractions, which we call subpopulations. 
In regions where there is no $x$-dependent selection coming from $N_{j_x}$ (all cases but \cref{eq_f_cases:b}), $f$ reduces to $-(1/L) \ln \Omega_{xL}$ + offset. The minimum $x_r$ of this function is given at first order in $1/L$ by:
\begin{align}
    x_r &= x_r^{(0)} + \frac{2 x_r^{(0)} - 1}{2L} + o\lp \frac{1}{L} \rp \\
    x_r^{(0)} &= \frac{m-1}{m} \,.
\end{align}

In the region defined by \cref{eq_f_cases:b}, $f$ has a linear shift in $x$ coming from the sequence selectivity of the templated process, and the minimum of $-(1/L) \ln \Omega_{xL} + ax$ is given by:
\begin{align}
    x_a &= x_a^{(0)} + \frac{2 x_a^{(0)} - 1}{2L} + o\lp \frac{1}{L} \rp \\
    x_a^{(0)} &= \frac{1}{1 + e^{a}/(m-1)} \,.
\end{align}
Those minima are such that $x_a^{(0)} \leq x_r^{(0)}$, and thus $x_a \leq x_r$ for any $L$.

For any given point $(x_0,\Delta \mu_F)$ in phase space, the local minima of $f$ depend on the relative positions of $x_r$, $x_a$, $x_0$, $x_m$ and $x_M$. 
Given that $x_a \leq x_r$ and $x_m \leq x_M$, the number of possible orderings (permutations) of $(x_r,x_a,x_0,x_m,x_M)$ is $5!/4=30$. 
In the following, we gather these orderings in three groups of $10$ orderings, respectively obeying (a) $x_0 \leq x_m \leq x_M$, (b) $x_m < x_0 \leq x_M$ and (c) $x_m \leq x_M < x_0$. \\

(a) $x_0 \leq x_m \leq x_M$: In this case, \cref{eq_f_cases:e,eq_f_cases:f} are never observed. Moreover, since \cref{eq_f_cases:d} and \cref{eq_f_cases:a} are equal, the conditions in $f$ become independent of $x_0$, and the number of cases reduces to the $4!/4=6$ possible orderings of $(x_r,x_a,x_m,x_M)$. 
Local minimum $x_a$ is reached if $x_m < x_a \leq x_M$ and local minimum $x_r$ is reached if $x_r \leq x_m$ or $x_M < x_r$. Moreover, if $x_a < x_m \leq x_r$, then $f$ is decreasing on $[0,x_m]$ and increasing on $[x_m,x_M]$, and $x_m$ becomes a local minimum at the intersection of the piecewise sections. Finally, the 6 regions and their corresponding minima are:
\begin{enumerate}[label=\Alph*.]  
    \item $x_m < x_a \leq x_r \leq x_M$: Global minimum $x_a$
    \item $x_m < x_a \leq x_M < x_r$: Local minima $(x_a, x_r)$
    \item $x_m \leq x_M < x_a \leq x_r$: Global minimum $x_r$
    \item $x_a \leq x_m < x_r \leq x_M$: Global minimum $x_m$
    \item $x_a \leq x_m \leq x_M < x_r$: Local minima $(x_m, x_r)$
    \item $x_a \leq x_r \leq x_m \leq x_M$: Global minimum $x_r$ \,.
\end{enumerate} 
Since a minimum at $x_m$ appears only in regions such that $x_a < x_m \leq x_r$, we call $x_m$ the intermediate error fraction. Unlike $x_a$ and $x_r$, it depends on the point $(x_0,\Delta \mu_F)$ in phase space. \\

(b) $x_m < x_0 \leq x_M$: In this case, \cref{eq_f_cases:a,eq_f_cases:d,eq_f_cases:f} are never observed, therefore the conditions in $f$ become independent of $x_m$, and the number of cases reduces to the $4!/4=6$ possible orderings of $(x_r,x_a,x_0,x_M)$. The analysis is then the same as in case (a), when exchanging the roles of $x_m$ and $x_0$. The 6 regions and their corresponding minima are:
\begin{enumerate}[label=\Alph*.]    
    \item $x_0 < x_a \leq x_r \leq x_M$: Global minimum $x_a$
    \item $x_0 < x_a \leq x_M < x_r$: Local minima $(x_a, x_r)$
    \item $x_0 \leq x_M < x_a \leq x_r$: Global minimum $x_r$
    \item $x_a \leq x_0 < x_r \leq x_M$: Global minimum $x_0$
    \item $x_a \leq x_0 \leq x_M < x_r$: Local minima $(x_0, x_r)$
    \item $x_a \leq x_r \leq x_0 \leq x_M$: Global minimum $x_r$ \,.
\end{enumerate} 
~\\

(c) $x_m \leq x_M < x_0$: In this case, only \cref{eq_f_cases:c,eq_f_cases:f} are observed, so that $f$ reduces to $-(1/L) \ln \Omega_{xL} + \Delta \mu_r$ regardless of $x$ and of the ordering of $(x_r,x_a,x_m,x_M)$. This corresponds to a unique phase with unimodal distribution of error fractions peaked at $x_r$.

\subsection{Main text phase diagrams}

In the first part of the main text, we consider the case $\gamma=0$ where templated disassembly rates $k_j^-$ are independent of fuel drive $\Delta \mu_F$. 
In this case, the sign of $\epsilon_L$, which is the sign of $k_0-k_r$ (\cref{eq_eps}), determines the order between $x_m$ and $x_0$ (\cref{eq_xm}). In the main text we consider, without loss of generality, that $\epsilon_L \geq 0$, so that $x_m \geq x_0$ and only the 6 regions derived in case (a) are observed in the phase diagram, where regions A-F listed in (a) and regions A-F in fig.~2 coincide. 
Considering $\epsilon_L < 0$ instead, then $x_m < x_0$ and only the 6 regions derived in case (b) would be observed in the phase diagram. The phase diagram obtained in this case is similar to that when $\epsilon_L > 0$, except for $x_m$ being replaced by $x_0$, leading to $O(1/L)$ corrections for phase border positions and for the intermediate error fraction.
Since $\epsilon_L \to 0$ as $L \to \infty$, the difference between cases (a) and (b) vanishes for long templates.

\subsection{Vanishing impact of the plateau in the templated rates when $\gamma=0$}

\begin{figure}
    \centering
    \includegraphics[width=0.4\linewidth]{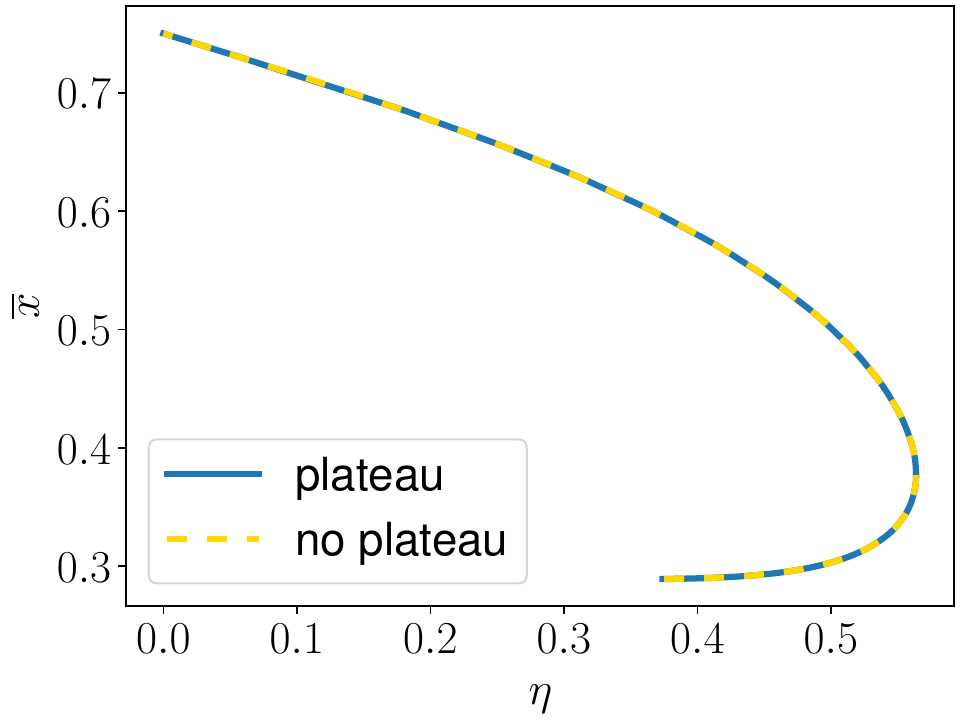}
    \caption{Fronts $(\eta^\dagger,\bar{x}^\dagger)$ derived from minimizing observables $J_l$ (eq.~9 in the main text) and $J_u$, for sequence-dependent templated kinetic prefactor $k_j^-=k_0 \exp [-a(x_j-x_0)L]$ (dashed yellow) and $k_j^-=k_0 \exp [-a(x_j-x_0)\theta(x_j-x_0)L]$ (solid blue). Unlike in main text figures, the solid and dashed styles do not correspond to the trade-off and non-trade-off parts of the front. $m=4$, $L=30$, $a=2$, $\Delta \mu_r=0$, $k_0=1$ and $k_r=0.1$, as in fig.~3a in the main text.}
    \label{fig:front_vs_plateau}
\end{figure}

We show in \cref{fig:front_vs_plateau} the efficiency-accuracy fronts (both the trade-off and non-trade off branches) obtained for sequence-dependent templated kinetic rate $k_j^-=k_0 \exp [-a(x_j-x_0)L]$ (dashed yellow) and $k_j^-=k_0 \exp [-a(x_j-x_0)\theta(x_j-x_0)L]$ (solid blue), and otherwise equal parameters.

\section{Large-$L$ behaviour of the maximum efficiency for $\gamma=0$}

In this section, we derive the results shown in the section "Unit efficiency is reached for long templates." of the main text, where $\gamma=0$. The proof is organized as follows. In \cref{sec_COV}, we introduce the fraction $\omega$ of copies generated by the random process and we express the efficiency with variables $(\omega,x_0)$ instead of $(\Delta \mu_F,x_0)$. This change of variable allows for a separate optimization over $\omega$ and $x_0$. In \cref{sec_max_om}, we maximize the efficiency over $\omega$ at fixed $x_0$, which gives eq. (10) in the main text. In \cref{sec_SI_maximize_x0} we maximize the efficiency over $x_0$ to get the global maximum efficiency (eq. (11) in the main text). In \cref{sec_xbar_eta_max}, we derive the accuracy at maximum efficiency and recover eq. (12) in the main text. To make the proof lighter, we derive some intermediate results separately in \cref{sec_exp_remaind,sec_SI_properties_S_Z}.

\subsection{Exact expression with change of variable}
\label{sec_COV}

The maximum efficiency is the solution of a two-variable optimization problem: $\eta_\mathrm{max} = \underset{(x_0,\Delta \mu_F)}{\max} \eta$, for which no closed form solution is available. 
In this section, we show that in the large-$L$ limit the problem can be reduced to a single-variable optimization problem, which allows for an interpretation of the terms maintaining the efficiency away from its upper bound $\eta=1$. For even larger $L$, we solve the reduced optimization problem to derive explicit expressions of the maximum efficiency and of the accuracy at maximum efficiency.

The total population size is obtained by summing \cref{eq_Nj_rj} over $j$:
\begin{equation}
\label{eq_Ntot}
    N_\mathrm{tot}=R e^{-(\Delta \mu_r - \Delta \mu_F)L} + (m^L -R) e^{-\Delta \mu_r L} \,,
\end{equation}
where we defined 
\begin{equation}
    R=\sum_j r_j \,.
\end{equation}
Here, $(m^L -R) e^{-\Delta \mu_r L}$ is the size of the random subpopulation, generated by spontaneous assembly, and $R e^{-(\Delta \mu_r - \Delta \mu_F)L}$ is the size of the other subpopulation (intermediate or accurate), generated by templated assembly, and which we call the \textit{selected} subpopulation below. 

First, it is convenient to change variables from $(\Delta \mu_F,x_0)$ to $(\omega, x_0)$, where $\omega$ is the fraction of the total population which belongs to the random subpopulation, i.e. to the peak centred around $x=x_r$ in the distribution of error fractions.
The fraction $\omega$ is given by:
\begin{equation}
\label{eq_omega}
    \omega=\frac{m^L -R}{e^{\Delta \mu_F L} R  + m^L -R} \,.
\end{equation}
Since $\gamma=0$ here, $r_j$ and $R$ are independent of $\Delta \mu_F$, and thus \cref{eq_omega} can be inverted to express $\Delta \mu_F$ as a function of $\omega$ and $x_0$:
\begin{equation}
\label{eq_DmuF_w}
    \Delta \mu_F=\Delta \mu_F^\circ (x_0) +\frac{1}{L}\ln \lp \frac{1-\omega}{\omega} \rp \,,
\end{equation}
where we identify 
\begin{equation}
\label{eq_DmuF_equal_pop}
    \Delta \mu_F^\circ (x_0) = \frac{1}{L} \ln \lp \frac{m^L -R}{R} \rp \,,
\end{equation}
as the fuel drive such that the two subpopulations are equal ($\omega=\omega^*=1/2$) for a given $x_0$. This $\Delta \mu_F^\circ (x_0)$ coincides with the yellow curve which separates regions E1/E2 and B1/B2 in fig.~2b in the main text. 

We now express the Shannon entropy difference $\Delta H$ as a function of $\omega$. The sequence distribution $p= \omega  p_\mathrm{eq} + (1-\omega) p_\mathrm{sel}$ is a mixture of the random distribution $p_\mathrm{eq}$ and the selected distribution
\begin{equation}
    p_\mathrm{sel}(j)=\frac{r_j}{R} \,,
\end{equation}
which are normalized probability distributions associated with the random and selected subpopulations respectively. 
Let us introduce a hidden label $Y$, with $Y=r$ for the random component and $Y=s$ for the selected component. The joint entropy between label $Y$ and sequence $J$ can be decomposed in two ways: $\mathcal H[J,Y]=\mathcal H[Y]+\mathcal H[J|Y]=\mathcal H[J]+\mathcal H[Y|J]$.
Dividing by $L$, this identity gives the exact mixture formula
\begin{equation}
  H[p]=\omega H[p_{\rm eq}]+( 1-\omega ) H[p_{\rm sel}]+\frac{H_b(\omega)}{L}-\frac{H[Y|J]}{L}\,,
  \label{eq_SI_mixture_exact}
\end{equation}
with binary entropy
\begin{equation}
  H_b(\omega)=-\omega\ln\omega-( 1-\omega ) \ln ( 1-\omega ) \,.
  \label{eq_SI_binary_entropy}
\end{equation}
The conditional entropy $H[Y|J]$ measures the remaining uncertainty on the component label after observing the sequence, coming from the overlap of the supports of the distributions in the mixture. In the coexistence region relevant here, the random and selected peaks are separated by a large-deviation gap. As shown in \cref{sec_H_overlap}, this gives $H[Y|J]=O\lp e^{-LK}\rp$ for some positive $K$. Hence, the information content of the distribution mixture is given by
\begin{equation}
    \Delta H = (1-\omega) \lp H[p_\mathrm{eq}] - H[p_\mathrm{sel}] \rp - \frac{H_b(\omega)}{L} + O(e^{-L K}) \,.
\end{equation}
The entropy difference between the two subpopulation distributions can be computed as
\begin{align}
    H[p_\mathrm{eq}] - H[p_\mathrm{sel}] &= \frac{1}{L} \ln \lp \frac{m^L}{R} \rp + \frac{1}{L} \sum_j p_\mathrm{sel}(j) \ln r_j \\
    \label{eq_ent_sel}
    &= \Delta \mu_F^\circ(x_0) - \frac{\mathcal{S}(x_0)}{L} + O\lp e^{-L K_R}\rp \,,
\end{align}
where we defined 
\begin{equation}
\label{eq_S_def}
    \mathcal{S}(x_0)= L H[p_\mathrm{sel}] - \ln R = -\sum_j p_\mathrm{sel}(j) \ln r_j \geq 0 \,.
\end{equation}
The remainder term comes from the transformation $\ln(m^L) = \ln(m^L -R) + O\lp e^{-L K_R}\rp $, and decays exponentially fast with rate $K_R>0$, as detailed in \cref{sec_R_approx}.

Finally, combining the above results, we obtain 
\begin{equation}
\label{eq_eta_w}
    \eta(\omega,x_0) =\frac{(1-\omega)(\Delta \mu_F^\circ(x_0)-\mathcal{S}(x_0)/L) - H_b(\omega)/L}{\Delta \mu_F^\circ(x_0) + \ln \lp \frac{1-\omega}{\omega} \rp /L} + O(e^{-L \min(K,K_R)}) \,.
\end{equation}
The benefit of the change of variables $(\Delta \mu_F,x_0) \to (\omega,x_0)$ is that the efficiency is now a simple function of $\omega$.

\subsection{Maximizing $\eta$ over $\omega$ at fixed $x_0$}
\label{sec_max_om}

The variable $\omega$ goes to zero at maximum efficiency, while $L$ goes to infinity. Therefore the expansion of \cref{eq_eta_w} must be performed only after we know the scale of the true optimizer. The proof follows three steps: First, a trial value $\omega_t$ gives an upper bound on the optimal loss $1-\eta$. Second, this bound excludes incompatible scales for $\omega$ and $\ln\omega$. Third, the expression for $\eta$ is expanded in the region where the optimizer is known to lie.

In this subsection $x_0$ is fixed. To simplify notation, we write
\begin{align}
  D &= \Delta\mu_F^\circ(x_0) \,,\\
  \mathcal{S} &= \mathcal{S}(x_0) \,,\\
  \ell\lp\omega\rp &= \ln\lp\frac{1-\omega}{\omega}\rp \,.
  \label{eq_SI_ell_def}
\end{align}
Up to the exponentially small term in \cref{eq_eta_w}, the efficiency loss can be written exactly as
\begin{equation}
  1-\eta\lp\omega,x_0\rp=
  \frac{\omega D+L^{-1}\lbk\ell\lp\omega\rp+\lp1-\omega\rp\mathcal{S}+H_b\lp\omega\rp\rbk
  }{D+L^{-1}\ell\lp\omega\rp} \,.
  \label{eq_SI_one_minus_eta_omega}
\end{equation}

\subsubsection{Trial bound and scale of the optimizer}

Let us consider the trial random fraction $\omega_t=1/(LD)$, then simple algebra leads to $1-\eta(\omega_t,x_0)=O\lp \ln L/L\rp$. Therefore, the maximizer $\omega^\ddagger=\underset{\omega}{\arg\max} \ \eta(\omega,x_0) $ obeys
\begin{equation}
  1-\eta(\omega^\ddagger,x_0) \leq C\frac{\ln L}{L}\,
  \label{eq_SI_trial_bound_omega}
\end{equation}
for some constant $C>0$ and large $L$.

We first show that maximizer $\omega^\ddagger$ vanishes in the large $L$ limit. 
Indeed, if $\omega\geq\omega_0>0$ along a subsequence, \cref{eq_SI_one_minus_eta_omega} gives $1-\eta\ge c>0$, contradicting \cref{eq_SI_trial_bound_omega}.
Thus $\omega^\ddagger\to 0$ as $L\to \infty$.

Next, we define
\begin{equation}
  u^\ddagger=\ln\frac{1}{\omega^\ddagger}\,.
\end{equation}
Since $\omega^\ddagger\to0$, we have $\ell\lp\omega^\ddagger\rp=u^\ddagger+o(1)$. All terms in the numerator of \cref{eq_SI_one_minus_eta_omega} are non-negative, and therefore
\begin{equation}
  1-\eta\lp\omega^\ddagger,x_0\rp\geq c\frac{u^\ddagger/L}{D+u^\ddagger/L}\,,
  \label{eq_SI_u_lower_bound}
\end{equation}
for some constant $c>0$.
Combining \cref{eq_SI_trial_bound_omega,eq_SI_u_lower_bound} gives
\begin{equation}
  \frac{u^\ddagger/L}{D+u^\ddagger/L}\le C'\frac{\ln L}{L}\,,
  \label{eq_SI_u_bound_fraction}
\end{equation}
with $C'=C/c>0$.
The right-hand side vanishes when $L\to\infty$, so $u^\ddagger/L\to0$. Then the denominator on the left-hand side is at most $2D$ for large $L$, and \cref{eq_SI_u_bound_fraction} implies
\begin{equation}
  \ln \lp1/\omega^\ddagger\rp=O\lp\ln L\rp\,.
  \label{eq_SI_u_bound}
\end{equation}

Finally, since all terms in the numerator of \cref{eq_SI_one_minus_eta_omega} are non-negative, using $\ell\lp\omega^\ddagger\rp/L=o(1)$ gives
\begin{equation}
  1-\eta\lp\omega^\ddagger,x_0\rp\ge c\omega^\ddagger\,,
  \label{eq_SI_omega_lower_bound_loss}
\end{equation}
for some constant $c>0$.
Combining \cref{eq_SI_trial_bound_omega,eq_SI_omega_lower_bound_loss} gives
\begin{equation}
  \omega^\ddagger=O\lp \frac{\ln L}{L}\rp\,.
  \label{eq_SI_omega_bound}
\end{equation}

\subsubsection{Expansion of the efficiency in the optimizer region}

We now expand \cref{eq_SI_one_minus_eta_omega} for $\omega$ and $u=\ln(1/\omega)$ in the region determined by \cref{eq_SI_u_bound,eq_SI_omega_bound}: 
\begin{equation}
  1-\eta\lp\omega,x_0\rp
  =\omega+\frac{\mathcal{S}+u}{LD}-\frac{u^2}{L^2D^2}+O\lp\frac{\ln L}{L^2}\rp\,,
  \label{eq_SI_eta_omega_next_order}
\end{equation}
Note that the exponentially-decaying remainder in \cref{eq_eta_w} is absorbed in the remainder $O \lp \ln L /L^2 \rp$ of \cref{eq_SI_eta_omega_next_order} because it decays much faster. 

Up to the remainder term, \cref{eq_SI_eta_omega_next_order} can be written as $\eta\lp\omega,x_0\rp = \eta_0\lp\omega,x_0\rp + \eta_1(\omega,x_0)$ with leading order $\eta_0\lp\omega,x_0\rp=1-\omega-(\mathcal{S}+u)/LD$ and subleading order $\eta_1(\omega,x_0)=u^2/(L^2D^2)$. 
If only the leading part $\eta_0$ is maximized, one finds
\begin{equation}
  \omega_0^\ddagger=\frac1{LD}\,.
\end{equation}
The subleading part $\eta_1$ gives the correction. Indeed, Taylor expanding $\partial \eta/\partial\omega$ as
\begin{equation}
    \lp\frac{\partial \eta}{\partial\omega}\rp_{\omega=\omega^\ddagger} \approx \lp\frac{\partial \eta_1}{\partial\omega}\rp_{\omega=\omega_0^\ddagger} + \lp\omega^\ddagger-\omega_0^\ddagger\rp \lp\frac{\partial^2 \eta_0}{\partial\omega^2}\rp_{\omega=\omega^\ddagger_0} \,,
\end{equation}
where by definition $ \lp \partial \eta /\partial\omega \rp_{\omega=\omega^\ddagger}=0$, gives at leading order
\begin{equation}
    \omega^\ddagger-\omega_0^\ddagger= -\lp\frac{\partial \eta_1}{\partial\omega}\rp_{\omega=\omega_0^\ddagger}/\lp\frac{\partial^2 \eta_0}{\partial\omega^2}\rp_{\omega=\omega^\ddagger_0} \,.
\end{equation}
Direct computation of the derivatives leads to 
\begin{equation}
    \omega^\ddagger-\omega_0^\ddagger= -\frac{2\ln\lp LD\rp}{L^2D^2} \,.
\end{equation}
In particular, restoring the original notations, we obtain
\begin{equation}
  \omega^\ddagger(x_0)=\frac{1}{L\Delta\mu_F^\circ(x_0)}+O\lp\frac{\ln L}{L^2}\rp\,.
  \label{eq_SI_omega_dagger}
\end{equation}

Substituting \cref{eq_SI_omega_dagger} into \cref{eq_SI_eta_omega_next_order} gives 
\begin{equation}
  \eta_{\max}(x_0)=1-\frac{1+\mathcal{S}(x_0)+\ln\lbk L\Delta\mu_F^\circ(x_0)\rbk}{L\Delta\mu_F^\circ(x_0)}+O\lp\frac{\ln^2 L}{L^2}\rp\,.
  \label{eq_SI_eta_fixed_x0}
\end{equation}
Note that the subleading term in $O\lp\ln^2 L/L^2\rp$ could be given explicitly, but it will not play any role in the maximization of $\eta$ over $x_0$ detailed in \cref{sec_SI_maximize_x0} since we will show that the precision of $\mathcal{S}(x_0)$ is limiting. 

\subsubsection{Interpretation of the result}

The numerator in \cref{eq_SI_eta_fixed_x0} contains three contributions which maintain the efficiency away from its upper bound.

The first term, equal to $1$, comes from the residual fraction of random copies. At the optimum, $\omega^\ddagger \Delta\mu_F^\circ(x_0)=1/L +O\lp\ln L/L^2\rp$, which gives the contribution $1/[L\Delta\mu_F^\circ(x_0)]$ to $1-\eta_{\max}(x_0)$.

The second term, $\mathcal{S}(x_0)$, measures the increase in the entropy of the selected subpopulation due to the smoothness of the sequence selection. 
More precisely, the selected distribution is not obtained by choosing uniformly among a set of fully accepted sequences. Instead, each sequence has a weight $0<r_j<1$, and the selected distribution is obtained by normalizing these weights. \Cref{eq_S_def} shows that $\mathcal{S}/L$ is the entropy excess relative to a hypothetical selector with the same total selected weight $R$ but with binary weights $1$ for accepted sequences and $0$ for rejected ones.
In physical terms, $\mathcal{S}$ is the information penalty associated with the fact that finite specificity does not switch selection abruptly from accepted to rejected sequences. 

Saying that $\mathcal{S}$ is the information penalty associated with having a finite specificity $a$ for the same $x_m$ is only true at leading order. Indeed, taking $a\to\infty$ makes selection abrupt between accepted and rejected sequences, with threshold error fraction $x_0$. However, it also changes the total selected weight from $R$ to $R^*=\sum_{q=0}^{L x_m} \Omega_q$. Therefore, the comparison also contains a mismatch $\ln(R/R^*)$ between the two selected regions. At the maximum-efficiency point this mismatch is $o\lp\mathcal{S}\rp$, so $\mathcal{S}/L$ is the leading entropy cost of finite specificity $a$, but \cref{eq_S_def} is the exact identity used in the derivation.

The third term, $\ln\lbk L\Delta\mu_F^\circ(x_0)\rbk$, comes from the grand-canonical correction associated with maintaining the total population above its equilibrium size. From \cref{eq_Ntot,eq_omega}, we get
\begin{equation}
  \frac{N_{\rm tot}}{N_{\rm tot}^{\rm eq}}=\frac{m^L-R}{m^L\omega}\,.
  \label{eq_SI_Ntot_ratio_omega}
\end{equation}
Since $R/m^L$ is exponentially small in the coexistence region (\cref{sec_R_approx}),
\begin{equation}
  \ln\frac{N_{\rm tot}}{N_{\rm tot}^{\rm eq}}= \ln\frac{1}{\omega}+O\lp e^{-L K_R}\rp\,.
  \label{eq_SI_gc_log_omega}
\end{equation}
At the fixed-$x_0$ optimum,
\begin{equation}
  \ln\frac1{\omega^\ddagger(x_0)}=\ln\lbk L\Delta\mu_F^\circ(x_0)\rbk+O\lp\frac{\ln L}{L}\rp\,.
  \label{eq_SI_gc_log_opt}
\end{equation}
Thus the logarithmic term in \cref{eq_SI_eta_fixed_x0} is precisely the grand-canonical contribution to the information bound at this order.

\subsection{Maximizing $\eta$ over $x_0$}
\label{sec_SI_maximize_x0}

\subsubsection{Definitions}

Since $x_m$ and $x_0$ are linked by $x_m=x_0+\epsilon_L$ with $\epsilon_L=O\lp L^{-1}\rp$ (\cref{eq_xm}), it is convenient to use $x_m$ during the calculation, and to define the distance 
\begin{align}
  \delta = a-\beta(x_m)\,,
  \label{eq_SI_delta_def}
\end{align}
with
\begin{equation}
    \beta(x) = -g'(x)=\ln\frac{(m-1)(1-x)}{x}\,,
    \label{eq_SI_beta_def}
\end{equation}
where $g(x)$ is defined in \cref{eq_def_g}.
Since $\beta(x)$ is strictly decreasing on $[ x_a^{(0)},x_r^{(0)}]$, with $\beta( x_a^{(0)})=a$ and $\beta( x_r^{(0)})=0$, the variable $\delta \ge 0$ provides a monotone measure of how far the selected error fraction $x_m$ lies above the accurate error fraction $x_a^{(0)}$.
Close to $x_m=x_a^{(0)}$, this measure is proportional to the ordinary distance in error fraction 
\begin{equation}
    \delta_x = x_m-x_a^{(0)} \,,
    \label{eq_delta_x}
\end{equation}
as 
\begin{equation}
\delta = C_a \delta_x + O\lp \delta_x^2 \rp\,,
\label{eq_delta_vs_deltax}
\end{equation}
with 
\begin{equation}
    C_a = g''(x_a^{(0)})=\frac{1}{x_a^{(0)}(1-x_a^{(0)})}\,.
\end{equation}

We now introduce the information content ($\Delta H$) of a sequence distribution associated with a distribution of error fractions infinitely peaked at $x$:
\begin{equation}
    I(x) = \ln m+g(x)\,.
    \label{eq_SI_I_def}
\end{equation}

We also introduce
\begin{equation}
\label{eq_def_Z}
    Z(x_m)=\frac{R}{\Omega_{L x_m}}
\end{equation}
which measures the size of the selected subpopulation relative to a selected subpopulation with error fraction infinitely peaked at $x_m$. 

The equal-coexistence fuel drive can be expressed in terms of these two quantities as:
\begin{align}
    \Delta \mu_F^\circ(x_m) &= \frac{1}{L} \ln \lp \frac{m^L}{R} \rp + O\lp e^{-L K_R} \rp \\
    &= \ln m - \frac{1}{L} \ln \Omega_{L x_m} -\frac{1}{L} \ln Z(x_m) + O\lp e^{-L K_R} \rp \\
    &= I(x_m) -\frac{1}{L} \ln Z(x_m) + O\lp\frac{\ln L}{L } \rp\,,
\end{align}
where we used \cref{eq_DmuF_equal_pop}, \cref{eq_lim_Omega}, and the remainder derived in \cref{sec_R_approx}.

Finally, we introduce shorthand notations for
\begin{align}
  I_a &= I(x_a^{(0)})\,,
  \label{eq_SI_Ia_def}\\
  \Lambda &= \ln\lp LI_a\rp\,.
  \label{eq_SI_M_def}
\end{align}

\subsubsection{Asymptotic results}

Since there is a one-to-one mapping between $x_m$ and $\delta$, we now write functions with argument $\delta$ (e.g. \(I(\delta)=I(x_m(\delta))\)).
In the small $\delta$ limit, a simple Taylor expansion gives 
\begin{equation}
  I(\delta)=I_a-\frac{a}{C_a}\delta+O\lp\delta^2\rp\,.
  \label{eq_SI_I_delta_expansion}
\end{equation}

In the following, we will use the following asymptotic behaviours near $\delta=0$:
\begin{align}
  \mathcal{S}(\delta) &= \frac{a}{\delta}+O(1)+O\lp\frac{1}{L\delta^3}\rp\,,\label{eq_SI_S_delta_property}\\
  Z(\delta) &= \frac1\delta+O(1)+O\lp\frac{1}{L\delta^3}\rp\,.
  \label{eq_SI_Z_delta_property}
\end{align}
Those expressions for $\mathcal{S}$ and $Z$ are not used until the minimizer is shown to lie in their validity regime. For very small $\delta$ such that $O\lp1/L\delta^3\rp$ is not controlled, we instead use the finite-$L$ bounds
\begin{align}
  \mathcal{S}(\delta)&\ge c_S\min\lp\frac1\delta,\sqrt L\rp\,,
  \label{eq_SI_S_general_bound} \\
  Z(\delta)&\le c_Z\min\lp\frac1\delta,\sqrt L\rp \,.
  \label{eq_SI_Z_general_bound}
\end{align}
\Cref{eq_SI_S_delta_property,eq_SI_Z_delta_property} are proved separately in \cref{sec_SI_properties_S_Z}, and \cref{eq_SI_S_general_bound,eq_SI_Z_general_bound} in \cref{sec_SI_general_bound_S}.

Finally, we define
\begin{equation}
  F_L(\delta)=\frac{1+\mathcal{S}(\delta)+\ln\lbk L\Delta\mu_F^\circ(\delta)\rbk}{\Delta\mu_F^\circ(\delta)}\,,
  \label{eq_SI_F_delta_def}
\end{equation}
so that
\begin{equation}
  1-\eta_{\max}(\delta)=\frac{1}{L}F_L(\delta)+O\lp\frac{\ln^2L}{L^2}\rp\,.
  \label{eq_SI_eta_delta_F}
\end{equation}

The optimization follows the same logic as in \cref{sec_max_om} since it will be shown that $\delta$ goes to zero at maximum efficiency, while $L$ goes to infinity. Therefore the expansion of \cref{eq_SI_eta_delta_F} must be performed only after we know the scale of the true optimizer. The proof follows three steps: First, a trial value $\delta_t$ gives an upper bound on the optimal loss $1-\eta$. Second, this bound excludes incompatible scales for $\delta$ and $1/\delta$. Third, the expression for $\eta$ is expanded in the region where the optimizer is known to lie.

\subsubsection{Trial bound and scale of the optimizer}
\label{sec_trial_delta}

Let us define the small parameter
\begin{equation}
  \varepsilon=\Lambda^{-1/2}\,,
  \label{eq_SI_epsilon_delta}
\end{equation}
and the trial value
\begin{equation}
  \delta_t=\varepsilon\,.
  \label{eq_SI_delta_trial_value}
\end{equation}
Then $L\delta_t^3=L/\Lambda^{3/2}\to\infty$, so \cref{eq_SI_S_delta_property,eq_SI_Z_delta_property} are valid at the trial point. 
The asymptotic expression for $Z$ gives 
$\ln Z(\delta_t)/L=O\lp \ln \Lambda/L\rp$. This is negligible compared with the
variation $I_a-I(\delta_t)=O\lp \Lambda^{-1/2}\rp$.
Using \cref{eq_SI_I_delta_expansion}, in the large $L$ limit we find
\begin{equation}
  F_L(\delta_t)=\frac{\Lambda}{I_a}+K_t\sqrt \Lambda+O(1) 
  \label{eq_SI_delta_trial_bound}
\end{equation}
for a finite constant $K_t>0$. Hence the true minimum is at most the right-hand side of \cref{eq_SI_delta_trial_bound}.

First, we show that $\delta$ cannot stay bounded away from zero. If $\delta\ge\delta_0>0$, then $I(\delta)\le I_a-c_0$ for some $c_0>0$. Consequently $F_L(\delta)\ge \Lambda/(I_a-c_0)+O(1)$, which is larger than the trial value by order $\Lambda$. Thus the minimizer satisfies $\delta^\ddagger\to0$.

Second, we show that $\delta$ cannot be too large. If $\delta\ge C\varepsilon$, then for small enough $\delta$ and large $L$,
\begin{equation}
  \Delta\mu_F^\circ(\delta)\le I_a-\frac{a}{2C_a}\delta\,.
  \label{eq_SI_large_delta_D_bound}
\end{equation}
Since $\mathcal{S}\ge0$, we obtain
\begin{equation}
  F_L(\delta)\ge \frac{\Lambda+O(1)}{I_a-a\delta/(2C_a)}\,.
  \label{eq_SI_large_delta_F_bound_start}
\end{equation}
Expanding the denominator gives
\begin{equation}
  F_L(\delta)\ge \frac{\Lambda}{I_a}+\frac{a C}{4C_a I_a^2}\sqrt \Lambda+O(1)\,.
  \label{eq_SI_large_delta_F_bound}
\end{equation}
Choosing $C$ large enough makes this lower bound larger than the trial value in \cref{eq_SI_delta_trial_bound}. Thus there exists a $C>0$ such that the minimizer obeys $\delta^\ddagger \le C\varepsilon$ in the large $L$ limit.

Third, we show that $\delta$ cannot be too small. If $\delta\le c\varepsilon$, then for fixed $c>0$ and large $L$, both $1/\delta$ and $\sqrt L$ are at least $1/(c\varepsilon)$, so \cref{eq_SI_S_general_bound} gives
\begin{equation}
  \mathcal{S}(\delta)\ge \frac{c_S}{c\varepsilon}\,.
  \label{eq_SI_small_delta_S_bound} 
\end{equation}
Moreover, \cref{eq_SI_Z_general_bound} implies $Z(\delta)\le c_Z\sqrt L$ so that $\ln Z/L=o(1)$. Hence $\Delta\mu_F^\circ(\delta)=I_a+o(1)$ in this small-$\delta$ region and we get
\begin{equation}
  F_L(\delta)\ge \frac{\Lambda}{I_a}+\frac{c_S}{2 c I_a}\sqrt \Lambda+O(1)\,.
  \label{eq_SI_small_delta_F_bound}
\end{equation}
Choosing $c$ small enough makes this larger than the trial value in \cref{eq_SI_delta_trial_bound}. Thus there exists a $c>0$ such that the minimizer obeys $\delta^\ddagger \ge c\varepsilon$ in the large $L$ limit.

Combining the two exclusions, we have proved that there exist constants $0<c<C<\infty$ such that
\begin{equation}
  c\varepsilon\le \delta^\ddagger\le C\varepsilon\,.
  \label{eq_SI_delta_theta}
\end{equation}

\subsubsection{Expansion of the efficiency in the optimizer region}

We now expand \cref{eq_SI_F_delta_def} for $\delta$ in the region determined by \cref{eq_SI_delta_theta}:
\begin{equation}
  \delta=p\varepsilon\,,
  \label{eq_SI_delta_p_epsilon}
\end{equation}
with $p\in[c,C]$. On this scale, $L\delta^3\to\infty$, and hence the remainders in \cref{eq_SI_S_delta_property,eq_SI_Z_delta_property} are controlled. Therefore:
\begin{equation}
  F_L(p\varepsilon)=\frac{\Lambda}{I_a}+\frac{1}{\varepsilon}G(p)+O(1)\,,
  \label{eq_SI_F_G_uniform}
\end{equation}
where
\begin{equation}
  G(p)=\frac{a}{I_a p}+\frac{a p}{C_a I_a^2}\,.
  \label{eq_SI_G_p_def}
\end{equation}
The first term in $G$ comes from $\mathcal{S}\sim a/\delta$, and the second term comes from expanding $1/I(\delta)$.
The function $G$ has a unique minimum at
\begin{equation}
  p_0=\sqrt{C_a I_a}\,,
  \label{eq_SI_p0_def}
\end{equation}
with 
\begin{equation}
  G(p_0)=\frac{1}{I_a}\frac{2a}{\sqrt{C_a I_a}}\,.
  \label{eq_SI_G_min}
\end{equation}

Let $\delta^\ddagger=p^\ddagger \varepsilon$ be a minimizer of $F_L(\delta)$, so that, by definition, $F_L(\delta^\ddagger) \le F_L(p_0 \varepsilon)$. Using \cref{eq_SI_F_G_uniform}, this implies
\begin{equation}
    G(p^\ddagger) - G(p_0) = O(\varepsilon) \,.
    \label{eq_DG_upbound}
\end{equation}
On the other hand, a Taylor expansion of $G$ gives
\begin{equation}
    G(p) - G(p_0) = \frac{1}{2}(p-p_0)^2 G''(p_0)+O((p-p_0)^3) \,,
    \label{eq_G_Taylor}
\end{equation}
where $G''(p)=2a/(I_a p^3) >0$ for all $p\in[c,C]$. 
Given \cref{eq_DG_upbound} and the fact that $G$ has a unique minimum at $p_0$, we conclude that $p^\ddagger \to p_0$. Therefore, \cref{eq_G_Taylor} implies that there is a constant $c>0$ such that
\begin{equation}
    G(p^\ddagger) - G(p_0) \ge c (p^\ddagger-p_0)^2 \,.
    \label{eq_DG_lowbound}
\end{equation}
Combining \cref{eq_DG_upbound,eq_DG_lowbound}, we find that
\begin{equation}
    p^\ddagger-p_0 = O(\sqrt{\varepsilon}) \,.
\end{equation}
Finally, the minimizer of $F_L$ is given by
\begin{equation}
    \delta^\ddagger = \sqrt{C_a I_a} \Lambda^{-1/2} + O \lp \Lambda^{-3/4} \rp \,.
    \label{eq_delta_ddagger}
\end{equation}

The correction in $\delta^\ddagger$ does not affect the value of $F_L$ at the optimum, since $(G(p^\ddagger) - G(p_0))/\varepsilon=O(1)$ is absorbed by the remainder $O(1)$ in \cref{eq_SI_F_G_uniform}. 
Therefore, the maximum efficiency is given by
\begin{equation}
  \eta_{\max}=1-\frac{1}{L I_a}\lbk \Lambda+\frac{2a}{\sqrt{C_a I_a}}\sqrt \Lambda\rbk+O\lp\frac1L\rp\,.
  \label{eq_SI_eta_max_Lambda}
\end{equation}
Since $\Lambda=\ln L+\ln I_a$, replacing $\Lambda$ by $\ln L$ changes \cref{eq_SI_eta_max_Lambda} only at order $1/L$. Thus we recover the form given in the main text:
\begin{equation}
  \eta_{\max}=1-\frac{\ln L+\frac{2a}{\sqrt{C_a I_a}}\sqrt{\ln L}}{L I_a}+O\lp\frac1L\rp\,.
  \label{eq_SI_eta_max_lnL}
\end{equation}

\subsection{Accuracy at maximum efficiency}
\label{sec_xbar_eta_max}

The mean error fraction of the distribution mixture in the regime of phase coexistence between subpopulations of selected and random copies is given by
\begin{equation}
  \bar x(\omega,\delta)=\lp 1-\omega\rp\bar x_{\rm sel}+\omega x_{\rm r}^{(0)}+O\lp \frac{1}{L}\rp\,,
  \label{eq_SI_xbar_mixture} 
\end{equation}
where the remainder comes from $x_r-x_{\rm r}^{(0)}$.
The mean error fraction in the selected subpopulation is given by 
\begin{equation}
    \bar x_{\rm sel} = x_m + O\lp \frac{1}{\delta L}\rp \,,
\end{equation}
where the remainder measures the average error fraction deviation from $x_m$, and is justified in \cref{sec_S_Z_small_delta}. 

At the maximum efficiency for fixed $x_0$, \cref{eq_SI_omega_dagger} gives $\omega^\ddagger=O\lp L^{-1}\rp$.
At the global maximum efficiency, \cref{eq_delta_ddagger} gives $\delta^\ddagger= \sqrt{C_a I_a}  \Lambda^{-1/2} + O\lp \Lambda^{-3/4}\rp$. Both $1/L$ and $1/(\delta L)=O(\sqrt \Lambda/L)$ are negligible compared with $\Lambda^{-3/4}$, therefore the remainder in $\delta^\ddagger$ is what limits the precision of the accuracy at maximum efficiency. Therefore, $\bar{x}_{\eta_\mathrm{max}}=x_m^\ddagger=x_a^{(0)} + \delta_x^\ddagger$ at leading order.

Using \cref{eq_delta_x,eq_delta_vs_deltax,eq_delta_ddagger}, we obtain
\begin{equation}
  \bar x_{\eta_{\max}}=x_a^{(0)}+\sqrt{\frac{I_a}{C_a}}\,\lbk\ln\lp LI_a\rp\rbk^{-1/2}+O\lp \lbk\ln\lp LI_a\rp\rbk^{-3/4}\rp \,.
  \label{eq_SI_accuracy_final}
\end{equation}

Finally, since $x_m=x_0+\ln(k_0/k_r)/(aL)$, the difference between $x_m^\ddagger$ and the corresponding $x_0^\ddagger$ is $O\lp L^{-1}\rp$, which is negligible here.

\subsection{Intermediate results for exponentially-decaying remainders}
\label{sec_exp_remaind}

\subsubsection{Overlap of the mixture components in \cref{eq_SI_mixture_exact}}
\label{sec_H_overlap}

In this section, we bound the conditional entropy $H[Y|J]$ appearing in \cref{eq_SI_mixture_exact}.

Let us define an error fraction $x_c$ such that
\begin{equation}
  x_m<x_c<x_r\,,
  \label{eq_SI_xc_choice}
\end{equation}
and a selected/random classifier $\widehat Y$ such that
\begin{align}
  \widehat Y &= s\quad \text{if } x_j\le x_c\,,\\
  \widehat Y &= r\quad \text{if } x_j> x_c\,.
\end{align}
Since $\widehat Y$ contains less information that sequence $J$, conditioning on the sequence is at least as informative as conditioning on $\widehat Y$: $H[Y|J]\le H[Y|\widehat Y]$. 
We now apply Fano's inequality for binary classifiers: 
\begin{equation}
  H[Y|\widehat Y]\le H_b\lp p_e\rp\,,
  \label{eq_SI_fano}
\end{equation}
where $H_b$ is the binary entropy defined in \cref{eq_SI_binary_entropy} and where the classifier error probability is
\begin{equation}
  p_e=\lp1-\omega\rp p_\mathrm{sel}\lp x>x_c\rp+\omega p_\mathrm{eq}\lp x\le x_c\rp\,.
  \label{eq_SI_error_probability}
\end{equation}

The random distribution has a left tail bounded by (\cref{eq_f_cases}):
\begin{equation}
  p_\mathrm{eq}\lp x\le x_c\rp=O\lp e^{-LI(x_c)}\rp\,,
  \label{eq_SI_random_tail}
\end{equation}
where $I(x)=\ln m+g(x)$ and $I(x_c)>0$ because $x_c<x_r$. The selected distribution has a right tail bounded by (\cref{eq_f_cases}):
\begin{equation}
  p_\mathrm{sel}\lp x>x_c\rp=O\lp e^{-L\Phi(x_c,x_m)}\rp\,,
  \label{eq_SI_selected_tail}
\end{equation}
with $\Phi(x_c,x_m)=I(x_c)-I(x_m)+a\lp x_c-x_m\rp$. We have $\Phi(x_c,x_m)=\int_{x_m}^{x_c} (a-\beta(x))dx >0$ since $\beta$ is decreasing on $[ x_a^{(0)},x_r^{(0)}]$ with $\beta(x_a^{(0)})=a$, $x_a^{(0)} \le x_m \le x \le x_c < x_r^{(0)}$ and $x_m <x_c$. 
Therefore
\begin{equation}
  p_e=O\lp e^{-LK'}\rp\,,
  \label{eq_SI_pe_exp}
\end{equation}
where
\begin{equation}
  K'=\min\{I(x_c),\Phi(x_c,x_m)\}>0\,.
  \label{eq_SI_K_overlap}
\end{equation}

Finally, since $H_b(p_e)=O(p_e \ln(1/p_e))=O(Le^{-LK'})$, for any $0<K<K'$ we obtain
\begin{equation}
  H[Y|J]=O\lp e^{-LK}\rp \,.
  \label{eq_SI_label_entropy_final}
\end{equation}

\subsubsection{Replacing $m^L$ by $m^L-R$}
\label{sec_R_approx}

In this section, we derive the remainder in \cref{eq_ent_sel}. Let us choose $x_c$ satisfying \cref{eq_SI_xc_choice} again and split $R$ into two contributions:
\begin{equation}
    R=\sum_{j, x_j \le x_c} r_j + \sum_{j, x_j > x_c} r_j \,.
\end{equation}
For the first part, we get:
\begin{equation}
  \frac1{m^L}\sum_{j, x_j\le x_c} r_j =O\lp \operatorname{poly}(L)e^{-LI(x_c)}\rp\,,
  \label{eq_SI_left_count_bound}
\end{equation}
with $I(x_c)>0$ since $x_c<x_r$.
To derive this result we used $r_j \le 1$, the fact that since $x_c< x_r$ the largest contribution among $x_j\le x_c$ occurs at $x_j=x_c$, and Stirling expansion for the number of sequences with error fraction $x$:
\begin{equation}
\label{eq_Stirling_ratio}
    \frac{\Omega_{xL}}{m^L}=\operatorname{poly}(L)e^{-LI(x)} \,.
\end{equation}

For $x_j>x_c$, the selected weight is bounded by the rate ratio,
\begin{equation}
  r_j\le \frac{k_j^-}{k_r^-}\le C e^{-aL\lp x_j-x_m\rp}
  \label{eq_SI_rj_tail_bound}
\end{equation}
for some $C>0$, therefore
\begin{equation}
  \frac1{m^L}\sum_{j, x_j>x_c}r_j \le C\sum_{x>x_c} \frac{\Omega_{xL}}{m^L} e^{-aL\lp x-x_m\rp} \,.
\end{equation}
Using \cref{eq_Stirling_ratio} again, each term in the sum contributes at most $\operatorname{poly}(L)e^{-L (I(x)+a(x-x_m))}$ with $I(x)+a(x-x_m)>0$ since $x >x_c >x_m$. Therefore, the corresponding sum is controlled by the largest contribution and it is bounded as
\begin{equation}
  \frac1{m^L}\sum_{j, x_j>x_c}r_j=O\lp \operatorname{poly}(L)e^{-L K_c}\rp\,,
\end{equation}
with $K_c = \underset{x>x_c}{\inf}[I(x)+a(x-x_m)]>0$.

Finally,
\begin{equation}
  \frac{R}{m^L}=O\lp e^{-L K_R}\rp
  \label{eq_SI_R_over_mL}
\end{equation}
for some $K_R>0$. Using $-\ln(1-z)=O(z)$ for exponentially small $z$ gives the required exponentially small correction in \cref{eq_ent_sel}.

\subsection{Properties of $\mathcal{S}$ and $Z$ for small $\delta$}
\label{sec_SI_properties_S_Z}

In this section, we prove the estimates \cref{eq_SI_S_delta_property,eq_SI_Z_delta_property} used in \cref{sec_SI_maximize_x0}. We first derive the small-$\delta$ behaviour of $\mathcal{S}$ and $Z$ in a simplified setting, then explain in \cref{sec_lattice_phase} how the lattice phase and the finite plateau shift modify only the bounded terms. 

Let us first assume that $q_m=Lx_m$ is an integer.

\subsubsection{Small-$\delta$ behaviour of $\mathcal{S}$ and $Z$}
\label{sec_S_Z_small_delta}

Here, it is convenient to work in error space instead of sequence space, so we define $\hat r_n$ as the value of weight $r_j$ for any sequence with $q=q_m+n$ errors:
\begin{equation}
    \hat r_n = \begin{cases}
        \dfrac{1}{1+k_r/k_0}  & \ n \leq -\chi \\[1.2em]
        \dfrac{1}{1+e^{a n}}  & \ n > -\chi \,,
    \end{cases}
    \label{eq_def_rn}
\end{equation}
with lattice phase
\begin{equation}
  \chi=\frac{1}{a}\ln\frac{k_0}{k_r}\,.
  \label{eq_SI_chi_def}
\end{equation}
Then \cref{eq_S_def,eq_def_Z} can be expressed as
\begin{align}
  Z &= \sum_n \frac{\Omega_{q_m+n}}{\Omega_{q_m}}\hat r_n\,,\label{eq_SI_Z_sum_n}\\
  N &= -\sum_n \frac{\Omega_{q_m+n}}{\Omega_{q_m}}\hat r_n\ln\hat r_n\,,\label{eq_SI_N_sum_n}\\
  \mathcal{S} &= \frac{N}{Z}\,.
  \label{eq_SI_S_N_over_Z}
\end{align}
We prove separately in \cref{sec_SI_local_degeneracy_proof} that the local degeneracy estimate is given by 
\begin{equation}
  \frac{\Omega_{q_m+n}}{\Omega_{q_m}}=\exp\lbk \beta(x_m)n+O\lp\frac{n^2}{L}\rp\rbk\,,
  \label{eq_SI_Omega_local_estimate}
\end{equation}
and obeys
\begin{equation}
  \frac{\Omega_{q_m+n}}{\Omega_{q_m}} \le e^{\beta(x_m)n}\,.
  \label{eq_SI_Omega_ineq}
\end{equation}

We first set the lattice phase $\chi=0$ so that the threshold for $\hat r_n$ is at $n=0$. 
The impact of non-zero lattice phases will be explored separately in \cref{sec_lattice_phase}. 

On the left side $n\le0$, $\hat r_n$ is bounded away from zero and $-\ln\hat r_n$ is bounded. Since the degeneracy decreases geometrically to the left, the left-side contributions to $Z$ and $N$ are both $O(1)$.

On the right side $n>0$, the local degeneracy increases exponentially while the selected weights $\hat r_n$ decrease exponentially for large $n$. In order to resolve the remainder in \cref{eq_SI_Omega_local_estimate}, we define a cutoff $n_L$ such that
\begin{align}
  n_L &\to\infty\,,
  \label{eq_SI_nL_to_inf}\\
  \frac{n_L^2}{L} &\to0\,,
  \label{eq_SI_nL_square}\\
  \delta n_L &\to\infty\,.
  \label{eq_SI_delta_nL}
\end{align}
In the regime $L\delta^3\to\infty$, one may for instance choose $n_L=4\delta^{-1}\ln L$. The positive part of the denominator is split as
\begin{equation}
  Z_+=\sum_{0<n\le n_L}\frac{\Omega_{q_m+n}}{\Omega_{q_m}}\hat r_n+\sum_{n>n_L}\frac{\Omega_{q_m+n}}{\Omega_{q_m}}\hat r_n\,.
  \label{eq_SI_Z_positive_split}
\end{equation}
For $0<n\le n_L$, \cref{eq_SI_Omega_local_estimate} gives
\begin{equation}
  \frac{\Omega_{q_m+n}}{\Omega_{q_m}}=e^{\beta(x_m) n}\lbk1+O\lp\frac{n^2}{L}\rp\rbk\,.
  \label{eq_SI_Omega_local_mult}
\end{equation}
Using $\beta(x_m)=a-\delta$ (\cref{eq_SI_delta_def}), we get
\begin{equation}
  e^{\beta(x_m) n}\hat r_n=\frac{e^{-\delta n}}{1+e^{-an}}\,.
  \label{eq_SI_weight_positive_simplified}
\end{equation}
The tail $n>n_L$ is bounded by \cref{eq_SI_Omega_ineq} for degeneracy ratio and satisfies
\begin{equation}
  \sum_{n>n_L}\frac{\Omega_{q_m+n}}{\Omega_{q_m}}\hat r_n=O\lp \frac{e^{-\delta n_L}}{\delta}\rp\,,
  \label{eq_SI_Z_tail_nL}
\end{equation}
which is negligible for the chosen cut-off. Therefore
\begin{align}
  Z_+ &= \sum_{0<n\le n_L}\frac{e^{-\delta n}}{1+e^{-an}}+O\lp\frac1L\sum_{0<n\le n_L}n^2e^{-\delta n}\rp+O\lp\frac{e^{-\delta n_L}}{\delta}\rp\,,
  \label{eq_SI_Z_plus_error}\\
  &= \sum_{0<n\le n_L}e^{-\delta n}+O(1)+O\lp\frac1{L\delta^3}\rp+O\lp\frac{e^{-\delta n_L}}{\delta}\rp\,,\label{eq_SI_Z_plus_simplified}\\
  &= \frac1\delta+O(1)+O\lp\frac1{L\delta^3}\rp\,,
  \label{eq_SI_Z_plus_final}
\end{align}
where the $O(1)$ term comes from replacing $(1+e^{-an})^{-1}$ by $1$ because the error is exponentially summable in $n$, and where $O\lp\frac{e^{-\delta n_L}}{\delta}\rp$ is absorbed in $O(1)$ for the chosen cut-off $n_L=4\delta^{-1}\ln L$. 

Following the same logic, we split the positive-side numerator as
\begin{equation}
  N_+ = \sum_{0<n\leq n_L} \frac{\Omega_{q_m+n}}{\Omega_{q_m}}\hat r_n \ln\frac{1}{\hat r_n} + \sum_{n>n_L} \frac{\Omega_{q_m+n}}{\Omega_{q_m}}\hat r_n \ln\frac{1}{\hat r_n}\,.
\end{equation}
Using \cref{eq_SI_Omega_ineq}, $\hat r_n\leq e^{-an}$ and $\ln(1/\hat r_n)\leq C(1+n)$, we bound the tail for $n>n_L$ as 
\begin{equation}
  \sum_{n>n_L} \frac{\Omega_{q_m+n}}{\Omega_{q_m}}\hat r_n \ln\frac{1}{\hat r_n} = O\lp e^{-\delta n_L} \lp \frac{n_L}{\delta} + \frac{1}{\delta^2} \rp \rp\,.
\end{equation}
Therefore,
\begin{align}
  N_+ &= \sum_{0<n\leq n_L} e^{-\delta n}\lbk a n+\ln\lp 1+e^{-an}\rp \rbk + O\lp \frac{1}{L}\sum_{0<n\leq n_L} n^2(1+n)e^{-\delta n}\rp + O\lp e^{-\delta n_L}\lp \frac{n_L}{\delta}+\frac{1}{\delta^2}\rp\rp \\
  &= a\sum_{0<n\leq n_L} n e^{-\delta n} + O(1) + O\lp\frac{1}{L\delta^4}\rp + O\lp e^{-\delta n_L}\lp \frac{n_L}{\delta}+\frac{1}{\delta^2}\rp\rp \\
  &= \frac{a}{\delta^2}+O(1)+O\lp\frac1{L\delta^4}\rp\,,
  \label{eq_SI_N_plus_final}
\end{align}
where $O\lp e^{-\delta n_L}\lp \frac{n_L}{\delta}+\frac{1}{\delta^2}\rp\rp$ is absorbed in $O(1)$ for the chosen cut-off $n_L=4\delta^{-1}\ln L$. 

Adding the $O(1)$ left-side contributions gives
\begin{align}
  Z &= \frac1\delta+O(1)+O\lp\frac1{L\delta^3}\rp\,,
  \label{eq_SI_Z_small_delta_final}\\
  N &= \frac{a}{\delta^2}+O(1)+O\lp\frac1{L\delta^4}\rp\,.
  \label{eq_SI_N_small_delta_final}
\end{align}
Taking the ratio yields
\begin{equation}
  \mathcal{S}=\frac{a}{\delta}+O(1)+O\lp\frac1{L\delta^3}\rp\,.
  \label{eq_SI_S_small_delta_final}
\end{equation}

\subsubsection{Proof of the local degeneracy estimate}
\label{sec_SI_local_degeneracy_proof}

For $n\ge0$, expressing $\Omega_q$ explicitly with factorials leads, after simplifications, to
\begin{equation}
  \frac{\Omega_{q_m+n}}{\Omega_{q_m}}=e^{\beta(x_m) n}e^{P_L(n)}\,,
  \label{eq_SI_product_ratio_positive}
\end{equation}
where
\begin{equation}
  P_L(n)=\sum_{r=1}^{n}\lbk \ln\lp1-\frac{r-1}{L-q_m}\rp -\ln\lp1+\frac{r}{q_m}\rp \rbk\,.
  \label{eq_SI_PL_positive}
\end{equation}
Since $r \ge 1$ and $L > q_m >0$, we have $P_L(n) \le 0$ which proves \cref{eq_SI_Omega_ineq}.

Let us define $u=(r-1)/(L-q_m)$ and $v=r/q_m$. Usual logarithmic inequalities give us $\ln(1-u) \le -u$ and $-v \le - \ln(1+v)$. To give two-sided bounds on $P_L$, we now need to lower bound $\ln(1-u)$ and to upper bound $- \ln(1+v)$. 
Since $x_a^{(0)}\leq x_m\leq x_r^{(0)}$, we have $q_m\geq Lx_a^{(0)}$ and $L-q_m\geq L\lp 1-x_r^{(0)}\rp$. We now restrict the estimate to $0\leq n\leq \zeta L$, where $\zeta>0$ is fixed and chosen small enough. For any $1\leq r\leq n$, this gives
\begin{align}
  0\leq \frac{r-1}{L-q_m}&\leq \frac{\zeta}{1-x_r^{(0)}}\,, \\
  0\leq \frac{r}{q_m}&\leq \frac{\zeta}{x_a^{(0)}}\,.
\end{align}
Choosing, for instance,
\begin{equation}
  \zeta\leq \frac{1}{2}\min\lbk x_a^{(0)},1-x_r^{(0)}\rbk\,,
\end{equation}
gives $0 \leq u \leq 1/2$ and $0 \leq v \leq 1/2$ for any $L$, $n$ and $r$.
For $0\leq u\leq 1/2$ and $0\leq v\leq 1/2$ we use
\begin{align}
  -2u &\leq -\frac{u}{1-u}\leq \ln(1-u) \,, \\
  -\ln(1+v) &\leq - \frac{v}{1+v} \leq -\frac{2}{3}v \,.
\end{align}
Finally, we showed that there exist positive constants $c$ and $C$, independent of $L$ and $n$, such that

\begin{align}
  -C u &\le \ln\lp1-u\rp\le -u\,,\label{eq_SI_log_one_minus_bounds}\\
  -v &\le -\ln\lp1+v\rp\le -c v\,.
  \label{eq_SI_log_one_plus_bounds}
\end{align}

Applying these inequalities term by term gives
\begin{equation}
  -C\frac{n^2}{L}\le P_L(n)\le -c\frac{n^2}{L}\,.
  \label{eq_SI_PL_gaussian_bounds}
\end{equation}
In particular,
\begin{equation}
  P_L(n)=O\lp\frac{n^2}{L}\rp\,,
  \label{eq_SI_PL_O_bound}
\end{equation}
which proves \cref{eq_SI_Omega_local_estimate} for $n\ge0$. For $n<0$, the proof is similar with $q_m$ and $L-q_m$ interchanged and the same logarithmic bounds give the same estimate. 

Note that in the region $n \leq n_L$ where \cref{eq_SI_PL_O_bound} is used in \cref{sec_S_Z_small_delta}, the constraint $n=O(L)$ we imposed here with constant $\zeta$ is automatically fulfilled for all sufficiently large $L$ because \cref{eq_SI_nL_to_inf,eq_SI_nL_square} imply $n_L/L\to0$.

The sharper two-sided inequality \cref{eq_SI_PL_gaussian_bounds} is not needed for \cref{eq_SI_S_small_delta_final}, but it is used below for the general finite-$L$ bound on $\mathcal{S}$, \cref{eq_SI_S_general_bound}, derived in \cref{sec_SI_general_bound_S}.

\subsubsection{General bounds on $\mathcal{S}$ and $Z$}
\label{sec_SI_general_bound_S}

In this section we prove the general bounds \cref{eq_SI_S_general_bound,eq_SI_Z_general_bound}. Let us introduce the notation 
\begin{equation}
  W=\min\lp\frac1\delta,\sqrt L\rp\,,
  \label{eq_SI_WL_def}
\end{equation}
and the total weight
\begin{equation}
  w_n=\hat{r}_n\frac{\Omega_{q_m+n}}{\Omega_{q_m}}\,.
\end{equation}

Using $1/2 \leq 1/(1+e^{-a n}) \leq 1$ for $n \ge 0$, and the two-sided bound \cref{eq_SI_PL_gaussian_bounds}, we know there exist constants $K,c,C>0$ and a fixed small $\zeta>0$ such that, for $0\le n\le \zeta L$,
\begin{equation}
  K^{-1}e^{-\delta n-C n^2/L}\le w_n \le K e^{-\delta n-c n^2/L}\,.
  \label{eq_SI_w_gaussian_bounds}
\end{equation}
Since $\mathcal{S}=N/Z$, we upper bound the denominator $Z$ using the upper bound in \cref{eq_SI_w_gaussian_bounds} and we lower bound the numerator $N$ using the lower bound in \cref{eq_SI_w_gaussian_bounds}. 

The contribution from the positive side of the denominator is split as
\begin{equation}
  Z_+=\sum_{0\leq n\leq \zeta L}w_n+\sum_{n>\zeta L}w_n\,.
\end{equation}
For $0\leq n\leq \zeta L$, \cref{eq_SI_w_gaussian_bounds} gives
\begin{equation}
  \sum_{0\leq n\leq \zeta L}w_n\leq K\sum_{n\geq0}e^{-\delta n-cn^2/L}\,.
\end{equation}
The last sum is bounded in two different ways:
\begin{equation}
  \sum_{n\geq0}e^{-\delta n-cn^2/L}\leq \sum_{n\geq0}e^{-\delta n}=O\lp\frac1\delta\rp\,,
\end{equation}
and a comparison with the Gaussian integral gives
\begin{equation}
  \sum_{n\geq0}e^{-\delta n-cn^2/L}\leq \sum_{n\geq0}e^{-cn^2/L}=O\lp\sqrt L\rp\,.
\end{equation}
Therefore,
\begin{equation}
  \sum_{0\leq n\leq \zeta L}w_n=O(W)\,.
\end{equation}
Since each term in $P_L(n)$ is non-positive, $P_L(n)$ is decreasing in $n$. Hence, for $n>\zeta L$,
\begin{equation}
  P_L(n)\leq P_L(\zeta L)\leq -c\zeta^2L\,,
\end{equation}
Moreover, for $n\ge0$:
\begin{equation}
  e^{\beta(x_m)n}\hat{r}_n=\frac{e^{-\delta n}}{1+e^{-an}}\leq 1\,.
\end{equation}
Thus every term in the tail is bounded by a constant times $e^{-c\zeta^2L}$, and since there are at most $L$ such terms,
\begin{equation}
  \sum_{n>\zeta L}w_n=O\lp Le^{-c\zeta^2L}\rp\,.
\end{equation}
This term is exponentially small and is therefore negligible compared with $W$. The negative side $n<0$ gives a bounded contribution in the small-$\delta$ regime considered here, because then $\beta(x_m)=a-\delta$ is bounded away from zero and the degeneracy decreases geometrically to the left. Since $W$ is bounded from below by a positive constant, this contribution is also absorbed in $O(W)$. We have therefore shown that
\begin{equation}
  Z \le c_Z W\,.
  \label{eq_SI_Z_general_upper_bound}
\end{equation}

We now lower bound the numerator
\begin{equation}
  N=\sum_n w_n\ln\frac1{\hat{r}_n}\,.
\end{equation}
The terms with $n \leq 0$ and $n>\zeta L$ are non-negative, so they can be discarded when seeking for a lower bound. 
To obtain the lower bound, we keep only the window
\begin{equation}
  \mathcal{I}_L=\lbk \frac{W}{4},\frac{W}{2}\rbk\cap\mathbb{N}\,.
\end{equation}
In the large $L$ and small $\delta$ regime where the lower bound on $\mathcal{S}$ is used (small-$\delta$ exclusion step in \cref{sec_trial_delta}), $W$ is large, therefore $\mathcal{I}_L$ contains at least $c_1 W$ integers. Moreover, because $W\leq1/\delta$ and $W\leq\sqrt L$, every $n\in\mathcal{I}_L$ satisfies
\begin{align}
  \delta n &\leq\frac12\,, \\
  \frac{n^2}{L}&\leq\frac14\,.
\end{align}
For sufficiently large $L$, we also have $n\leq W/2\leq \sqrt L/2\leq \zeta L$, so the lower bound in \cref{eq_SI_w_gaussian_bounds} applies on the whole window. Hence, for $n\in\mathcal{I}_L$,
\begin{equation}
  w_n\geq K^{-1}e^{-1/2-C/4}\,.
\end{equation}
Moreover, for $n\in\mathcal{I}_L$:
\begin{equation}
  \ln\frac1{\hat{r}_n}=\ln\lp1+e^{an}\rp\geq an\geq \frac{aW}{4}\,.
\end{equation}
Therefore each term in the window contributes at least a constant times $W$, and there are at least a constant times $W$ such terms. Consequently,
\begin{equation}
  N\geq c_2W^2\,.
  \label{eq_SI_N_general_lower_bound}
\end{equation}
Combining \cref{eq_SI_Z_general_upper_bound,eq_SI_N_general_lower_bound}, we obtain
\begin{equation}
  \mathcal{S}\geq c_S W\,.
\end{equation}

\subsubsection{Lattice phase and non zero plateau shift}
\label{sec_lattice_phase}

In this section, we relax the simplifying assumptions that $Lx_m$ is an integer and $\chi=0$, and show that it only changes bounded terms in $\mathcal{S}$ and $Z$.

Let the floor and decimal parts of $Lx_m$ be defined as
\begin{align}
  q_0 &= \lfloor Lx_m\rfloor\,,
  \label{eq_SI_q0_floor}\\
  \nu &= Lx_m-q_0\in[0,1[\,.
  \label{eq_SI_nu_phase}
\end{align}
We now index error numbers with $k=q-q_0$, so that the weights \cref{eq_def_rn} are given by
\begin{equation}
  \hat r_{k,\nu,\chi}=
  \begin{cases}
  \dfrac{1}{1+k_r/k_0}\,, & k-\nu\le -\chi\,,\\[1.2em]
  \dfrac{1}{1+e^{a(k-\nu)}}\,, & k-\nu> -\chi\,,
  \end{cases}
  \label{eq_SI_rhat_shifted_chi}
\end{equation}
with lattice phase $\chi$ defined in \cref{eq_SI_chi_def}.

With the lattice-dependent weights $\hat r_{k,\nu,\chi}$ and the smooth continuation $\Omega^\ast(Lx_m)$ for non-integer arguments, $Z$ is defined as
\begin{equation}
  Z=\frac{R}{\Omega^\ast(Lx_m)}=\sum_{k=-q_0}^{L-q_0}\frac{\Omega_{q_0+k}}{\Omega^\ast(Lx_m)}\hat r_{k,\nu,\chi}\,.
  \label{eq_SI_Z_lattice_start}
\end{equation}
The local degeneracy factor in \cref{eq_SI_Z_lattice_start} can be written as
\begin{equation}
  \frac{\Omega_{q_0+k}}{\Omega^\ast(Lx_m)}=\frac{\Omega_{q_0}}{\Omega^\ast(Lx_m)}\frac{\Omega_{q_0+k}}{\Omega_{q_0}}\,.
  \label{eq_SI_lattice_factorization}
\end{equation}
Since $q_0=Lx_m-\nu$, a smooth expansion of $\Omega^\ast$ shows that the first factor is
\begin{equation}
  \frac{\Omega_{q_0}}{\Omega^\ast(Lx_m)}=e^{-\beta(x_m)\nu}\lbk1+O\lp L^{-1}\rp\rbk\,.
  \label{eq_SI_Omega_q0_smooth}
\end{equation}
We showed in \cref{sec_SI_local_degeneracy_proof} that in the local window, the second factor obeys
\begin{equation}
  \frac{\Omega_{q_0+k}}{\Omega_{q_0}}=e^{\beta(x_m)k}\lbk1+O\lp\frac{1+k^2}{L}\rp\rbk\,.
  \label{eq_SI_Omega_q0k_q0}
\end{equation}
Substituting \cref{eq_SI_Omega_q0_smooth,eq_SI_Omega_q0k_q0} into \cref{eq_SI_lattice_factorization} gives
\begin{equation}
  \frac{\Omega_{q_0+k}}{\Omega^\ast(Lx_m)}=e^{\beta(x_m)(k-\nu)}\lbk1+O\lp\frac{1+k^2}{L}\rp\rbk\,.
  \label{eq_SI_Omega_smooth_lattice}
\end{equation}

We now identify the first integer on the positive side (defined by $k-\nu > -\chi$):
\begin{equation}
  k_{\nu,\chi}=\lfloor \nu-\chi\rfloor+1\,,
  \label{eq_SI_k_nu_chi_def}
\end{equation}
We also define
\begin{equation}
  d_{\nu,\chi}=k_{\nu,\chi}-\nu\in]-\chi,1-\chi]\,.
  \label{eq_SI_d_nu_chi_def}
\end{equation}
On the positive side, we change the summation index by writing $k=k_{\nu,\chi}+j$, with $j\geq0$. Since $k-\nu=d_{\nu,\chi}+j$ and $\delta=a-\beta(x_m)$, we have
\begin{align}
  Z_+ &=\sum_{j\geq0}\frac{e^{-\delta(d_{\nu,\chi}+j)}}{1+e^{-a(d_{\nu,\chi}+j)}}+O\lp\frac1L\sum_{j\geq0}\lp1+j^2\rp e^{-\delta j}\rp\,.
  \label{eq_SI_Z_soft_lattice_step} \\
  &=\sum_{j\geq0}\frac{e^{-\delta(d_{\nu,\chi}+j)}}{1+e^{-a(d_{\nu,\chi}+j)}}+O\lp\frac1{L\delta^3}\rp\,.
  \label{eq_SI_Z_soft_lattice}
\end{align}
As before, extending the upper summation limit to infinity in $Z_+$ only adds an exponentially
small tail, because $\delta L\to\infty$ on the scale considered here. 
Because $d_{\nu,\chi}$ is bounded for fixed $\chi$, this gives
\begin{equation}
  Z_+=\frac1\delta+O(1)+O\lp\frac1{L\delta^3}\rp\,.
  \label{eq_SI_Z_soft_lattice_asymptotic}
\end{equation}
The negative side contains the terms $k<k_{\nu,\chi}$. There, $\hat r_{k,\nu,\chi}$ is constant and $k-\nu$ is bounded above while extending to negative values. Since $\beta(x_m)=a-\delta$ stays bounded away from zero on the small-$\delta$ scale, the corresponding geometric sum is $O(1)$. Therefore,
\begin{equation}
  Z=\frac1\delta+O(1)+O\lp\frac1{L\delta^3}\rp\,.
  \label{eq_SI_Z_lattice_final}
\end{equation}

A similar calculation shows that the numerator is still given by 
\begin{equation}
  N=\frac{a}{\delta^2}+O(1)+O\lp\frac1{L\delta^4}\rp\,,
  \label{eq_SI_N_soft_lattice_asymptotic}
\end{equation}
where $d_{\nu,\chi}$ only enters at $O(1)$ order.

Thus the lattice phase $\chi$ and the decimal part of the selected error number $\nu$ only modify the bounded correction terms in $Z$ and $\mathcal{S}$, not the leading coefficients $1/\delta$ and $a/\delta$ in \cref{eq_SI_Z_small_delta_final,eq_SI_S_small_delta_final}.

\section{Degeneracy of the accuracy at maximum efficiency when $L \to \infty$}
\label{sec_large_L_fronts}

In the limit $L \to \infty$, $\epsilon_L \to 0$ and the sign of $\gamma$ determines if $x_0 \leq x_m$ (case a) or $x_m < x_0$ (case b). Moreover, in the regions of phase coexistence, one subpopulation outcompetes the other one and the distribution of error fractions become unimodal and infinitely peaked around the selected error fraction. Therefore, the entropy of the resulting sequence distribution reduces to $H[p]=(\ln \Omega_{xL})/L$ since the distribution is uniform for all $\Omega_{xL}$ sequences with selected error fraction $x$. \\

(a) We start with $\gamma \geq 0$, so that $x_0 \leq x_m$, which includes the case $\gamma=0$ treated first in the main text.
In region E of phase coexistence between intermediate and random copies, the numbers of intermediate and random copies are given by \cref{eq_f_cases}:
\begin{align}
    f(x_m) &= -\frac{1}{L} \ln \Omega_{x_m L} + \Delta \mu_r - \Delta \mu_F + o\lp \frac{1}{L} \rp \\
    f(x_r) &= -\frac{1}{L} \ln \Omega_{x_r L} + \Delta \mu_r + o\lp \frac{1}{L} \rp \,,    
\end{align}
where we used $a(x_M-x_m)=\Delta \mu_F$. 
Intermediate copies with error fraction $x_m$ dominate in the limit $L \to \infty$ if $\Delta \mu_F \geq \Delta \mu_F^*(x_0)$, where the equal coexistence drive $\Delta \mu_F^*(x_0)$ is such that $f(x_m)=f(x_r)$:
\begin{equation}
    \Delta \mu_F^*(x_0)= \Delta H \,,
\end{equation}
with $\Delta H=(\ln(\Omega_{x_r L}/\Omega_{x_m L}))/L$. 
Therefore, the efficiency $\eta=1$ can be reached for any accuracy $\bar{x}=x_m \in [x_a^{(0)},x_r^{(0)}]$ (domain of region E).

In region B of phase coexistence between accurate and random copies, the numbers of accurate and random copies are given by \cref{eq_f_cases}:
\begin{align}
    f(x_a) &= -\frac{1}{L} \ln \Omega_{x_a L} + \Delta \mu_r - (1+\gamma) \Delta \mu_F -a(x_0-x_a) + O\lp \frac{1}{L} \rp \\
    f(x_r) &= -\frac{1}{L} \ln \Omega_{x_r L} + \Delta \mu_r + o\lp \frac{1}{L} \rp \,.   
\end{align}
Accurate copies with error fraction $x_a$ dominate in the limit $L \to \infty$ if $\Delta \mu_F \geq \Delta \mu_F^*(x_0)$, where the equal coexistence drive $\Delta \mu_F^*(x_0)$ is such that $f(x_a)=f(x_r)$:
\begin{equation}
    \Delta \mu_F^*(x_0)= \frac{\Delta H - a(x_0-x_a^{(0)})}{1+\gamma} \,.
\end{equation}
with $\Delta H=(\ln(\Omega_{x_r L}/\Omega_{x_a L}))/L$.
The efficiency reaches its upper bound, $\Delta \mu_F^*(x_0)=\Delta H$, when
\begin{equation}
    x_0=x_a^{(0)} - \frac{\gamma \Delta H}{a} \,.
\end{equation}
Any choice $x_0 < x_a^{(0)} - \gamma \Delta H/a$ in region B kinetically penalizes the templated assembly of accurate copies without improving the accuracy $x_a^{(0)}$ of those copies, resulting in a reduced efficiency.

(b) When $-1 < \gamma < 0$, we have $x_m < x_0$. In region E of phase coexistence between intermediate and random copies, the numbers of intermediate and random copies are given by \cref{eq_f_cases}:
\begin{align}
    f(x_0) &= -\frac{1}{L} \ln \Omega_{x_0 L} + \Delta \mu_r - (1+\gamma) \Delta \mu_F + O\lp \frac{1}{L} \rp \\
    f(x_r) &= -\frac{1}{L} \ln \Omega_{x_r L} + \Delta \mu_r + o\lp \frac{1}{L} \rp \,,    
\end{align}
where we used $a(x_M-x_0)=(1+\gamma) \Delta \mu_F +O(1/L)$.
Intermediate copies with error fraction $x_0$ dominate in the limit $L \to \infty$ if $\Delta \mu_F \geq \Delta \mu_F^*(x_0)$, where the equal coexistence drive $\Delta \mu_F^*(x_0)$ is such that $f(x_0)=f(x_r)$:
\begin{equation}
    \Delta \mu_F^*(x_0)= \frac{\Delta H}{1+\gamma} \,,
\end{equation}
with $\Delta H=(\ln(\Omega_{x_r L}/\Omega_{x_0 L}))/L$.
Therefore, the efficiency is bounded by $\eta \leq 1+\gamma <1$ for any accuracy $\bar{x}=x_0 \in [x_a^{(0)},x_r^{(0)}]$ (domain of region E).

\section{Fuel drive at equal integrated populations and equal peak heights}
\label{sec_DmuF_diff}

In this section, we show that the \textit{equal-population drive} $\Delta\mu_F^\circ$ (\cref{eq_DmuF_equal_pop}) and the \textit{equal-height drive} $\Delta\mu_F^*$ (\cref{sec_large_L_fronts}) are different at finite $L$ but are asymptotically equal in the large-$L$ limit. 

In regions of phase coexistence, the subpopulation generated through spontaneous assembly has the size $N_r=(m^L-R) e^{-\Delta \mu_r L}$ and the subpopulation generated through templated assembly has the size $N_{\rm sel}=R e^{(\Delta \mu_F-\Delta \mu_r )L}$. 
For $L$ sufficiently large, those subpopulations are associated with distributions of error fractions peaked at $x=x_r$ and $x=x_\mathrm{sel}$, respectively. 

The \textit{equal-height drive} $\Delta\mu_F^*$, defined by equality of the maxima of the two component distributions in error fractions, is then given by
\begin{equation}
  \Delta\mu_F^*
  =\frac{1}{L}\ln
  \frac{\Omega_{x_r L}[1-r(x_r)]}{\Omega_{x_{\rm sel}L}r(x_{\rm sel})}\,,
  \label{eq_equal_height_drive}
\end{equation}
where $r(x)=r_j$ for any sequence $j$ with error fraction $x$ and $r_j$ defined in \cref{eq_rj}.

We define the effective widths of the two peaks as their integrated
weights divided by their maximum weights:
\begin{align}
  \mathcal W_{\rm sel}
  &=\frac{R}{\Omega_{x_{\rm sel}L}r(x_{\rm sel})}\,,
  \label{eq_selected_effective_width}\\
  \mathcal W_r
  &=\frac{m^L-R}
  {\Omega_{x_r L}[1-r(x_r)]}\,.
  \label{eq_random_effective_width}
\end{align}
These definitions are exact and do not assume Gaussian peaks.
Substituting them into \cref{eq_DmuF_equal_pop} gives
\begin{equation}
  \Delta\mu_F^\circ
  =\Delta\mu_F^* +\frac1L\ln\frac{\mathcal W_r}{\mathcal W_{\rm sel}}\,.
  \label{eq_population_height_relation}
\end{equation}
Therefore, equal integrated populations and equal peak heights are thus generally different finite-$L$ conditions, with a difference controlled by the ratio of the effective peak widths.

Each subpopulation contains $L+1$ non-negative weights, and each weight is bounded above by the maximum attained weight, therefore:
\begin{align}
  1&\leq\mathcal W_{\rm sel}\leq L+1 \\
  1&\leq\mathcal W_r\leq L+1 \,.
  \label{eq_effective_width_bounds}
\end{align}
Finally,
\begin{equation}
  \left|\Delta\mu_F^\circ-\Delta\mu_F^*\right| \leq\frac{\ln(L+1)}{L} \,.
  \label{eq_coexistence_drive_difference_bound}
\end{equation}
The difference between these two drives vanishes in the large $L$ limit.

Note that in \cref{sec_large_L_fronts}, $\Delta \mu_F^*$ is defined via $f(x_\mathrm{sel})=f(x_r)$, where $f$ measures the total number of copies at any error fraction by summing over both subpopulations. Since the overlap between subpopulations is exponentially-small (\cref{sec_H_overlap}), the difference between $\Delta \mu_F^*$ as defined in \cref{sec_large_L_fronts} and in \cref{eq_equal_height_drive} is negligible compared to the difference $\ln L/L$ in \cref{eq_coexistence_drive_difference_bound}.

\subsection{Comparison with the phase transition fuel drive from \cite{genthon_nonequilibrium_2025}}

In \cite{genthon_nonequilibrium_2025}, where $x_0=0$, the critical fuel drive for the phase transition between randomness and accuracy was defined using the equality between the heights of the subpopulation peaks, corresponding to $\Delta \mu_F^*(x_0=0)$. 

We show here that $\Delta \mu_F^*$ derived in eq. (7) of \cite{genthon_nonequilibrium_2025} for $x_0=0$, $x_{\rm sel}=x_a$ and $\gamma=0$ is consistent with the above derivation.

In this case,
\begin{equation}
  r(x)=\frac{(k_0/k_r)e^{-axL}}{1+(k_0/k_r)e^{-axL}}\,.
  \label{eq_accurate_coupling_weight}
\end{equation}
For convenience, let us define $\rho=k_0/k_r$.
We compute the total selected weight
\begin{equation}
  R=\sum_{q=0}^L \binom{L}{q}(m-1)^q \frac{\rho e^{-aq}}{1+\rho e^{-aq}}
  \label{eq_accurate_R_sum}
\end{equation}
by bounding it between two binomial sums.
For each term, we know $\rho e^{-a q} - \rho e^{-a q}/(1+\rho e^{-a q}) = \rho^2 e^{-2a q}/(1+\rho e^{-a q})$, so that $0 \le \rho e^{-a q} - \rho e^{-a q}/(1+\rho e^{-a q}) \le \rho^2 e^{-2a q}$. Summing over $q$ we get 
\begin{equation}
    0 \le \rho \lbk 1+(m-1)e^{-a}\rbk^L - R \le \rho^2 \lbk 1+(m-1)e^{-2a}\rbk^L \,,
\end{equation}
and thus for $a>0$:
\begin{equation}
  R= \frac{k_0}{k_r} \lbk 1+(m-1)e^{-a}\rbk^L \left[1+O(e^{-\kappa L})\right]\,,
  \label{eq_accurate_R_asymptotic}
\end{equation}
for some $\kappa>0$.

We now compute the effective widths. At the maxima, the selected weights satisfy
$r(x_{\rm sel})=\rho e^{-a x_a L}[1+o(1)]$ and $1-r(x_r)=1+o(1)$. Moreover, \cref{eq_lim_Omega,eq_def_g} together with $g(x_r^{(0)})= -\ln m$ and $g(x_a^{(0)})= - \ln \lp 1+(m-1)e^{-a}\rp + a x_a^{(0)}$, give
\begin{align}
  \mathcal W_{\rm sel} &=\sqrt{2\pi Lx_a^{(0)}(1-x_a^{(0)})} [1+o(1)]\,,
  \label{eq_accurate_gaussian_width}\\
  \mathcal W_r &=\sqrt{2\pi Lx_r^{(0)}(1-x_r^{(0)})} [1+o(1)]\,.
  \label{eq_random_gaussian_width}
\end{align}

Finally, substituting the above relations in \cref{eq_population_height_relation} gives
\begin{align}
  \Delta\mu_F^* &= \Delta\mu_F^\circ +\frac{1}{L}\ln\lbk\sqrt{\frac{x_a^{(0)}(1-x_a^{(0)})}{x_r^{(0)}(1-x_r^{(0)})}}\rbk
  +o(L^{-1}) \\
  \Delta\mu_F^\circ &= \ln\frac{m}{1+(m-1)e^{-a}} + \frac{1}{L}\ln\frac{k_r}{k_0} +O\lp \frac{e^{-\kappa' L}}{L}\rp \,,
\end{align}
for some $\kappa'>0$. 
The two identities together exactly give eq.~(7) from \cite{genthon_nonequilibrium_2025}.


%